\documentclass[acp, manuscript]{copernicus}[acp]

\usepackage{booktabs}
\usepackage{tablefootnote}
\usepackage{mathtools}
\usepackage{multirow}
\usepackage[export]{adjustbox}
\usepackage{comment}
\usepackage{multirow}
\usepackage{enumitem}

\newcommand{\btheta}{\boldsymbol{\theta}}
\newcommand{\bpsi}{\boldsymbol{\psi}}
\newcommand{\bpsitilde}{\boldsymbol{\tilde{\psi}}}
\newcommand{\bxi}{\boldsymbol{\xi}}
\newcommand{\bupsilon}{\boldsymbol{\upsilon}}
\newcommand{\bzeta}{\boldsymbol{\zeta}}
\newcommand{\bgamma}{\boldsymbol{\gamma}}
\newcommand{\boldeta}{\boldsymbol{\eta}}
\newcommand{\bepsilon}{\boldsymbol{\epsilon}}
\newcommand{\boldSigma}{\mathbf{\Sigma}}
\newcommand{\boldC}{\mathbf{C}}
\newcommand{\bmu}{\boldsymbol{\mu}}

\newcommand{\boldy}{\mathbf{y}}
\newcommand{\bolderror}{\mathbf{e}}

\newcommand{\R}{\mathbb{R}}

\newcommand{\N}{\mathbb{N}}

\DeclareMathOperator*{\argmax}{argmax}
\DeclareMathOperator*{\argmin}{argmin}
\newcommand{\vertiii}[1]{{\left\vert\kern-0.25ex\left\vert\kern-0.25ex\left\vert #1 \right\vert\kern-0.25ex\right\vert\kern-0.25ex\right\vert}}

\begin{document}
\nolinenumbers
\title{Rapid hierarchical Bayesian estimates of high-Arctic methane hotspots by inverting sparse drone-based atmospheric measurements}

\Author[1][j.f.agerup@geo.uio.no]{Johan Fredrik}{Agerup} 
\Author[1][]{Kristoffer}{Aalstad}
\Author[2][]{Geert}{Hensgens}
\Author[2,3][]{Andrew}{Hodson}
\Author[3][]{Mathias}{Hudoba de Badyn}
\Author[1][]{Norbert}{Pirk}

\affil[1]{Department of Geosciences, University of Oslo, P.O. Box 1047 Blindern, NO-0316 Oslo} 
\affil[2]{Arctic geology, The University Centre in Svalbard (UNIS), P.O. Box 156 N-9171 Longyearbyen, Svalbard}
\affil[3]{Dept. Civil Engineering and Environmental Science, Western Norway University of Applied Sciences}
\affil[4]{Department of Technology Systems, University of Oslo, P.O. Box 70, N-2027 Kjeller, Norway}



\runningtitle{Rapid hierarchical Bayesian emissions estimates of methane hotspot from drone-based measurements}

\runningauthor{Johan Fredrik Agerup}
\received{}
\pubdiscuss{} 
\revised{}
\accepted{}
\published{}

\firstpage{1}

\maketitle

\begin{abstract}
Emission estimates from surfaces with large flux variations on small horizontal scales ($\sim 1\,\mathrm{m}$), such as areas in the Arctic with gaseous methane hotspots, are often biased and lack proper uncertainty quantification. Using drone-based atmospheric measurements, we estimate the surface methane flux from an open-system pingo, a known high-Arctic methane hotspot, in Moskus Lagoon in Adventdalen, Svalbard. By formulating a Bayesian inverse problem, we quantify uncertainty in parameters related to surface flux and atmospheric conditions. To reduce sampling-related uncertainty, we employ a range of different flight patterns. The approximate posterior was computed with the unscented Kalman inversion (UKI) scheme, using a forward model in which gas dispersion is represented by a stationary advection-diffusion equation. Therein, we use generalised expectation-maximisation (GEM) to calibrate hyperparameters related to the prior and observation error. We show that this GEM-UKI workflow provides a robust and efficient approximate solution to a hierarchical Bayesian inverse problem, demonstrating that methane hotspots can be quantified using drone-based atmospheric measurements despite low background-signal contrast and a low signal-to-noise ratio. The inferred methane source rates $\sim 1-100 \, \mathrm{g}\, \mathrm{h}^{-1}$, which are $10^3-10^6$ times higher than the flux we estimated from floating chamber measurements and roughly $10$ times higher than diffusive fluxes previously reported at the site. While the drone measurements were able to capture ebullition, capturing the much weaker but constant diffusive flux was inhibited by its small contribution to the atmospheric concentration. Thus, our results demonstrate the potential of complementing established techniques with drone-based atmospheric measurements, and that representative methane flux estimates require combining measurement techniques apt for specific emission processes.
\end{abstract}

\introduction \label{sec:introduction} 

The lack of direct measurements of methane flux hotspots, i.e.\ local surface flux maxima that are non-negligible in terms of their contribution to the larger scale average flux, is a major source of uncertainty in carbon emission budgets in the high-Arctic \citep{mikaloff2004ch4, elder2020airborne, elder2021characterizing, RN13}. Improving measurement techniques and estimation methods for these hotspots is essential to clarify their role in permafrost-carbon feedback \citep{schuur2015climate, aben2017cross, elder2021characterizing, RN13, parmentier2024vulnerability, hodson_2025_14425572}. The presence of hotspots results in a heterogeneous methane surface flux that is hard to capture by satellite remote sensing or common in-situ measurement techniques, such as flux chambers, dissolved methane concentration, and eddy covariance. In-situ measurements are accurate but prone to spatial bias because they are sparse and acquired with static instruments. This leads to trade-offs such as balancing between maximising the footprint and background-signal contrast as the mixing length constrains the distance between the instrument and the source  \citep{aubinet2012eddy,wik2016biased,chu2017fluxes,iwata2018partitioning,erkkila2018methane}. In contrast, satellite remote sensing retrieves column averages of the atmospheric methane concentration covering a large surface area with relatively long revisit times, lacking the  coverage necessary for capturing natural hotspots on scales of $\sim 1\,\mathrm{m}$ \citep{varon2020high,rohrschneider2021methanesat,guanter2021mapping,verhoelst2021ground,pandey2023daily,chan2024methane, guanter2026surveying}. 

Some of the challenges related to the operation of static atmospheric sensors intended for flux estimation can be mitigated by a mobile measurement system, such as a drone equipped with atmospheric sensors. Drone-based atmospheric measurements have the advantage over static sensors that the measured flux footprint \citep{kljun2002three} can be varied and adjusted with respect to the continuously changing wind conditions, such as direction, speed, and atmospheric stability. Being able to efficiently change the measurement location introduces a non-trivial trade-off between spatial coverage, e.g.\ measuring while moving, and gathering statistics about a certain footprint, e.g.\ by hovering. Addressing this trade-off involves finding sampling strategies that lead to measurements that are more informative with respect to the surface flux than static sampling. Systematic errors in the flux inversion of drone-based measurements can arise if a single sampling strategy is used. As the atmospheric gas concentration field is largely unknown prior to flying, systematic errors can be reduced in pre-planned flights by using a range of different flight patterns, as suggested by \citet{bolek2024uav}. Typical strategies aim for systematic horizontal or vertical coverage by constraining measurements to a 2D plane, acquiring independent samples with randomized measurement locations, or hovering at specific measurement locations to acquire sufficient temporal coverage of a certain footprint.

In contrast to satellites, drones can sample almost arbitrarily close to the source. As such, drone-based measurements enable balancing spatial coverage with resolving small-scale hotspots \citep{van2025inferring}. However, coverage is constrained by flight time, which is limited by battery capacity, and sensors within the payload capacity of a typical drone have lower sampling frequency and accuracy than sensors used in static in-situ measurements, where the experimental setup is not constrained by the weight of the instruments. Proximity to the source is also restricted, as flying too close to the surface induces excessive turbulent dispersion from the downwash of the drone. This hampers the ability of drone-based sensors to measure weak diffusive fluxes that are detectable with flux chambers and eddy covariance systems. As instruments applicable for drone-based measurements typically have a lower sampling frequency than static setups, the system cannot be used as a mobile flux tower that could capture the turbulent component of methane transport. Fortunately, the lack of direct information on the turbulent transport can be compensated for by parametrising turbulent components through measurable mean quantities \citep{stull2012introduction}.

Quantifying small-scale natural methane hotspots in the high-Arctic, such as pingos, is important for validation \citep{elder2020airborne} and calibration \citep{chadburn2017carbon, keetz2025inferring} of land surface models. Such models are used to understand how emission processes are affected by warming, e.g.\ to analyse their importance in terms of permafrost-carbon feedback \citep{mikaloff2004ch4, schuur2015climate, RN13, parmentier2024vulnerability}. Pingos are ice-cored hills found in permafrost environments that can be distinguished into closed and open systems \citep{yoshikawa1993notes}. In our study, we focus on open system pingos, specifically Lagoon Pingo in Adventdalen on Svalbard, and refer to \cite{yoshikawa1993notes} for a description of closed system pingos. Open system pingos, such as Lagoon Pingo, are formed as a result of artesian water emerging towards the surface beneath the permafrost \citep{liestol1996open}. The groundwater that migrates into the permafrost layer freezes into an ice lens leading to surface uplift due to isostatic pressure from the water \citep{yoshikawa1995observations}. Permafrost degradation, which is enhanced by climate warming \citep{Biskaborn2019}, enables groundwater springs to establish open transport pathways (or taliks) through which subsurface methane can by-pass oxidation \citep{hodson2020subpermafrost, hornum2020numerical, hammock2022seismic} and be released into the atmosphere.

Methane that is transported to the surface via groundwater flow from below is emitted from the surface water gathered on top of the pingo either through diffusion of dissolved methane or ebullition \citep{hodson2019seasonal}. Diffusion of dissolved methane is caused by mixing processes that exchange methane at the air-water interfaces. Gas exchange at the air-water interface was originally studied in the context of atmosphere-sea gas exchange in the marine atmospheric boundary layer \citep{wanninkhof2009advances, liss2014ocean}. To simplify air-water methane exchange processes, we distinguish between diffusion and ebullition. In boundary layer gas exchange models, mechanical turbulent mixing is parametrised as a diffusive process, typically through the $10\,\mathrm{m}$ wind speed \citep{wanninkhof2009advances}. Diffusion is also driven by concentration and temperature gradients, thus the air-water methane exchange depends on dissolved and atmospheric gas concentration, and atmospheric stability. The irregular source dynamics from ebullition, heterogeneous diffusive fluxes, and turbulent atmospheric transport complicate the measurement of atmospheric methane concentration, and thus the estimation of the surface flux. 

Ebullitive methane emissions are typically measured by trapping bubbles at the water surface using floating ebullition traps \citep{wik2011bubbles}. These measurements are laborious, cover small surface areas, and are prone to spatiotemporal bias and high sampling uncertainty in volume and methane concentration \citep{wik2016biased}. In atmospheric measurements, ebullitive emissions are featured in the concentration signal as large transient peaks when the methane concentration in these bubbles is much higher than the background concentration. The increased background contrast from the peaks can simplify the inversion problem because the source signal is stronger. In comparison, diffusive emissions lead to a much lower increase in atmospheric concentration. Consequently, estimating diffusive surface fluxes requires more sensitive measuring techniques, such as flux chambers and eddy covariance (EC). However, while these techniques are applicable for long-term monitoring of diffusive fluxes, they struggle to capture ebullitive emissions as standard EC processing tends to average or filter out transient signal peaks \citep{delwiche2021fluxnet}, and ebullition leads to complicated nonlinear responses in the concentration field within the flux chambers \citep{jentzsch2025}. A drone can adapt to the spatial variability that occurs due to non-stationary wind conditions and transient source dynamics. Due to their complementary properties, there is untapped potential in combining these techniques for efficient and robust data acquisition to estimate fluxes in the presence of hotspots.

In this work, we formulate flux estimation as a Bayesian inverse problem. The methods for solving Bayesian inverse problems can be divided into three categories -- sampling \citep{roberts2002langevin, zhang2021path, carrillo2022consensus}, variational inference \citep{opper2009variational, kingma2013auto, rezende2014stochastic}, and coupling \citep{law2015data, marzouk2017sampling, spantini2022coupling}. We used the inference algorithm presented in \cite{huang2022efficient}, which combines all three categories, making it robust, fast, and derivative-free. Additionally, the methods discussed in \cite{huang2022efficient} can be applied to nonlinear forward models. Specifically, we use the unscented Kalman inversion (UKI) which, when combined with specific artificial mean-field dynamics, becomes a Bayesian version of optimisation-based Kalman inversion. Optimisation-based Kalman inversion is a class of inversion algorithms where the same data is used multiple times without adjusting the data likelihood function and/or running the algorithm over an arbitrary number of steps \citep{huang2022efficient, sanz2023inverse}. In the optimisation-based formulation a loss functional is minimised, therefore the optimal distribution is not required to satisfy Bayes rule. However, in the Bayesian formulation of UKI, the inferred distribution is the exact posterior in the case of linear forward models and often a good approximation thereof for nonlinear models \citep{huang2022iterated, huang2022efficient}. 

For tractable computation of the approximate posterior, we assume the ground-level source locations can be represented by point sources, and impose hard constraints on the source rates and the parameters related to atmospheric gas dispersion. We identified two point-source clusters, referred to as the \textit{lake} and the \textit{pingo}, on Lagoon Pingo by selecting point-source locations in accordance with relevant conditions on the surface temperature and normalised difference vegetation index (NDVI). Each cluster was assigned a constant methane emission rate per point source. To ensure consistency with the different sensors, we performed a joint Bayesian inversion via UKI using wind direction, wind speed, and methane concentration data to infer emission rates and parameters related to atmospheric transport. To further improve the robustness of the inversion algorithm, we compute the maximum a posteriori (MAP) estimate of hyperparameters related to our prior mean and measurement error covariance via generalised expectation-maximisation (GEM) \citep{DLR_1977_EMalg_original_paper, McLachlan2008}. As such, we rapidly obtained well-calibrated probabilistic estimates of the methane emission rates from the lake and the pingo. We compared these estimates to independent flux chamber, dissolved methane, and ebullition measurements.

The contributions of this work are as follows
\begin{itemize}
    \item Inferring surface flux by jointly assimilating drone-based measurements of atmospheric methane concentration, wind speed, and wind direction. The data were acquired with pre-planned flights designed to cover a range of different sampling patterns to hedge against systematic sampling errors. 
    \item Applying UKI to approximate the posterior of flux- and transport-related parameters.
    \item Using generalised expectation-maximisation to compute the MAP estimate of hyperparameters related to the prior mean and covariance, and observation error covariance to optimise the balance between information from the prior and observations. 
    \item The chosen inference workflow ensures a computationally efficient and robust surface flux estimation for methane hotspots with the potential for real-time inversions. This is generalisable to the surface flux of any measurable scalar field that can be described by the advection-diffusion equation.
    \item We compare drone-based measurements with other in-situ measurements such as flux chamber measurements, dissolved methane and ebullition measurements.
\end{itemize}
\section{Field measurements on Lagoon Pingo}\label{sec:field_measurements}
\begin{figure}[H]
\centering
\begin{tabular}{m{0.7\linewidth}m{0.275\linewidth}}
\multicolumn{1}{c}{(a)} & \multicolumn{1}{c}{(b)} \\
\multirow{3}{=}[5.1em]{\includegraphics[width=\linewidth]{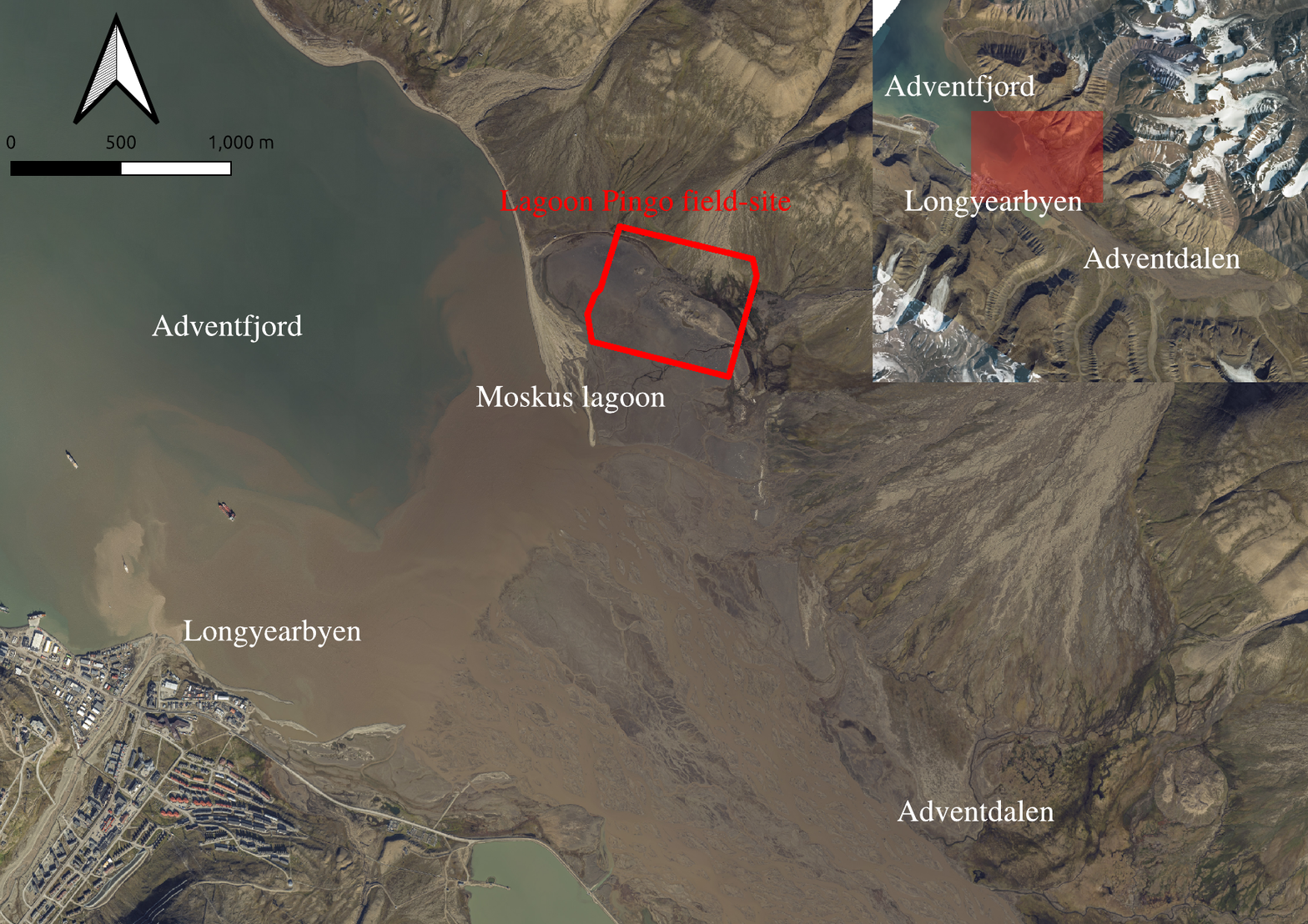}}
&
\includegraphics[width=\linewidth]{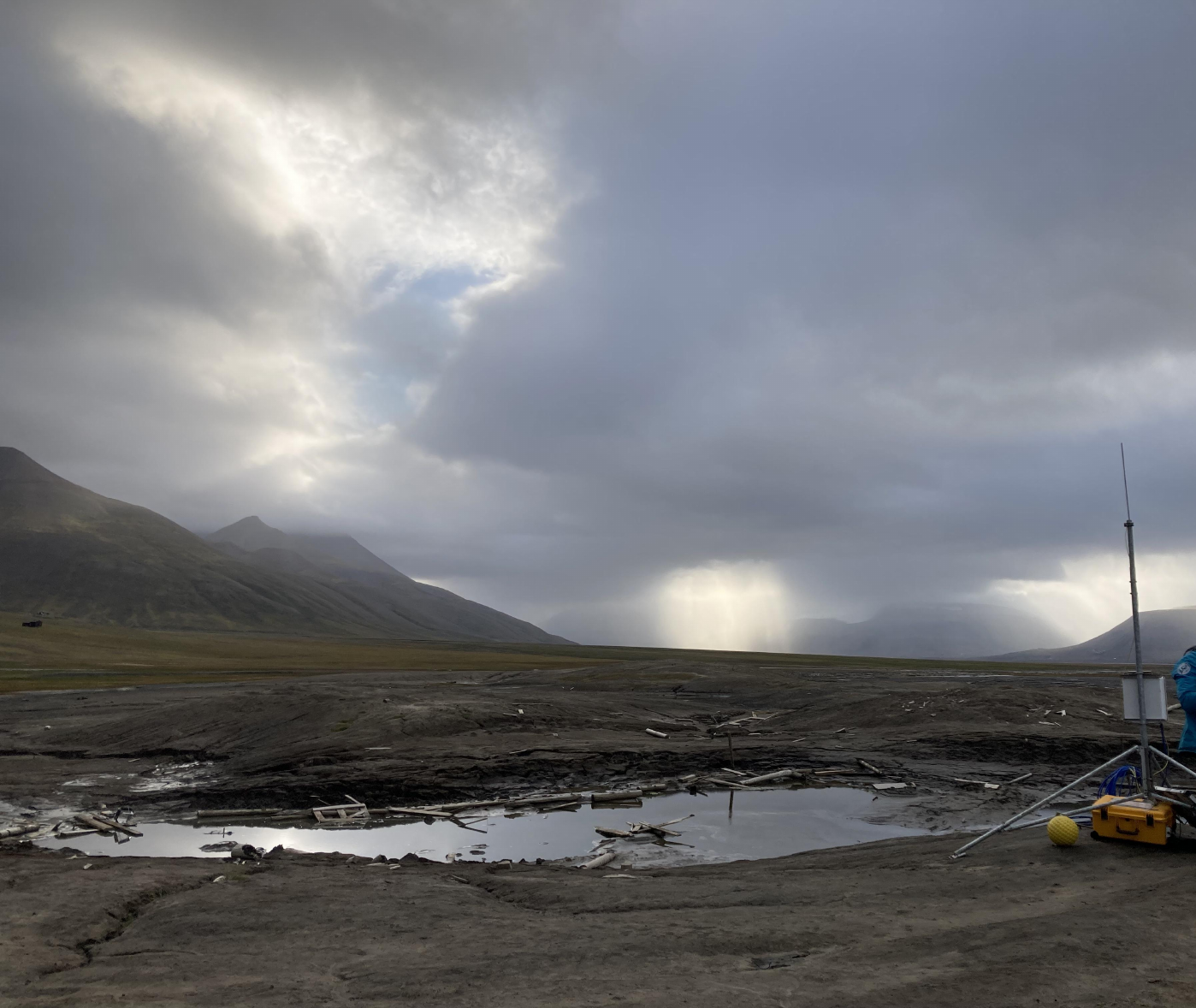} 
\\
& \multicolumn{1}{c}{(c)} \\
&
\includegraphics[width=\linewidth]{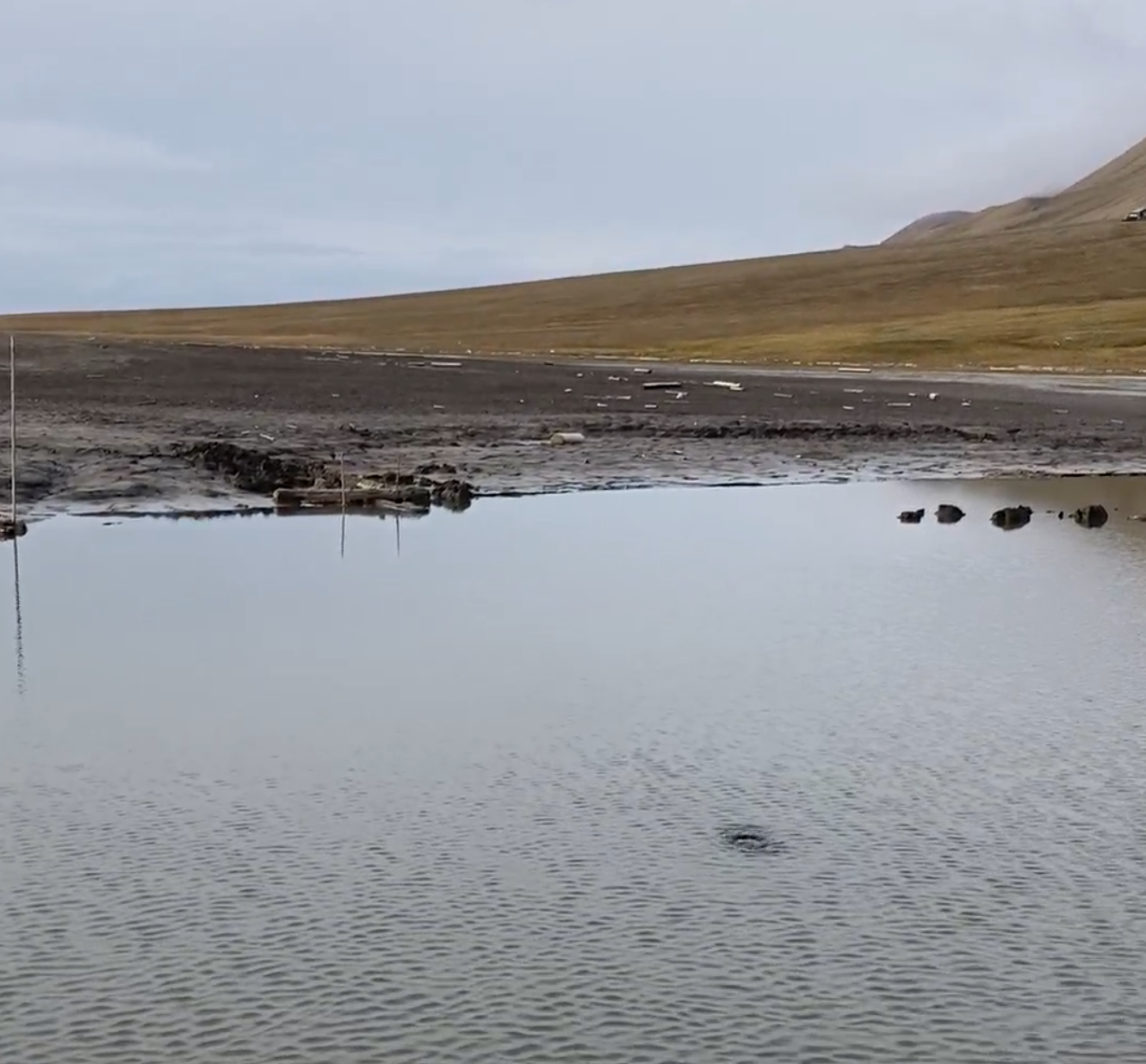} 
\end{tabular}
\caption{\textbf{(a)} Map \citep{Norwegian_PolarInstitute_2023} of the Lagoon Pingo in Adventdalen on Svalbard. The area outlined in red marks the field-site and the surface mapped in Fig.\ \ref{fig:maps_LagoonPingo} is cropped from the field-site outline. \textbf{(b)}: Pingo pool, picture taken facing South-East associated with $R_1$. \textbf{(c)} Lake North-West of pingo associated with $R_2$, picture taken facing North-West. A bubble coming from the the lake is clearly visible in the lower right corner of the picture.}
\label{fig:lagoonPingoMap}
\end{figure}

Here, we present and describe how we acquired the field measurements, i.e.\ the drone-based atmospheric measurements and other in-situ measurements, from the Lagoon Pingo in Adventdalen, Svalbard. Lagoon Pingo is an open-system pingo roughly situated around $(78.24^\circ\,\mathrm{N}, 15.75^\circ\,\mathrm{E})$ in the outer part of Adventdalen on the northern shoreline of the inner part of the Adventfjord. The field site is outlined in the red box in the left panel of Figure\ \ref{fig:lagoonPingoMap}. 

It is protected from waves by a beach ridge that encloses the pingo in Moskus Lagoon; hence the name: Lagoon Pingo. In early summer, spring water supplemented by meltwater from the ice and snow covering the pingo during winter emerges from ice blisters. This water is gathered on top of the pingo, shown in the right panels of Figure\ \ref{fig:lagoonPingoMap}, and creates surface run-off downhill towards the shoreline. Earlier works \citep{hodson2019seasonal, hodson2020subpermafrost, hornum2020numerical, hammock2022seismic} have identified two groundwater springs at the site; one associated with the lake depicted in the lower right panel of Figure\ \ref{fig:lagoonPingoMap} and one associated with the pingo depicted in the upper right panel of Figure\ \ref{fig:lagoonPingoMap}. These groundwater springs are the transport paths for subsurface biogenic methane. At the onset of winter, the pools of water created by these groundwater springs, meltwater, and run-off freeze, creating an ice cap over the pingo. Consequently, the water pressure builds up from below the ice cap \citep{hodson2019seasonal, hammock2022seismic}, forming a large $\sim 2 \, \mathrm{m}$ high ice blister at both sites. Lagoon Pingo is situated in the outer part of the NW-SE oriented valley of Adventdalen, within which the main wind directions are up and down-valley \citep{mack2025stabelBL, henkies2025localwinds_higharctic}. The local wind conditions on the pingo are also affected by the nearby topography, as it lies at the southern foot of the mountain Hiorthfjellet at $926\, \mathrm{m}$ above sea level. 

In a pioneering study on pingo emissions using Lagoon Pingo as the study site, \citet{hodson2019seasonal} predicted diffusive methane emissions based on the air-water gas exchange model from \cite{wanninkhof2009advances}, where the gas concentration was acquired with in-situ dissolved methane measurements and wind measurements from Adventdalen Automatic Weather Station. Ongoing measurements at the site make use of a local weather station installed at the site, along with a continuous methane detector and more spatially distributed sampling. During this work, strong ebullitive emissions were noticed from a central vent in the lake bed, so recent attempts have been made to assess the relative contributions of the ebullitive fluxes and the diffusive fluxes \citep{hodson2026}. Although ongoing, this research shows that methane emissions are most likely dominated by ebullition, as reported elsewhere on Arctic lakes and ponds, where ebullition may account for $50-95\%$ \citep{walter2006methane, wik2011bubbles, burke2019long, johnson2022methane}.

\subsection{Drone-based measurements}

Using the commercially available drone DJI Matrice 300 RTK (DJI, China), drone-based atmospheric measurements were acquired using two different sensor configurations described in Table\ \ref{tab:sensor-configs}. 

\begin{table}[H]
\centering
\caption{Configurations of sensors mounted on a DJI M300 drone and the measured variables in addition to measurements stored internally in the drone log. AltumPT is a multispectral camera that was used to measure the surface temperature $T_s$, normalised difference vegetation index $\mathrm{NDVI}$ and orthometric height $h_\mathrm{ortho}$. The Li-Cor Trisonica anemometer measured the wind components and the logger connected to the anemometer measured the ambient temperature $T_a$ and pressure $p_a$. The Aeris MIRA Strato is a closed-path gas analyser that measured the atmospheric methane concentration.}\label{tab:sensor-configs}%
\begin{tabular}{llll}
\toprule
\textbf{Sensor configuration} & \textbf{Sensors}  & \textbf{Measured quantities} & \textbf{Dimension}\\
\midrule
1 & AltumPT camera  & $T_\mathrm{s}, I_\mathrm{RGB}, \mathrm{NDVI}, h_\mathrm{ortho}$ & $[^\circ\mathrm{C}], [-], [-], [\mathrm{m}]$ \\
\multirow{2}{*}{2} &   Li-Cor TriSonica anemometer & $u, v, w, p_\mathrm{a}, T_a$ & $[\mathrm{m/s}], [\mathrm{m/s}], [\mathrm{m/s}], [\mathrm{mBar}], [^\circ\mathrm{C}]$\\
 & + Aeris MIRA Strato series & $c_{\mathrm{CH}_4}$ & $[\mathrm{ppm}]$\\
\bottomrule
\end{tabular}
\end{table}




\begin{figure}[H]
\begin{table}[H]
\centering
\begin{tabular}{ll}
\includegraphics[width=0.4\textwidth, valign=t]{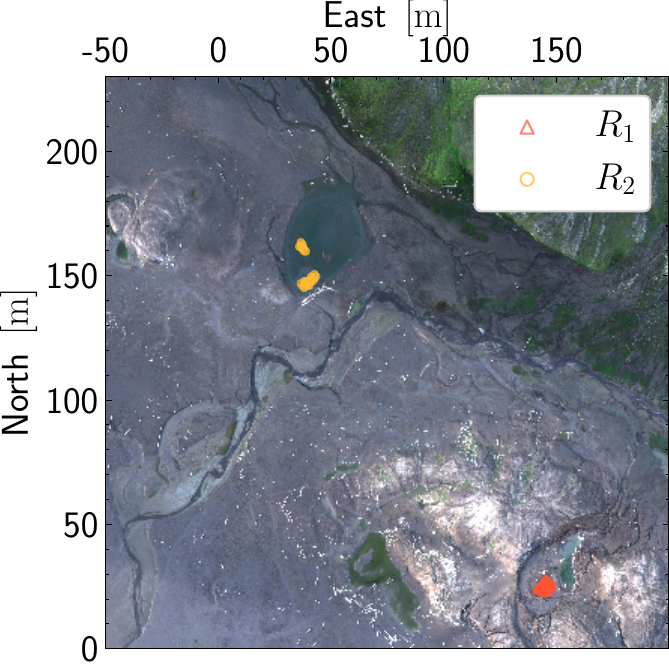} 
& 
\includegraphics[width=0.4\textwidth, valign=t]{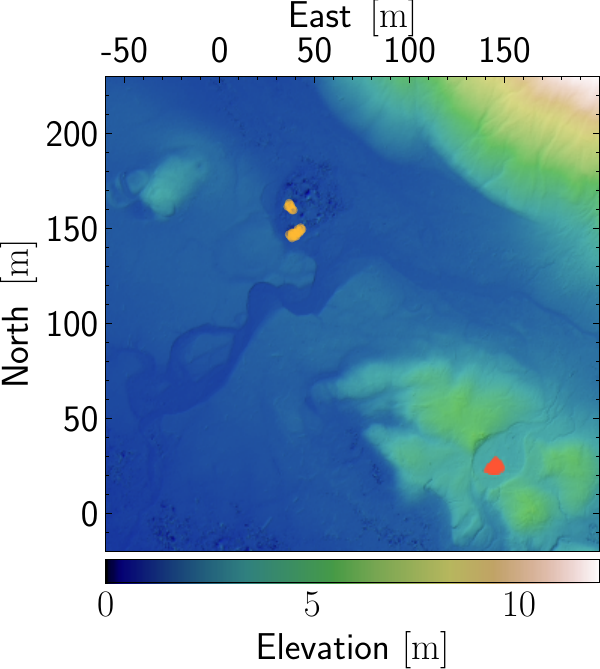} \\
\includegraphics[width=0.4\textwidth, valign=t]{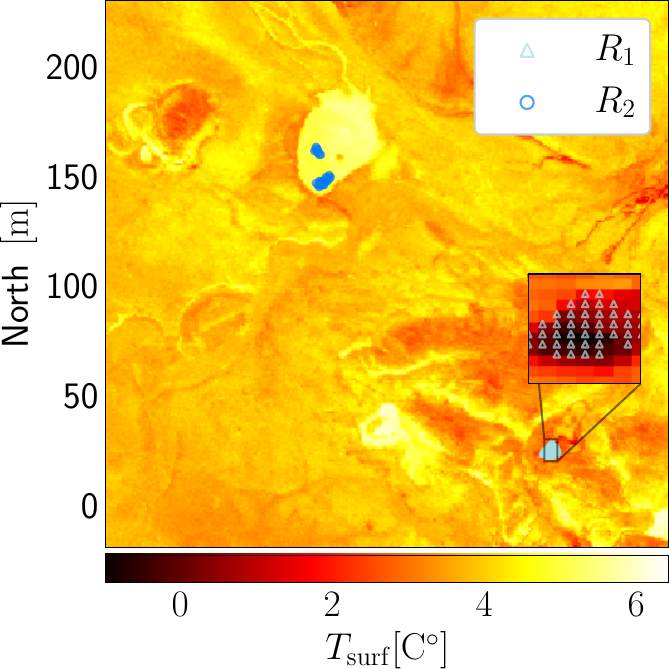} 
&
\includegraphics[width=0.4\textwidth, valign=t]{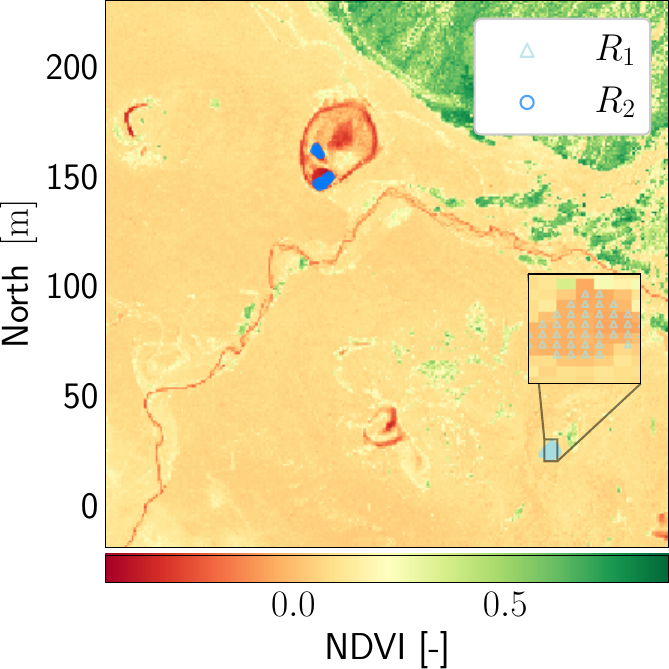} 
\end{tabular}
\end{table}
\caption{We acquired the surface temperature, normalised-difference vegetation index (NDVI) and a digital elevation model (DEM) with Altum PT, a multispectral camera, on the 26th of August 2024. We used surface temperature and NDVI to determine source locations and distinguish between two source classes $R_1$ (red triangles) under the condition $T_\mathrm{surf}<2^\circ\mathrm{C} \land \mathrm{NDVI} < 0$ and $R_2$ (yellow circles) under the condition $T_\mathrm{surf}>5^\circ\mathrm{C} \land \mathrm{NDVI} < -0.36$. (Top left) Surface temperature. (Top right) The normalised difference vegetation index (NDVI). (Bottom left) Aerial photo of domain. (Bottom right) DEM in orthometric height.}
\label{fig:maps_LagoonPingo}
\end{figure}

\begin{figure}[H]
\centering
\begin{minipage}[c]{0.48\linewidth}
    \centering
    \includegraphics[width=\linewidth]{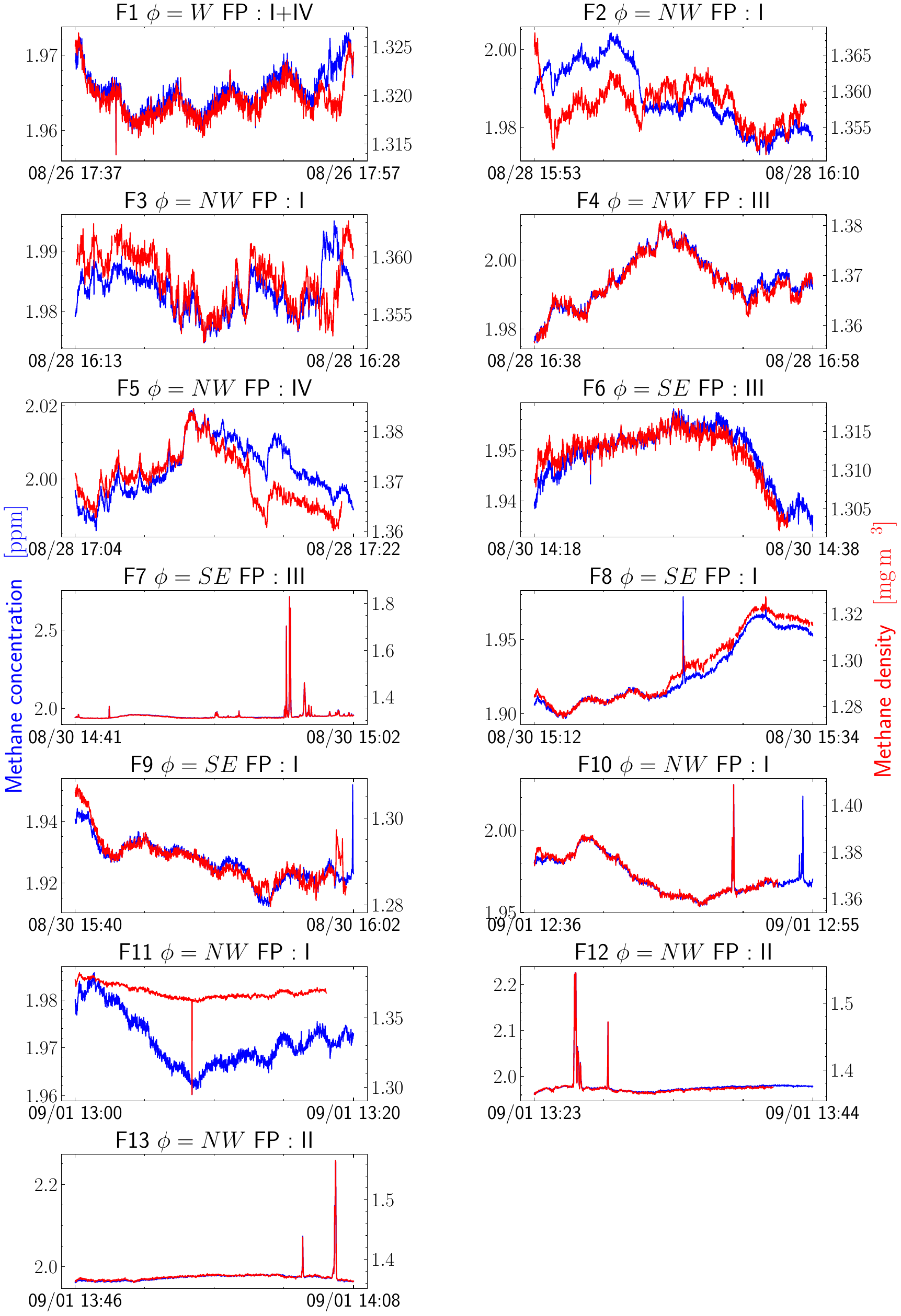}
    (a)
\end{minipage}
\hfill
\begin{minipage}[c]{0.48\linewidth}
    \centering
    \includegraphics[width=\linewidth]{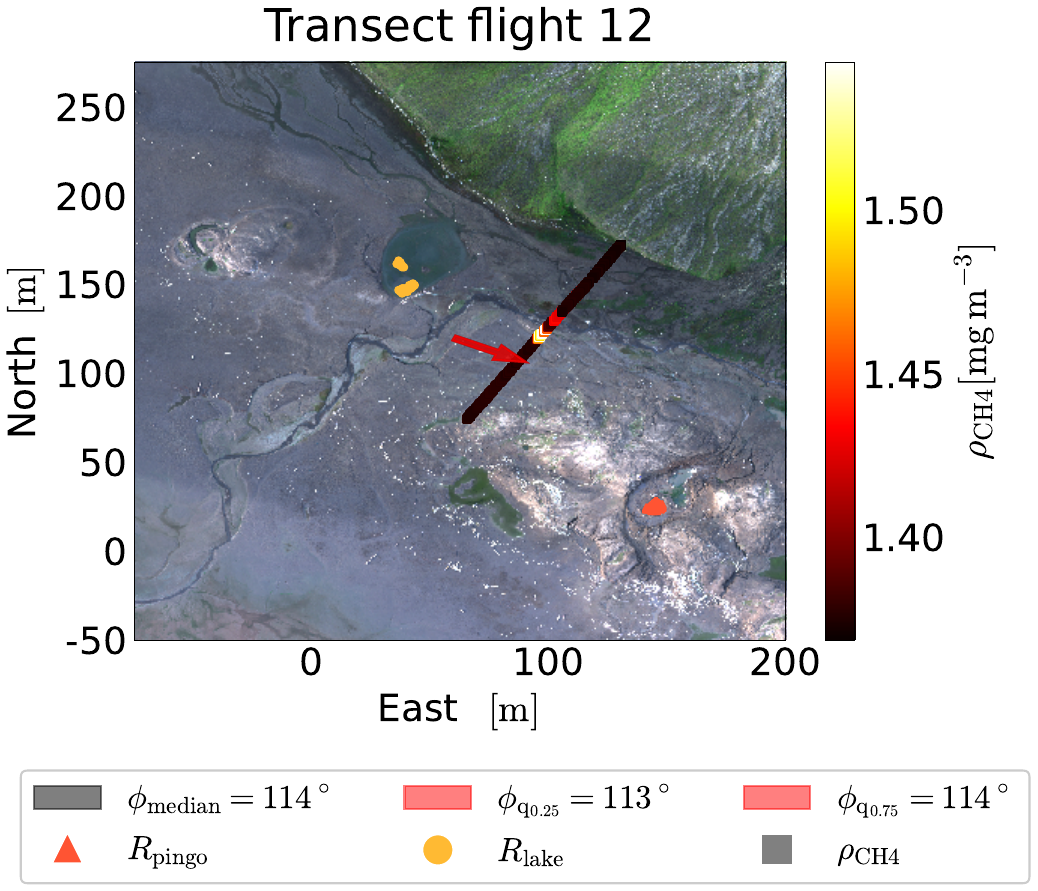}
    (b)
    \vspace*{1.5em} 
    \\
    \includegraphics[width=\linewidth]{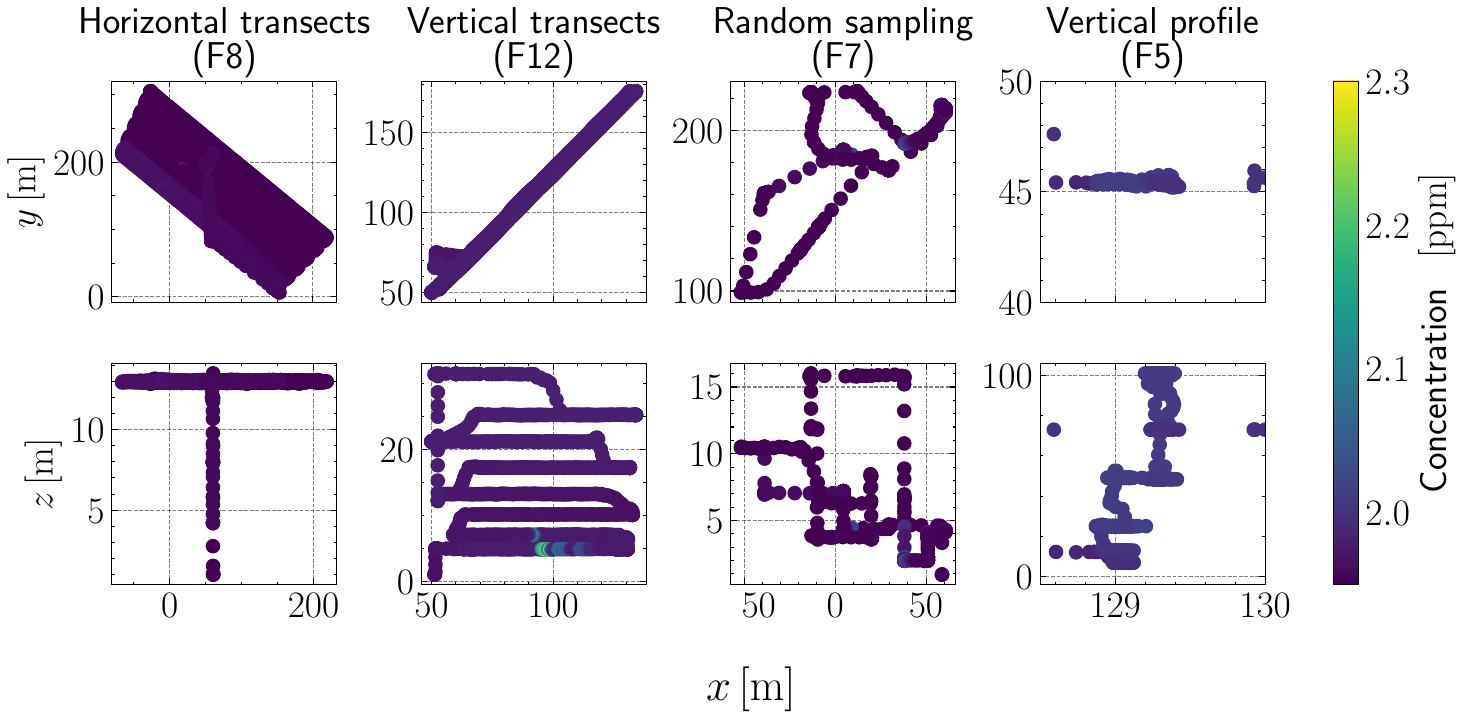}
    (c)
\end{minipage}
\caption{\textbf{(a)} Measured atmospheric concentration for all flights in $\mathrm{ppm}$ and $\mathrm{mg} \, \mathrm{m}^{-3}$. The title indicates the flight number, the main wind direction $\phi$, and the flight pattern (FP) where I is horizontal transects, II is vertical transects, III is random sampling by hovering random locations and IV is a vertical profile. \textbf{(b)} Example of a transect from flight 12. The black arrow indicates the median estimate and the red arrows the $\{q_{0.25}, q_{0.75}\}$ quantiles of the wind direction. \textbf{(c)} Flight patterns used in the field campaign. The colour of the scatter plot indicate the methane concentration.}
\label{fig:concentration_all_flights}
\end{figure}

On August 26, 2024, starting at 16:09~UTC we acquired maps of the surface temperature $T_\mathrm{s}$, normalised difference vegetation index (NDVI), orthometric height as a digital elevation model (DEM), and an RGB reflectance map shown in Figure\ \ref{fig:maps_LagoonPingo} with the multispectral camera Altum PT (EagleNXT, USA) that is also equipped with a radiometrically calibrated FLIR LWIR thermal infrared band ($7.5 -13.5 \, \mu\mathrm{m}$). The maps were computed using structure-from-motion photogrammetry \citep{ullman1979interpretation} and are available in \cite{agerup_2026_19597182}. The 3D wind components were acquired by the TriSonica Sphere ultrasonic anemometer (Li-Cor, USA), and the atmospheric methane dry air mixing ratio was measured by the MIRA Strato closed-path gas analyser (Aeris, USA), which uses direct laser absorption spectroscopy in the mid-infrared spectrum and has a reported sensitivity of $<2\mathrm{ppb}$. An extensive study on the performance of drone-based MIRA Strato measurements was carried out by \cite{elum2026high}. A transect from one of the flights is displayed in the left panel of Figure\ \ref{fig:concentration_all_flights} (a), showing the drone-based atmospheric measurements of the methane concentration, the estimated wind direction, and the point source locations.

\subsection{Converting dry mole fraction to density} \label{subsec:unit_convertion_concentration}

The gas analyser we used on the drone, Aeris MIRA Strato, measures the dry mole fraction
\begin{equation}
\label{eq:dry_air_mixing_ratio}
10^{-6} c_{\mathrm{CH}_4} = \frac{n_{\mathrm{CH}_4} }{ n_\mathrm{air} - n_{\mathrm{H}_2\mathrm{O}}} = \frac{\rho_{\mathrm{CH}_4}/M_{\mathrm{CH}_4}}{\rho_\mathrm{dry\, air}/M_\mathrm{dry\,air}}, 
\end{equation}
where $c_{\mathrm{CH}_4}$ is in $\mathrm{ppm}$, assuming the same control volume for methane and air. To associate the concentration data with mass concentration $[\mathrm{kg}\,\mathrm{m}^{-3}]$, which is the unit used in our atmospheric gas dispersion model, we have to convert from dry air mixing ratio to mass concentration. Assuming that dry air and methane are well described by the ideal gas law, the measured dry mole fraction can be converted to methane concentration
\begin{equation}
\label{eq:ch4_density_ideal_gas_law}
\rho_{\mathrm{CH}_4} = 10^{-6}c_{\mathrm{CH}_4}\frac{p_\mathrm{a} M_{\mathrm{CH}_4}}{R T_a},
\end{equation}
where $p\,[\mathrm{Pa}]$ is the atmospheric pressure, $\rho_{\mathrm{CH}_4}\,[\mathrm{kg}\,\mathrm{m}^{-3}]$ is the methane mass concentration/density, $R\,[\mathrm{J}\,\mathrm{K}^{-1}\,\mathrm{mol}^{-1}]$ is the universal gas constant, $T_a \,[\mathrm{K}]$ is the absolute atmospheric temperature, and the molar mass of methane is $M_{\mathrm{CH}_4} \approx 0.01604 \,[\mathrm{kg}\, \mathrm{mol}^{-1}]$ \citep{methanePubchem2004, kim2025pubchem}. The atmospheric pressure $p_a$ and temperature $T_a$ was measured using sensors in the Li-Cor logger box that was connected to the ultrasonic anemometer. As the temperature and pressure sensors were inside a logger box designed to be water tight, the response to changes in height was slowed and resulted in a smoother pressure and temperature curve. However, the smoothing effect had negligible effect on the conversion from dry mole fraction to methane density. The original and converted concentration measurements for all flights are shown in Figure\ \ref{fig:concentration_all_flights} (a).
 
\subsection{Pre-processing drone wind measurements}\label{subsec:preprocessing_data}
The anemometer has a $10\,\mathrm{Hz}$ sampling frequency, so to reduce noise we average the measurements down to $1 \, \mathrm{Hz}$. The wind direction computed from the measured horizontal wind components was masked based on the criteria that the wind direction cannot deviate too much from its median during a flight. However, the wind direction can change during the duration of a flight, so we assume that the wind direction is bounded by $\mathrm{med}(\phi) \pm 0.5 \mathrm{rad} \approx \mathrm{med}(\phi) \pm 28.6^\circ$ and use this criterion to mask the wind measurements. Large deviations between the actual wind direction and our measurements can originate from how the noise in the measured roll and pitch angles affects the nonlinear tilt error correction of the measured wind components with respect to the horizontal plane. Forward movement and stops result in a non-zero pitch angle because the drone tilts forward when moving forward to compensate for the wind and wobbles along the flight direction when it stops. The non-zero roll is due to the turning of the drone, e.g.\ horizontal transects pattern shown in Figure\ \ref{fig:concentration_all_flights} (c). It can be difficult to compensate for anemometer orientation even in static setups, as the wind field is generally non-stationary and affected by the nearby topography. Changes in the orientation of a drone-mounted anemometer must be compensated for dynamically, which adds complexity to the problem. The variation in pitch and roll is also affected by the distance between the anemometer and the centre of mass of the drone because the resulting angular momentum affects the flight stability. As a compromise between distance from the downwash and flight stability, we chose a mount length of $\approx 0.5 \mathrm{m}$ for the anemometer from the rotor plane. We assume it is fair to use the unfiltered measurements for wind speed because the wind speed is not as sensitive to variations in the wind components as the wind direction, and we compensate for noise and variations in the wind speed measurements in our wind speed forward model.

\subsection{Static in-situ measurements}

\begin{figure}[H]
\centering
\begin{tabular}[c]{cc}
\centering
    (a) & (b)\\
    \includegraphics[width=0.49\linewidth]{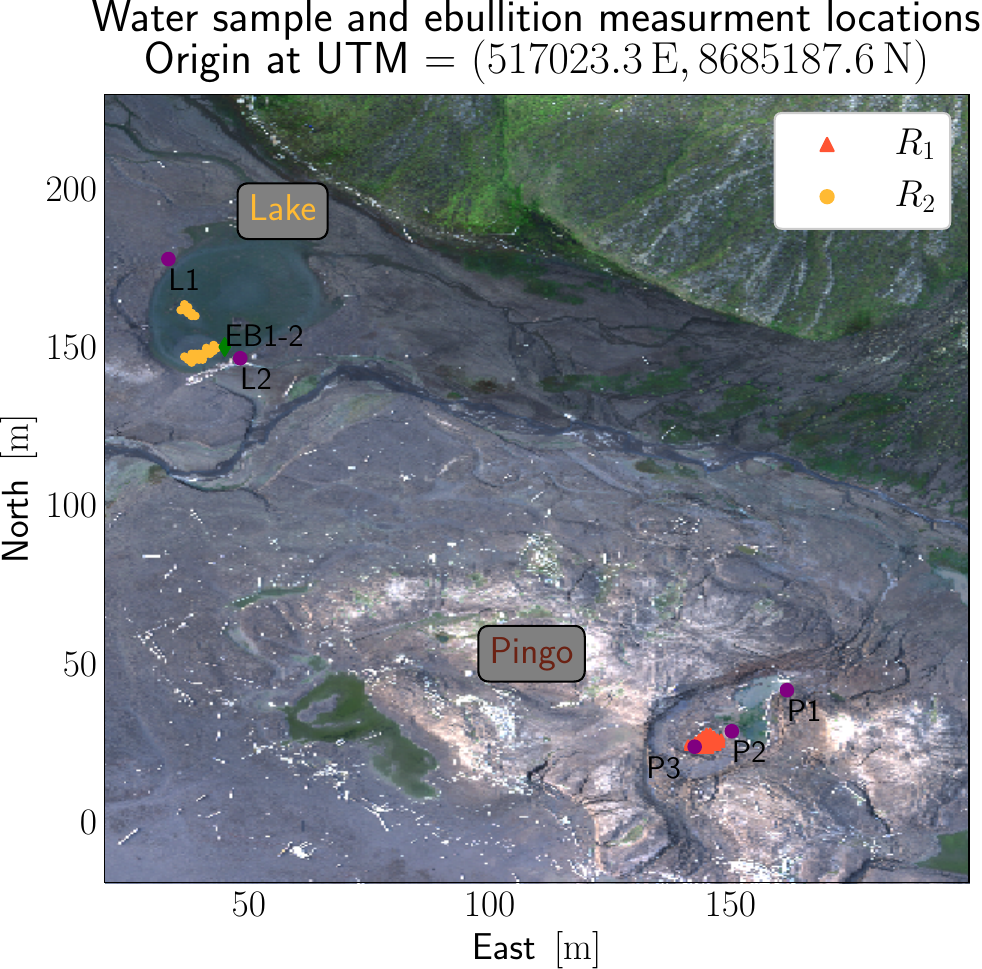} 
    &
    \includegraphics[width=0.49\linewidth]{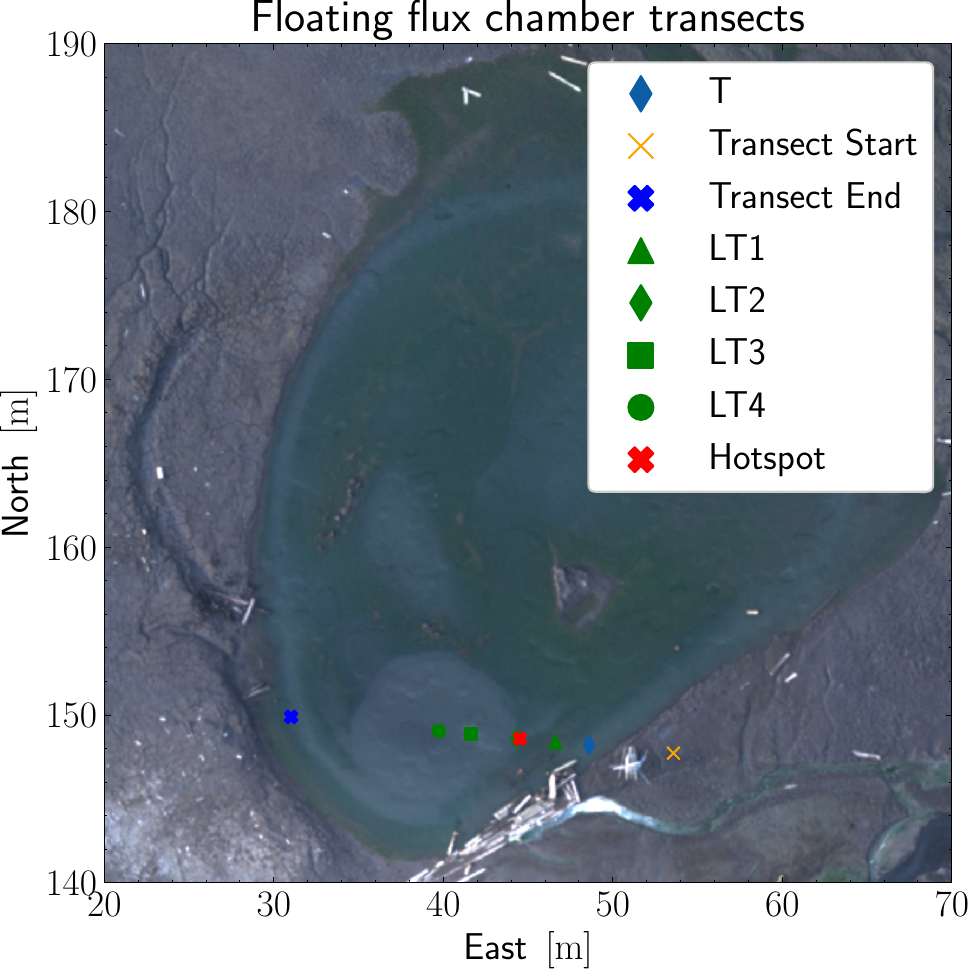} 
\end{tabular} \tabularnewline
\caption{\textbf{(a)} Map of the measurements locations of the in-situ measurements reported in Tab.\ \ref{tab:Geerts_measurements} comprising dissolved methane concentrations from water samples and ebullition measurements taken from the lake (L1-2, EB1-2) and dissolved methane concentrations from water samples from the pingo pool (P1-3). \textbf{(b)} Map of the flux chamber transect measurements given in Tab.\ \ref{tab:flux_chamber_transect}.} \label{fig:in_situ_measurement_maps}
\end{figure}

Ebullition samples were collected with a retention time $\sim 1.8-2 \,\mathrm{min}$ at the locations denoted $c_\mathrm{EBx}$ displayed in the left panel of Figure\ \ref{fig:in_situ_measurement_maps} using a bubble trap made of laboratory glassware submerged in the water with no headspace following the design from \citet{wik2013multiyear}. Samples were immediately transferred, using a glass air-tight syringe, to nitrogen-flushed, evacuated crimp-top vials. The residual pressure was measured right before and after the sample was added using a handheld pressure meter connected to a syringe-needle. With this pressure difference, any dilution of the sample resulting from residual nitrogen in the container was calculated and concentrations were adjusted accordingly.

During the drone flights, we gathered water samples to analyse the dissolved methane content from both the lake and the pingo. Samples were stored in $60 \,\mathrm{ml}$ crimp-top glass vials, upside down at $4^\circ \mathrm{C}$ before analysis. To slow down methane oxidation, $1 \, \mathrm{ml}$ of $1\,\mathrm{M}$ $\mathrm{NaOH}$ was added to the vials before they were stored. 

In situ methane fluxes were measured using a transparent floating plexiglas chamber connected to an OA-ICOS micro portable gas analyser (GLA131-GGA, ABB Group). In Figure\ \ref{fig:in_situ_measurement_maps} (a) locations of the dissolved methane concentration measurements from the lake are marked by $\mathrm{Lx}$, the pingo are marked by $\mathrm{Px}$ and ebullition measurements are marked by $\mathrm{EBx}$. In addition to the fluxes measured at locations L1-2 and P1-3 given in Table\ \ref{tab:Geerts_measurements}, we also measured the methane fluxes given in Table\ \ref{tab:flux_chamber_transect} along a transect shown in Figure\ \ref{fig:in_situ_measurement_maps} (b). 

Usually, estimating the methane flux from closed flux chamber measurements is based on the assumption that the concentration signal measured in the chamber is described by a non-stationary diffusive process \citep{pirk2016calculations, fiedler2022best}, i.e.\ a heat equation \citep{livingston2006trace} assuming the absence of volumetric sources. The concentration time-series describes how the chamber concentration is affected by the diffusive flux from the basal area of the chamber given some initial concentration in the chamber $c_\mathrm{air}$ and assuming mass continuity at the air-surface interface \citep{livingston2005diffusion,livingston2006trace} -- in our case it is a air-water interface. From our flux chamber measurements we aim to compute the initial flux as this is the flux before enclosing the air with the chamber. A nonlinear model \citep{de1994application, bastviken2004methane, silva2015biases}
\begin{equation}
\label{eq:nonlinear_fit_concentration_slope}
c(t) =  c_\mathrm{max}− (c_\mathrm{max}−c_\mathrm{air})e^{−kt} \, ,
\end{equation}
 was fitted to the methane concentration measured by the flux chamber unless a linear model \citep{erkkila2018methane}
\begin{equation}
\label{eq:linear_fit_concentration_slope}
\frac{dc}{dt}=k (c_\mathrm{max}−c_\mathrm{air}),
\end{equation}
gave a better fit in terms of the the Bayesian information criterion \citep[BIC;][]{Murphy2023}. The saturated concentration $c_\mathrm{max}$ is the methane concentration in the chamber when it is in equilibrium with the methane concentration below the surface that the chamber covers. Ideally, we would want to use a linear model to fit the concentration time-series but this relies on measurements that admit a steady-state methane diffusion at the air-water interface. In dynamic situations, e.g.\ due to methane saturation, initial disturbance, chamber leakage and changing environmental conditions \citep{livingston2005diffusion, livingston2006trace, pirk2016calculations, fiedler2022best}, a nonlinear model applies. The model fit gives the diffusive rate $k \, [\mathrm{s}^{-1}]$ which is used to compute the methane flux $F$ $\left[\mathrm{g}\,\mathrm{m}^{-2} \,\mathrm{s}^{-1}\right]$ via
\begin{equation}
\label{eq:diffusive_flux}
F = M_{\mathrm{CH}_4} \frac{k p_a V}{ART}, 
\end{equation}
where  $V\,[\mathrm{m}^3]$ is the chamber volume, $A = 0.050 \, \mathrm{m}^2$ the basal area of the chamber, $p_a [\mathrm{Pa}]$ is the ambient pressure and $T [\mathrm{K}]$ the ambient temperature. We are only estimating the diffusive flux when using \eqref{eq:nonlinear_fit_concentration_slope} and \eqref{eq:linear_fit_concentration_slope} to compute the slope in \eqref{eq:diffusive_flux} to estimate the flux from the flux chamber measurements. Other processes contributing to the surface flux like ebullition, which we observed on the lake and measured with the drone-based atmospheric measurements, are not considered when using \eqref{eq:linear_fit_concentration_slope} or \eqref{eq:nonlinear_fit_concentration_slope} to estimate the surface flux.

\section{Methods}
\label{sec:methods}

\subsection{Atmospheric dispersion model}\label{sec:forward_model}
The gas dispersion model used in this work is the solution to a parametrised stationary advection-diffusion equation for a single point source presented in \citet{park2008analytical}. By using the superposition principle, we obtain the concentration field as a result of multiple point sources \citep{lin1996analytical}. Additionally, by including a constant background concentration $c_0$, the concentration field
\begin{equation}
\label{eq:ADEsol_superpos}
c(\xi,\upsilon,\zeta) = c_0 + \sum_{i=1}^{N_s}\frac{R_i}{\sqrt{2\pi}\sigma_\upsilon}\frac{\alpha}{a\Gamma(1-\nu)}\left( \frac{a}{b\alpha^2 \left(\xi - \xi_s^{(i)}\right)}\right)^{1-\nu} \exp\left(-\frac{\left(\upsilon-\upsilon_s^{(i)}\right)^2}{2\sigma_\upsilon^2}\right) \exp\left(-\frac{a \left(\zeta - \zeta_s^{(i)}\right)^\alpha}{b\alpha^2 \left(\xi - \xi_s^{(i)}\right)}\right), 
\end{equation} 
where $i$ is the source index, $\left(\xi_s^{(i)}, \upsilon_s^{(i)}, \zeta_s^{(i)}\right)$ is the three-dimensional source location, $R_i$ is the source rate, $\sigma_\upsilon(\xi)$ is the cross-wind spread function which depends on the downwind distance $\xi$, $a$ is the scale and $p$ the exponent of the vertical power law profile describing the horizontal wind speed $U(\zeta, a, p)$, $b$ is the scale and $n$ the exponent of the vertical power law profile for the vertical eddy diffusivity $K_\zeta(\zeta, b, n) = b \zeta ^n$, and $\alpha = 2 + p - n > 0$ and $\nu = (1 - n)/\alpha$ are stability parameters. The cross-wind eddy diffusivity $K_\upsilon(\xi, \zeta) = \frac{1}{2}U(\zeta, a, p) d\sigma_\upsilon^2/d\xi$. See App.\ \ref{sec:sol_ade} for a more detailed description of the solution of this advection-diffusion equation.

\subsubsection{Determining source locations}
\label{sec:locations}
We assume a horizontal domain $[\xi_\mathrm{min}, \xi_\mathrm{max}] \times [\upsilon_\mathrm{min}, \upsilon_\mathrm{max}] = [-10.00,  184.08]\times[-10.00, 225.62]$ with origin at UTM $(E, N) = (517023.43, 8685187.23)$ in zone 33X such that the surface in the domain covers the lake and the pingo. We discretised the domain with $256\times 256$ equally large pixels with an area of $\approx 0.76 \times 0.92 \approx 0.70 \mathrm{m}^2$, and apply linear interpolation to get the surface temperature $T_\mathrm{surf}$ and the $\mathrm{NDVI}$ at the centroid of each pixel. Then, we assume that all centroids that satisfy one of the two source class conditions $T_\mathrm{surf} > 5^\circ \mathrm{C} \land \mathrm{NDVI} < -0.36$ or $T_\mathrm{surf} < 2^\circ \mathrm{C} \land \mathrm{NDVI} < -0.36$ are sources. The location of the source clusters and point sources are shown in Figure\ \ref{fig:maps_LagoonPingo}. 

\subsubsection{Forward model for joint measurements}

The joint forward model is given by three coupled forward models for mean wind direction $\phi$, mean horizontal wind speed $U$, and mean concentration $c$. The forward model for the mean wind direction
\begin{equation}
\mathcal{G}_\phi(\btheta) = \phi,
\end{equation}
and the forward model for the wind speed
\begin{equation}
\mathcal{G}_U(\btheta) = U(\zeta, a, p),
\end{equation} 
where the parametrization of the wind profile $U(\zeta,a,p)$ is given by \eqref{eq:wind_speed}.

The superposition of the solution to the advection-diffusion equation for point-sources given in \eqref{eq:atmos_concentration_point-source-sum} is the forward model for the atmospheric methane concentration measurements, i.e.\
\begin{equation}
\label{eq:forward_model_definition}
\mathcal{G}_c(\btheta) = c(\xi, \upsilon, \zeta, \btheta).
\end{equation}
Each of the forward models is a function of the uncertain parameters
\begin{equation}
\label{eq:parameters_definition}
\btheta = \left[R_1, R_2, c_0, a, b, p, n, \phi, K \right]
\end{equation}
as well as measurement position for wind speed and concentration. The point-source strength $R_1$ refers to the cluster on the pingo which is illustrated as orange triangles in Figure\ \ref{fig:maps_LagoonPingo}, and the point-source strength $R_2$ refers to the cluster on the lake which is illustrated as yellow circles in Figure\ \ref{fig:maps_LagoonPingo}. The vertical eddy diffusivity $K_\zeta(\zeta, b, n) = U(\zeta, a, p) d\sigma_\upsilon^2(\xi)/2d\xi = U(\zeta, a, p) K / 2$ where $K$ determines how the cross-wind variance of the atmospheric methane concentration scales with downwind distance $\xi$.

\subsection{Source estimation as an inverse problem} \label{subsec:intro_ste}
Estimating methane emissions from atmospheric measurements is an inverse problem where, due to atmospheric dispersion, these measurements are indirect observations of the methane source. Our inverse problem is appropriately described as a probabilistic inverse problem because our measurements are noisy and inaccurately described by our dispersion model. To encode the associated uncertainty, we describe the parameters in $\btheta$ associated with the methane flux and atmospheric transport as uncertain by treating them as random variables. 

Point estimates of probabilistic inverse problems can be obtained with an optimisation-based approach, but quantifying the uncertainty of the estimates requires additional information that can be acquired by solving the corresponding Bayesian inverse problem. In this work, we assume a Gaussian prior and Gaussian likelihood. Nonlinearity is introduced in the likelihood via our nonlinear forward model. To account for the nonlinearity of the forward model we approximate the posterior as a Gaussian by solving a variational optimisation problem. This approximation ensures both tractable and rapid inference. The closest Gaussian to the joint posterior of the parameters and the augmented measurements can be found by matching the first and second moments \citep{huang2022efficient, sanz2023inverse} of the distribution. This is equivalent to the Gaussian that minimises the Kullback-Leibler divergence between the joint and the Gaussian approximation with respect to the second argument. In practice these moments are found through Monte Carlo estimates of the expectations associated with the first two moments. 

In the optimisation-based approach we assume a Gaussian prior on the uncertain parameters $\btheta \sim \mathcal{N}(\bmu_0, \boldC_0)$, measurements $\boldy = \mathcal{G}(\btheta) + \boldeta$ where measurement noise $\boldeta \sim \mathcal{N}(0, \boldSigma)$, meaning $\boldy \sim \mathcal{N}(\mathcal{G}(\btheta), \boldSigma)$, and aim to compute an optimal parameter estimate via the estimator
\begin{equation}
\label{eq:optimisation_inv_prob}
\btheta^\star = \underset{\btheta}{\argmin} \ell(\btheta, \boldy, \mathcal{G}) .
\end{equation}
The loss functional $\ell(\btheta, \boldy, \mathcal{G})$ represents how well the predictions $\mathcal{G}(\btheta)$ matches the measurements $\boldy$ under some conditions on the parameters $\btheta$. When evaluated \eqref{eq:optimisation_inv_prob} gives a point estimate of the probabilistic inverse problem. The noise term $\boldeta$ encompasses observation noise for which we assume a Gaussian distribution with a observation error covariance matrix $\boldSigma$ with known structure but unknown scale. The specific estimate $\btheta^\star$ obtained from \eqref{eq:optimisation_inv_prob} depends on the form of the loss functional $\ell(\mathcal{G}(\btheta), \boldy)$.

The associated Bayesian inverse problem is to find the posterior
\begin{equation}
\label{eq:bayes_rule}
p(\btheta | \boldy, \mathcal{M}) = p(\boldy | \btheta, \mathcal{M}) p(\btheta | \mathcal{M}) / p(\boldy | \mathcal{M}),
\end{equation}
where $p(\btheta \mid \mathcal{M})$ is the prior, $p(\boldy \mid \btheta,\mathcal{M})$ is the likelihood, and $p(\boldy | \mathcal{M})$ is the model evidence which here serves as a normalisation constant \citep{sanz2023inverse}. The probabilistic model $\mathcal{M}$ encodes all our assumptions, including the structure of both the forward model $\mathcal{G}(\cdot)$ and the error model $\boldeta$, where the latter is additive Gaussian. In contrast to optimisation, formulating the inverse problem as a Bayesian inference problem includes an uncertainty estimate with respect to the model $\mathcal{M}$ and a posterior that respects Bayes' rule \eqref{eq:bayes_rule}. 

\subsection{Bayesian inference with unscented Kalman inversion}\label{sec:sol_Bayesian_inv_prob_UKI}

We have formulated the flux inversion problem as a Bayesian inverse problem with uncertain parameters $\btheta$ given in \eqref{eq:parameters_definition}. The Unscented Kalman Inversion (UKI) update equations for the posterior mean $\boldsymbol{m}$ and covariance $\boldsymbol{C}$ are given in App. \ref{sec:uki_eqs}. In this work, we consciously chose a simplified forward model to reduce dimensionality and increase computational efficiency at the cost of significant representation error \citep{hodyss2015representationerror, van2015representation}. The representation error is the difference between our forward model and observations which enters via the likelihood term, and model discrepancy \citep{brynjarsdottir2014learning}, i.e.\ the difference between the solution of the advection-diffusion equation and the true concentration field. There are other potentially more realistic forward models based on large eddy simulations (LES) \citep{maronga2015parallelized, maronga2020overview} and numerical solutions of partial differential equations \citep{schlutow2025boundary}, but these are much slower compared to analytical solutions which require only one cheap function evaluation per Kalman inversion step.

\subsubsection{Approximating Bayesian posterior with joint measurements}\label{subsec:seq_bayesian_approx}

Instead of representing each noise component individually, e.g.\ internal sensor noise, noise from the propellers, and representation error induced by unresolved turbulence, we assume that their combined effect can be reasonably approximated by additive Gaussian noise as is standard in state space modelling in general \citep{Sarkka2023} and geophysical data assimilation in particular \citep{sanz2023inverse}. The noisy wind direction measurements
$\boldy_\phi \in \R^{M_\phi}$ are represented by
\begin{equation}
\boldy_\phi = \mathcal{G}_\phi(\btheta) + \bgamma = \phi \mathbf{1} + \bgamma, \quad \bgamma\sim\mathcal{N}(\mathbf{0}, \boldSigma_\gamma),
\end{equation}
and the noisy wind speed measurements $\boldy_U \in \R^{M_U}$ are represented by
\begin{equation}
\boldy_U = \mathcal{G}_U(\btheta) + \epsilon = U(\bzeta, a, p)\mathbf{1} + \bepsilon, \quad \bepsilon\sim\mathcal{N}(\mathbf{0}, \boldSigma_\epsilon).
\end{equation}
The noisy concentration measurements $\boldy_c\in\R^{M_c}$ are represented by
\begin{equation}
\boldy_c = \mathcal{G}_c(\btheta) + \boldeta = \sum_i c_i(\bxi, \bupsilon, \bzeta, \bxi_s^{(i)}, \bupsilon_s^{(i)}, \bzeta_s^{(i)}, \btheta) + \boldeta, \quad \boldeta \sim \mathcal{N}(\mathbf{0}, \boldSigma_\eta).
\end{equation}
where $\bxi,\bupsilon$, and $\bzeta$ are vectors containing drone measurement locations for the entire flight trajectory.

If we consider the joint measurement vector
\begin{equation}
\boldy=\left[\boldy_\phi,\, \boldy_U,\, \, \boldy_c\right] \, ,
\end{equation} 
and hyperparameters $\bpsi$ defining the probabilistic model $\mathcal{M}$ in \eqref{eq:bayes_rule}, our target posterior may be written as
\begin{equation*}
p(\btheta | \boldy, \bpsi) \propto p(\boldy | \bpsi, \btheta) p(\btheta | \bpsi)
\end{equation*}
where the Gaussian prior
\begin{equation}
\label{eq:prior_explicit}
p(\btheta | \bpsi) \propto \exp\left(-\frac{1}{2}\Vert \btheta - \bmu_0 \Vert_{\boldC_0}^2\right)
\end{equation}
and the likelihood has a Gaussian form
\begin{equation}
\label{eq:likelihood_explicit}
p(\boldy | \btheta, \bpsi) \propto |\boldSigma|^{-1/2} \exp\left(-\frac{1}{2}\Vert \boldy - \mathcal{G}(\btheta) \Vert_{\boldSigma}^2\right) \ ,
\end{equation}
but is nonlinear due to the forward model $\mathcal{G}(\btheta)$.
In \eqref{eq:likelihood_explicit} $\Vert \mathbf{a} \Vert_\mathbf{A}^2 = \mathbf{a}^\mathrm{T} \mathbf{A}^{-1} \mathbf{a}$ denotes the squared Mahalanobis norm for a column vector $\mathbf{a} \in \R^{n \times 1}$ and matrix $\mathbf{A} \in \R^{n\times n}$, and $|\boldSigma|$ denotes the determinant of observation error covariance matrix $\boldSigma$. The joint forward model
\begin{equation}
\mathcal{G} = \begin{pmatrix}
\mathcal{G}_\phi & \mathcal{G}_U & \mathcal{G}_c
\end{pmatrix}^T,
\end{equation}
and the joint observation error covariance matrix
\begin{equation}
\label{eq:meas_covar}
\boldSigma = \begin{pmatrix}
\boldSigma_\gamma & 0 & 0\\
0 & \boldSigma_\epsilon & 0\\
0 & 0 & \boldSigma_\eta
\end{pmatrix}.
\end{equation}
Thus, we have assumed that the measurement errors of the wind direction, wind speed and methane concentration are conditionally independent.

\subsubsection{Box-constraints}\label{subsec:box_constraints}
In Kalman-based algorithms, especially for nonlinear forward models, it is desirable to work with parameters that admit a Gaussian distribution. However, in practical problems the parameters are associated with bounded physical quantities making the infinite support of the Gaussian problematic. As discussed by \cite{huang2022efficient}, this can be handled by transforming the infinite support of the Gaussian to a bounded support such that $(-\infty,\infty) \mapsto (\theta_\mathrm{min},\theta_\mathrm{max})$ via a constraint function 
\begin{equation}
f_\mathrm{constr}(\theta_i) : \R^d \to \otimes_{i=1}^d[\theta_{i, \mathrm{min}}, \theta_{i, \mathrm{max}}].
\end{equation}
Here, the constraint function is a generalized logistic function
\begin{equation}
\label{eq:box_constr}
f_\mathrm{constr}(\theta_i) = \theta_\mathrm{min} + \frac{\theta_\mathrm{max} - \theta_\mathrm{min}}{1 +\exp(-\theta_i)},
\end{equation}
which is applied component-wise, such that the constrained parameters admit a logit-normal distribution \citep{keetz2025inferring}. The bounds on the constrained parameters are our assumed physical bounds. The logit-normal is multimodal when the scale of the parameter covariance matrix is large. So, we set an appropriate covariance scale by checking that we avoid this multimodality by sampling from the prior and plotting the histogram of the constrained parameters.  

The initial prior median is set in the constrained parameter space. To get the prior mean in the unconstrained parameter space, $\bmu_{0}$, we use the inverse of the constraint function in the form of a generalized logit function
\begin{equation}
f_\mathrm{constr}^{-1}(\Tilde{\theta}_i) = \log\left[ \frac{\Tilde{\theta}_i - \theta_\mathrm{min}}{\theta_\mathrm{max} - \Tilde{\theta}_i}
\right], \label{eq:logit}
\end{equation}
where $\Tilde{\theta}_i$ is the $i$'th constrained parameter, is applied to the prior median
\begin{equation}
\bmu_{0} = f_\mathrm{constr}^{-1}(\tilde{\bmu}_{0, \mathrm{constr}}),
\end{equation}
where $\tilde{\bmu}_{0, \mathrm{constr}}$ is the prior median. The initial prior covariance $\boldC_0$ is defined in the unconstrained parameter space and assumed to be diagonal.

\subsection{Calibrating hyperparameters via expectation-maximisation}
To improve the robustness of the inversion, we establish a hierarchy by including hyperparameters and obtain an optimal estimate of hyperparameters $\bpsi$ through the type-II MAP formulation of expectation-maximisation \citep[EM;][]{Neal1998,Sarkka2023,Aalstad2026climate}. In the type-II MAP formulation of the EM-algorithm the objective is to maximise the log-hyper-posterior, i.e.\
\begin{equation}
\label{eq:type_II_MAP}
\bpsi^\star = \underset{\bpsi}{\argmax} \, \log  p(\bpsi | \boldy) = \underset{\bpsi}{\argmax} \, \left[\log p(\boldy | \bpsi) + \log p(\bpsi)  \right]
\end{equation}
The intractability of the log-evidence
\begin{equation}
\log p(\boldy | \bpsi) = \log \int p(\btheta, \boldy | \bpsi) \, \mathrm{d}\btheta
\end{equation}
forces us to relax the maximisation of the evidence to the evidence lower bound \citep[ELBO;][]{Murphy2023}. The ELBO is obtained by applying Jensen's inequality on the evidence and is associated with the negative variational free energy $F(q(\btheta), \bpsi)$ through  
\begin{equation}
\label{eq:ELBO}
    \log \int p(\btheta, \boldy | \bpsi)\,  \mathrm{d}\btheta = \log \int q(\btheta)   \frac{p(\btheta, \boldy | \bpsi)}{q(\btheta)} \, \mathrm{d}\btheta \geq \int q(\btheta) \log\left(\frac{p(\btheta,\boldy|\bpsi)}{q(\btheta)}\right) \, \mathrm{d}\btheta = F\left(q(\btheta),\bpsi\right).
\end{equation}

The EM algorithm iteratively cycles between an expectation step (E-step) and a maximisation step (M-step). For type-II maximum likelihood, both steps can be viewed as trying to minimise the function $-F(q(\btheta), \bpsi)$, i.e.\ the variational free energy. Hence, we need to adjust the EM objective for type-II MAP estimation by including the hyperprior term $\log p(\bpsi)$ \citep{McLachlan2008, Sarkka2023}. We refer to the adjusted lower bound as the 
type-II MAP objective, and derive its connection to the ELBO in App.\ \ref{sec:em_map_derivation}. 

In the type-II MAP formulation, which is described in detail in Section \ref{subsec:tuning_hyperparams_GEM} for the hyperparameter setup in Section \ref{subsec:setup_hyperparams}, the E-step aims to find the variational distribution $q(\btheta)$ that maximise the type-II MAP objective and then express this objective as a function of the hyper-parameters. The challenge is to estimate the evidence and express it as a function of the hyperparameters. As shown by \citet{Neal1998}, the variational distribution $q(\btheta)$ that maximizes the ELBO is the intractable parameter posterior distribution $p(\btheta|\boldy,\bpsi)$. Fortunately, the parameter posterior can be approximated via various techniques, such as UKI. Despite the necessary posterior approximation involved, this E-step tends to increase the ELBO from the previous iteration \citep{Murphy2023}. The M-step aims to find the hyperparameters $\bpsi$ that maximise the type-II MAP objective while holding the variational distribution fixed. The derivation of the MAP objectives in the EM algorithm is given in App.\ \ref{sec:em_map_derivation}. In what follows, we briefly describe these steps, how they were adjusted and implemented for this flux estimation problem, while referring to the aforementioned references for further details on the EM algorithm and its variants. 

\subsubsection{Hyperparameter setup}
\label{subsec:setup_hyperparams}
To increase the robustness of the inversion against poorly calibrated priors and error models, we define the hyperparameter vector $\bpsi=\left[\mu_{\phi}, \, \mu_{c_0}, \, k_{\boldC_0}, \, k_\boldSigma \right]$. This contains the prior mean wind direction $\mu_\phi$ and prior mean background concentration $\mu_{c_0}$ from the otherwise fixed prior mean vector 
\begin{equation*}
\bmu_0(\bpsi) = \begin{pmatrix}
\mu_{R_1} & \mu_{R_2} & \mu_{c_0} & \mu_{a} & \mu_{b} & \mu_{p} & \mu_{n} & \mu_{\phi} & \mu_{K}
\end{pmatrix}^T \quad \text{and} \quad \boldC_0(\bpsi) = \tilde{k}_{\boldC_0} \boldC_0',
\end{equation*}
and $k_{\boldC_0}$ that scales the prior covariance matrix $\mathbf{C}_0$ via
\begin{equation*}
\boldC_0(\bpsi) = \tilde{k}_{\boldC_0} \boldC_0',
\end{equation*}
where $\tilde{k}_{\boldC_0}=f_\mathrm{constr}(k_{\boldC_0})$ and $\boldC_0'$ is the initial prior covariance matrix, and $k_\boldSigma$ that scales the observation error covariance matrix via
\begin{equation*}
\boldSigma(\bpsi) = \Tilde{k}_{\boldSigma}\boldSigma',
\end{equation*}
where $\Tilde{k}_{\boldSigma}=f_\mathrm{constr}(k_{\boldSigma})$ and $\boldSigma'$ is the initial observation error covariance matrix from \eqref{eq:meas_covar}. 

Constraining the hyperparameters is essential for successful M-step updates as it bounds the difference between the initial and updated prior, and guarantees physical constraints. We use the same logistic box-constraint function and prior family as in \eqref{eq:box_constr}, such that $\tilde{\mu}_{\phi}$ and $\tilde{\mu}_{c_0}$ has the same lower and upper bound as the wind direction $\tilde{\phi}$ and background concentration $\tilde{c_0}$, the constrained observation error factor $\tilde{k}_\boldSigma \in (0.1, 10)$, and the constrained prior covariance factor $\tilde{k}_{\boldC_0}  \in (0.1, 10)$. Thereby, we effectively impose a hyperprior, i.e.\ a normal hyperprior on unconstrained hyperparameters $\bpsi$ and a logit-normal hyperprior on the corresponding constrained hyperparameters $\bpsitilde$.

\subsubsection{Generalised expectation-maximisation for maximum a posteriori estimation of hyperparameters}
\label{subsec:tuning_hyperparams_GEM}
Instead of maximising the type-II MAP objective in the M-step, we update the hyperparameters such that the type-II MAP objective is monotonically non-decreasing. This is referred to as the generalised EM algorithm \citep[GEM;][]{DLR_1977_EMalg_original_paper}, and share properties with EM such as monotonicity and convergence to a stationary point \citep{wu1983convergenceEMalg}. This adjustment of the M-step has shown to speed up convergence, as we will show in section \ref{sec:results}, thus reducing overall computational cost.

To initialise GEM, we set the initial hyperparameter estimate $\bpsi_0$ in the unconstrained hyperparameter space. The hyperprior mean is acquired by setting a hyperprior median in the constrained space and applying the inverse constraint function. In this manner the EM hyperparameter updates are performed in the unconstrained hyperparameter space. The expectation-maximisation then iteratively cycles between the following two steps using measurements $\boldy = \left[\boldy_\phi, \boldy_U, \boldy_c\right]$ for $n=1,\dots,N_\mathrm{EM}$ iterations
\begin{enumerate}
\item \textbf{Expectation step:} Find a distribution $q(\btheta)$ that maximizes the MAP objective with the current hyperparameters $\bpsi_{n-1}$
\begin{equation}
\label{eq:EM_E-step_objective}
q_{n}(\btheta,\bpsi_{n-1}) = \underset{q}{\argmax} \, F\left(q(\btheta),\bpsi_{n-1}\right) + \log p(\bpsi) = \underset{q}{\argmax} \, F\left(q(\btheta),\bpsi_{n-1}\right) \, ,
\end{equation}
where the ELBO and the negative variational free energy $F\left(q(\btheta),\bpsi_{n-1}\right)$ is defined in \eqref{eq:ELBO}. In practice, the E-step here involves approximating the parameter posterior for the current hyperparameter estimate $\bpsi_{n-1}$ via UKI to obtain $q_n(\boldsymbol{\theta})$. 
  
\item \textbf{Maximisation step:} In the maximisation step, instead of finding the hyperparameters that maximise the MAP objective with the current UKI-based posterior $q_n$ 
\begin{equation}
    \bpsi_{n}=\underset{\bpsi}{\argmax}\, F(q_n(\btheta),\bpsi) + \log p(\bpsi),
\end{equation}
we find hyperparameters that satisfy 
\begin{equation}
\label{eq:gem_mstep_ineq}
    F(q_n(\btheta),\bpsi_{n}) + \log p(\bpsi_{n}) \geq F(q_n(\btheta),\bpsi_{n-1}) + \log p(\bpsi_{n-1}).
\end{equation}
As the M-step can be performed by any mapping that satisfies \eqref{eq:gem_mstep_ineq} we can choose to update our hyperparameters by gradient ascent.
\end{enumerate}

By decomposition the type-II MAP objective is tantamount to increasing the simpler objective
\begin{equation}
\label{eq:EM_m-step_objective}
Q(\bpsi, \bpsi_{n-1})  + \log p(\bpsi),
\end{equation}
where the gradient update
\begin{equation}
\label{eq:EM_m-step_gradient_update}
    \bpsi_{n} = \bpsi_{n-1} + \nabla_{\bpsi} \left[ \, Q(\bpsi, \bpsi_{n-1})  + \log p(\bpsi) \right] = \bpsi_{n-1} + \nabla_{\bpsi}\left[ \int q_n(\btheta | \bpsi_{n-1})\log\left(p(\btheta,\boldy|\bpsi)\right) \, \mathrm{d}\btheta + \log p(\bpsi) \right]\, ,
\end{equation}
as the entropy of $q_n(\btheta | \bpsi_{n-1})$ does not depend on $\bpsi_n$. In practice, we compute $\bpsi_n$ in \eqref{eq:EM_m-step_objective} by using stochastic gradient descent (SGD) on a Monte Carlo estimate of the integral defining the simpler objective $-Q(\bpsi, \bpsi_{n-1}) - \log p(\bpsi)$, i.e.\ changing the sign of the objective function to update the hyperparameters via gradient descent instead of gradient ascent. 

\begin{figure}[H]
\centering
\includegraphics[width=0.95\linewidth]{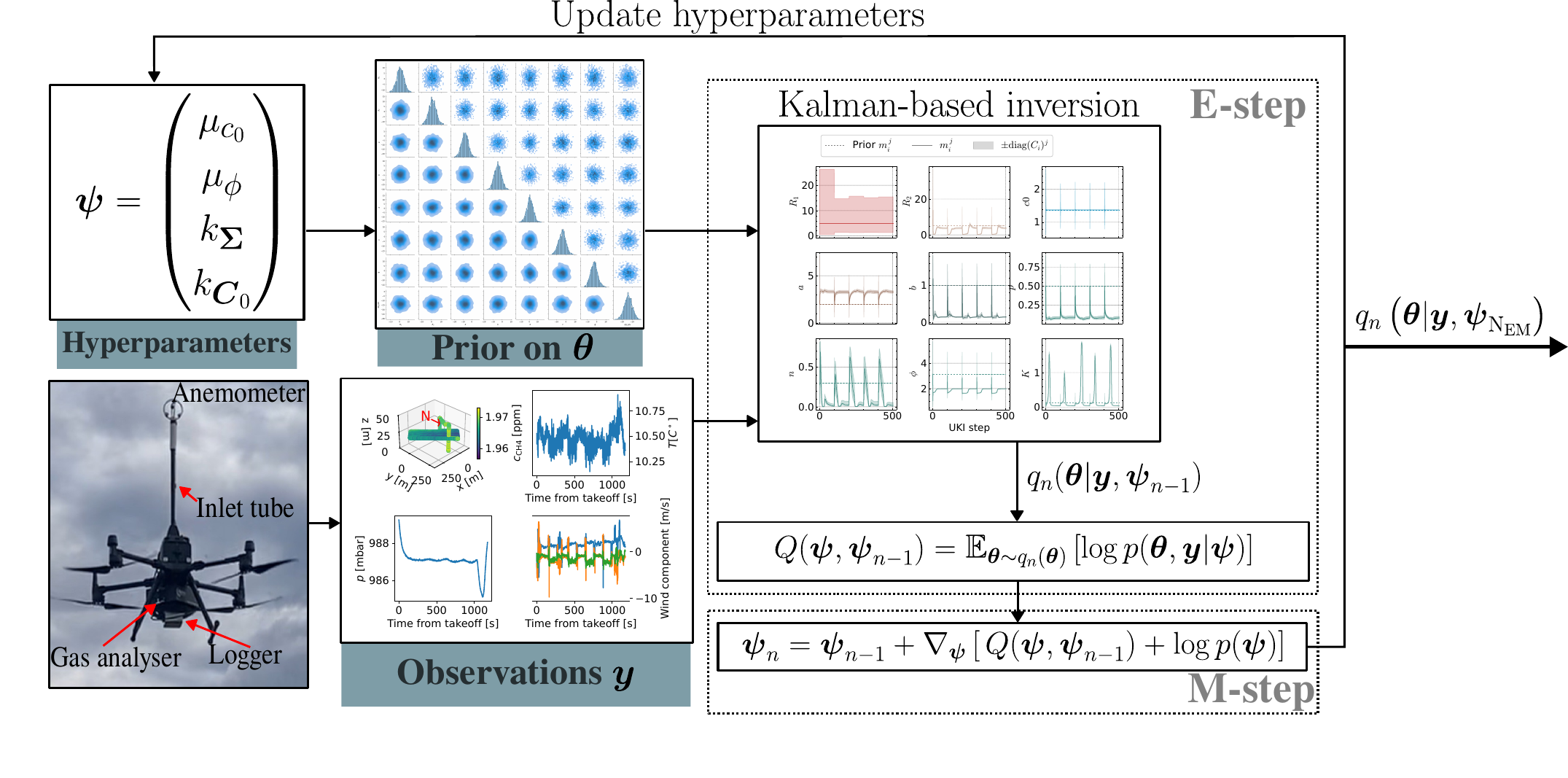}
\caption{Illustration of the workflow for the generalised expectation-maximisation (GEM) algorithm using unscented Kalman inversion (UKI) from \cite{huang2022efficient} for the E-step and SGD for the M-step. UKI takes in the prior $p(\btheta | \bpsi)$ and the measurements to get an approximate posterior. The expectation of $\log p(\btheta, \boldy | \bpsi)$ is computed by Monte Carlo integration with samples from the $n$-th EM iteration of the approximate posterior $q_n(\btheta | \boldy, \bpsi_i)$ and defined as the function $Q(\bpsi_i, \bpsi)$. The hyperparameters were finally optimised to maximise $Q$ with respect the free hyperparameters $\bpsi$. After each EM iteration the updated hyperparameters determines the updated prior which is used to compute an improved approximate posterior.}
\label{fig:da_scheme_illustration}
\end{figure}     

In \eqref{eq:EM_m-step_objective} we approximate the MAP objective by using a Monte Carlo estimate of the integral $Q_n$ given by
\begin{align}
Q(\bpsi, \bpsi_{n-1}) & \approx \frac{1}{S} \sum_i \log\left[p(\boldy | \btheta_i, \bpsi) p(\btheta_i | \bpsi)\right] \\
\label{eq:energy_explicit}
&= -\frac{1}{2}\log|\boldSigma(\bpsi)|-\frac{1}{2S}\sum_i\left(\Vert \boldy - \mathcal{G}(\btheta_i)  \Vert_{\boldSigma(\bpsi)}^2 + \Vert \btheta_i - \boldsymbol{\mu}_0(\bpsi) \Vert_{\mathbf{C}_0(\bpsi)}^2 \right) + C\\
\label{eq:energy_abstract}
&= - \frac{1}{2}\log|\boldSigma(\bpsi)| - \frac{1}{2S} \sum_i\mathcal{E}(\btheta_i, \bpsi) + C,
\end{align}
where $C$ is a constant, $|\boldSigma(\bpsi)|$ is the $\bpsi$-dependent determinant of the observation error covariance matrix, and $\btheta_i \sim q_n(\btheta | \bpsi_{n-1})$ are independent samples drawn from the multivariate Gaussian posterior approximation obtained from the UKI with hyperparameters $\bpsi_{n-1}$. In \eqref{eq:energy_explicit} the mean wind direction adjustment $\mu_{\phi}$ and the background concentration adjustment $\mu_{c_0}$ are contained in the prior mean $\boldsymbol{\mu}_0(\bpsi)$, the observation error covariance scaling factor $k_\boldSigma$ is contained in the observation error covariance $\boldSigma(\bpsi)$, and the prior covariance scaling factor $k_{\boldC_0}$ is contained in the prior covariance $\boldC_0(\bpsi)$. 

By rewriting the objective, the M-step can be cast as gradient descent on a regularised nonlinear least-squares problem
\begin{equation}
\label{eq:nonlinear_least_squares_problem}
\nabla_{\bpsi} \, \ell(\bpsi) = \nabla_{\bpsi} \left[ \frac{1}{2}\log|\boldSigma(\bpsi)| + \frac{1}{2}(\mathbf{x} - \mathbf{x}^\dagger) \mathbf{S}^{-1} (\mathbf{x} - \mathbf{x}^\dagger)\right],
\end{equation}
where
\begin{equation}
\mathbf{x} = \begin{pmatrix}
\mathcal{G}(\btheta)\\
\btheta
\end{pmatrix}, \quad
\mathbf{x}^\dagger(\bpsi) = \begin{pmatrix}
\boldy 
&
\bmu_0(\bpsi)
\end{pmatrix}^T, \quad
\mathbf{S}(\bpsi) = \begin{pmatrix}
\boldSigma & 0 \\
0 & \mathbf{C}_0
\end{pmatrix} = \begin{pmatrix}
\tilde{k}_\boldSigma \boldSigma' & 0 \\
0 & \tilde{k}_{\boldC_0} \boldC_0'
\end{pmatrix}.
\end{equation}
Thus, we compute the M-step using a gradient descent scheme with respect to the objective of the regularised least-squares objective initialized at $\bpsi_n^{(0)}=\bpsi_{n-1}$ for $k=0,\dots,N_\mathrm{M}$ steps
\begin{equation*}
\bpsi_n^{(k+1)} = \bpsi_n^{(k)} - \gamma J_{\bpsi}\ell(\bpsi)\Big\vert_{\bpsi=\bpsi_n^{(k)}},
\end{equation*}
where the Jacobian vector of the regularised least squares objective $J_{\bpsi}\ell(\bpsi)\vert_{\bpsi=\bpsi_n^{(k)}}$ is evaluated at the current hyperparameters $\bpsi_n^{(k)}$ and computed using automatic differentiation \citep{baydin2018automatic}. We used Adam optimiser \citep{kingma2014adam} for computing the gradient descent steps. The complete workflow is given in Alg.\ \ref{alg:GEMUKI}.

\subsubsection{Stochastic gradient descent by stochastic Monte Carlo integration} \label{subsec:SGD_MC_integration}
Before the M-step we draw samples $\{ \btheta_i \}_{i=1}^{N_S}$ where $\btheta_i \sim \mathcal{N}(\boldsymbol{m} | \bpsi_{n-1}, \boldC | \bpsi_{n-1})$ and split these into $N_M$ mini-batches of size $S = N_S / N_M$ where $N_S = S N_M$ is the total number of samples drawn from the approximated posterior and $N_M$ the number of SGD steps per epoch. For each iteration we use the samples from the mini-batch to compute the Monte Carlo estimate of $-Q_n(\bpsi_n, \bpsi_{n-1})$. The variation of the updates is controlled by the learning rate $\lambda$ and the number of samples in each mini-batch $S$. The parameters are updated over multiple epochs where different mini-batches are drawn each epoch. The mini-batches are generated from indexing the original samples by randomly permuting sample indices and splitting these into $N_M$ index vectors such that we only use each of the $N_S$ samples once per epoch.

In this work, we use a constant learning rate and chose $S$ based on how the variance of the Monte Carlo estimate of the $-Q_n(\bpsi_n, \bpsi_{n-1})$ scales with respect to $S$. An example of how the variance of the MC estimate scales with the number of samples used for estimating the integral is shown in Figure\ \ref{fig:Qscaling}. As expected from the optimisation objective in \eqref{eq:EM_m-step_objective}, the spread in $-Q_n(\bpsi_n, \bpsi_{n-1})$ decreases at a rate $1/\sqrt{N_S}$ and decreases between subsequent EM-iterations. Based on the empirical evidence in Figure\ \ref{fig:Qscaling} we deem $S = 10^3$ to be a sufficient number of samples to effectively reduce Monte Carlo error. We updates the hyperparameters over $n_\mathrm{epoch}=5$ where we set the total number of samples $N_S = 2000$ such that we get $N_M = 2$ each epoch.

\subsubsection{Computational cost of GEM-UKI}
The proposed algorithm performs a sequential outer loop corresponding to the number of GEM-iterations $N_\mathrm{GEM}$, and two sequential inner loops corresponding to the E-step which requires the number of UKI steps $T$ and the M-step which requires the product of the number of epochs and SGD steps $N_S$. Each UKI step requires a total of $N_\sigma$ forward model evaluations, where $N_\sigma$ is the number of $\sigma$-points or ensemble members used in the Gaussian quadrature rule to estimate the expectations in the analysis step of the UKI algorithm. UKI is a sequential algorithm as the updated mean and covariance of one step becomes the input of the next. However, the forward model runs in each UKI step can be parallelised with respect to the $\sigma$-points. Similarly, each forward model evaluation in the M-step can be parallelised. Thus, in terms of forward model evaluations we have a computational cost of $\mathcal{O}(N_\mathrm{GEM} \times \left[(T \times N_\sigma / P ) + N_S / P\right] )$ where $P$ is the number of processors.

\subsection{Computing the surface fluxes and emission rates} 
The methane emission rates from the lake and the pingo are estimated based on the respective inferred point source rates. We assume that the point source emission rates represent the emission rate from the pixels for which the point sources are centroids. This means that we assume that the total emission rate from each surface segment, i.e.\ the lake and the pingo, is the sum of the inferred source rates for all emitting pixels (see Section~\ref{sec:locations}) per segment, i.e.\
\begin{equation*}
R_{L,P} = \sum_s\Tilde{R}_{L,P}^{(s)}, 
\end{equation*}
where $\Tilde{R}$ is the constrained source rate and $s$ indexes pixels. The estimated fluxes were obtained by dividing the point-source rate with the pixel area, i.e.\
\begin{equation*}
F_{L,P} = \frac{3.6}{A_\mathrm{pixel}}\Tilde{R}_{L,P}.
\end{equation*}
The subscript $L,P$ indicate whether we use the point sources for the lake ($L$) or the pingo ($P$).

\subsection{Sampling strategy}
Our sampling strategy consists of four different flight patterns; (I) horizontal transects, (II) vertical transects, (III) random sampling, and (IV) vertical profiles. Examples of the flight patterns are shown in Figure\ \ref{fig:concentration_all_flights} (c) where the concentration is indicated by the colour of the scatter plot. The horizontal transects was intended for horizontal coverage to efficiently discover potential sources in the area of interest. For a stationary plume horizontal transects give a horizontal cross-section of the plume which will mainly inform on the cross-wind diffusion. The vertical transects, also referred to as curtain flights \citep{bolek2026}, flown downwind from the source of interest informs on the vertical transport and can be used to detect upwind sources. The vertical transects example in Figure\ \ref{fig:concentration_all_flights} (c) clearly shows that we capture a source signal close to the ground and indicate the vertical component of the mixing length. Vertical profiles are intended to match a simplified, one dimensional representation of the atmospheric boundary layer \citep{stull2012introduction} and to inform on the vertical profiles of the horizontal wind speed and eddy diffusivities. Both random sampling and vertical profiles have been used in a previous study for surface flux estimation assuming a horizontally homogeneous surface flux  \citep{pirk2022inferring}.

\subsection{Synthetic experiments}\label{subsec:methods_synth}
To validate our workflow we carried out synthetic experiments for all flights where real measurements were replaced by synthetic measurements. The synthetic measurements were generated by
\begin{equation}
\boldy = \mathcal{G}(\btheta_\mathrm{sol}) + \bolderror, \quad \bolderror \sim \mathcal{N}(\mathbf{0}, \boldsymbol{E})
\end{equation}
where the true parameters $\btheta_\mathrm{sol}$ determines the true measurements $\mathcal{G}(\btheta_\mathrm{sol})$, and the true noise vector $\bolderror$ was sampled from a Gaussian parametrised by zero mean and the true synthetic observation error covariance matrix
\begin{equation*}
\boldsymbol{E} = \begin{pmatrix}
\sigma_{e, \phi}^2 \boldsymbol{I}_{M_\phi} & \dots & \boldsymbol{0} \\
\vdots & \sigma_{e, U}^2 \boldsymbol{I}_{M_U} & \vdots \\
\boldsymbol{0} & \hdots & \sigma_{e, c}^2 \boldsymbol{I}_{M_c}
\end{pmatrix}
\end{equation*}
determined by true observation error standard deviations
\begin{align}
\label{eq:std_noise_synth_measurements_winddir}
\sigma_{e, \phi}   &= 0.01 \, \mathrm{rad}\\
\label{eq:std_noise_synth_measurements_windspeed}
\sigma_{e, U} &= 1.5 \, \mathrm{m}\, \mathrm{s}^{-1}\\
\label{eq:std_noise_synth_measurements_concentration}
\sigma_{e, c}     &= 0.5 \, \mathrm{mg} \, \mathrm{m}^{-3}.
\end{align}

To test the robustness of the inversion algorithm in the synthetic case, we use the same prior median for all flights, and set the prior covariance for the unconstrained parameters to the identity matrix
\begin{equation*}
\boldC_{\mathrm{synth}, 0} = \begin{pmatrix}
\sigma_{\mathrm{synth}, R_1}^2 & \hdots & 0\\
\vdots & \ddots & \vdots\\
0 & \hdots & \sigma_{\mathrm{synth}, K}^2
\end{pmatrix} = \mathbf{I}_{d_{\btheta}}.
\end{equation*}
For inference we set the assumed observation error covariance matrix to
\begin{equation}
    \boldSigma_{\mathrm{synth}} = \mathrm{diag}\left(\left[\sigma_{\mathrm{synth}, \gamma}^2\mathbf{1}_{M_\phi}, \, \sigma_{\mathrm{synth}, \epsilon}^2\mathbf{1}_{M_U}, \, \sigma_{\mathrm{synth}, \eta}^2\mathbf{1}_{M_c} \right]\right)
\end{equation}
where the assumed synthetic observation error standard deviations
\begin{align*}
\sigma_{\mathrm{synth}, \phi} &= 1 \, \mathrm{rad}\\
\sigma_{\mathrm{synth}, U}    &= 2 \, \mathrm{m}\, \mathrm{s}^{-1}\\
\sigma_{\mathrm{synth}, c}    &= 0.05 \, \mathrm{mg} \, \mathrm{m}^{-3}.
\end{align*}

\section{Results}\label{sec:results}
In this work, we estimated methane fluxes from both synthetic and real measurements assuming non-negative source rates. Thus, we assumed absence of sinks and that the surface flux is zero where there are no point sources. For a fair comparison between the synthetic and real experiments, we used the real measurement locations for generating synthetic measurements, and the same algorithmic hyperparameters. Beyond uncertain parameters and hyperparameters, the forward model error is zero in the synthetic problem. As such, the results from the synthetic experiments help indicate if it is feasible to estimate the surface flux using UKI and GEM-UKI with a mismatch between assumed and true observation error standard deviation, for a relatively low signal to noise ratio, and that we use the same prior mean for all flights. 

\subsection{Inversion of synthetic measurements}\label{subsec:results_synth}
\vspace{-0.5cm}
\begin{figure}[H]
\centering
\setlength{\tabcolsep}{0.01\textwidth}
\renewcommand{\arraystretch}{0.001}
\begin{table}[H]
\centering
\begin{tabular}{cc}
\rotatebox[origin=c]{90}{UKI} & \includegraphics[width=0.9\textwidth, valign=c, trim={0 1.7cm 0 0}, clip]{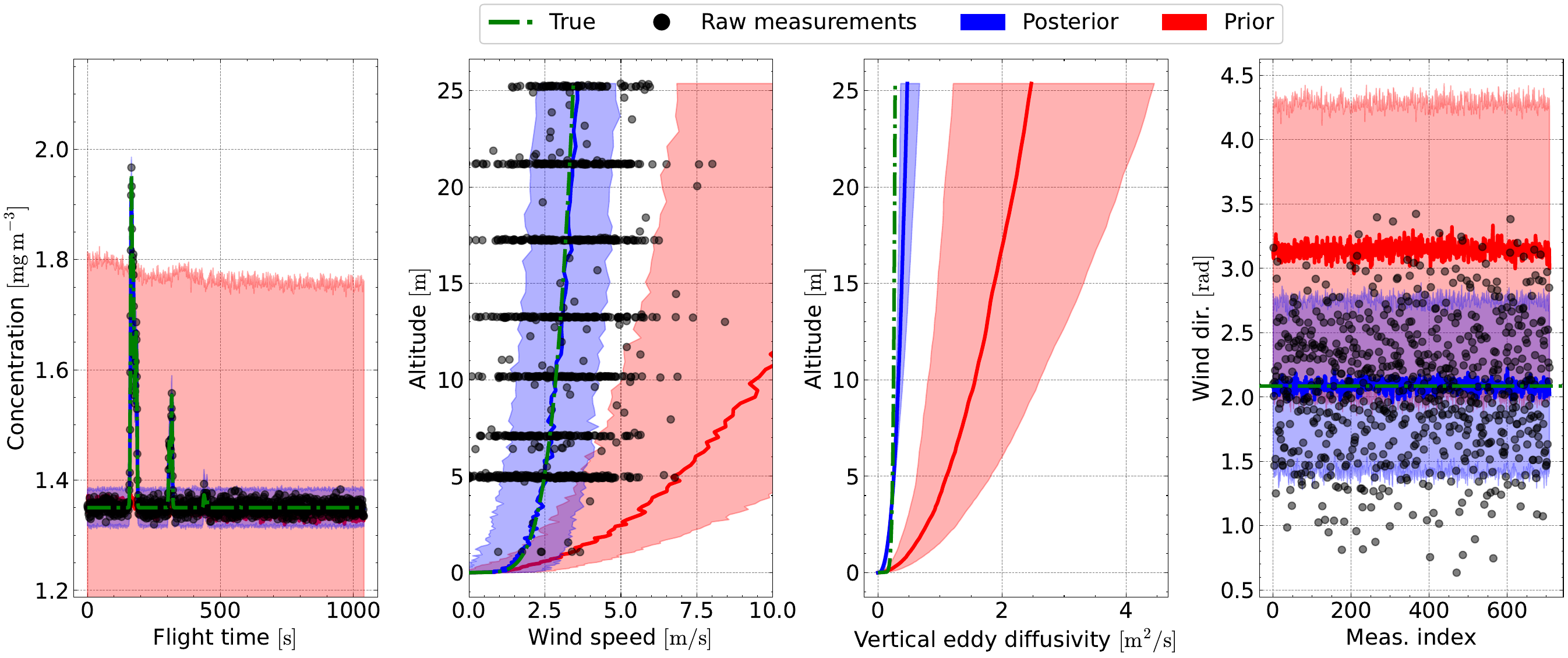} \\
\rotatebox[origin=c]{90}{GEM-UKI} & \includegraphics[width=0.9\textwidth, valign=c, trim={0 0 0 1.5cm}, clip]{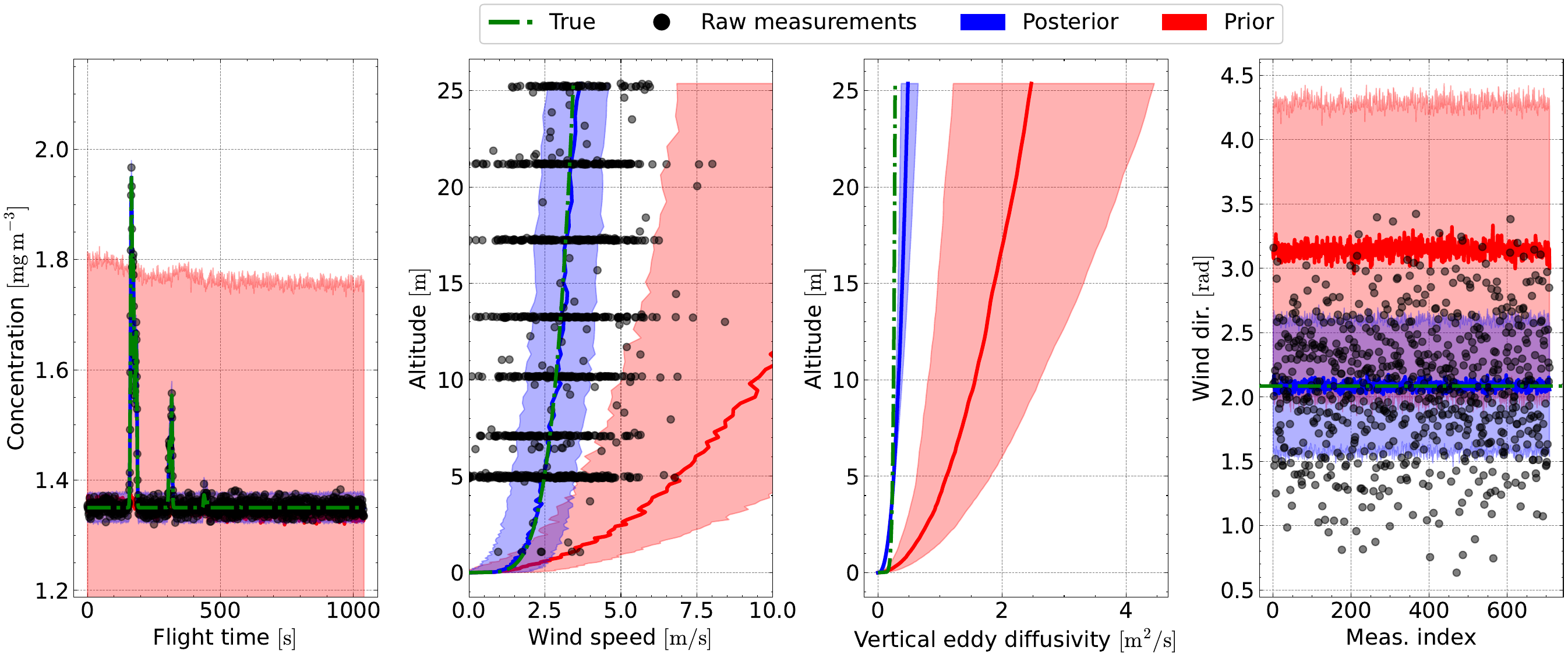}
\end{tabular}
\end{table}
\vspace{-0.5cm}
\caption{The figure shows a comparison of prior, UKI posterior (first row), and GEM-UKI posterior (second row) predictions of measurements from flight 12. The true synthetic measurements are represented by the dash-dotted line (green), and the filled region is the $[q_{0.25},q_{0.75}]$ quantile intervals estimated with $10^3$ samples for prior (red) and posterior (blue). Raw measurements are given by the dots (black).}
\label{fig:results_predictions_synthetic}
\end{figure} 
The predicted noisy concentration, wind speed, and wind direction from the prior, UKI- and GEM-UKI posterior inferred from the synthetic measurements from flight 12 are shown in Figure \ref{fig:results_predictions_synthetic}. The true noiseless predictions $\mathcal{G}(\btheta_\mathrm{sol})$ are shown as green dash-dotted lines, the prior predictions are indicated by the red region, and the posterior predictions are indicated by the blue region. The raw synthetic measurements $\mathcal{G}(\btheta_\mathrm{sol}) + \bolderror$ are given by the black dots. For comparison, we show the UKI posterior in the upper row and the GEM-UKI posterior in the lower row of Figure \ref{fig:results_predictions_synthetic}.

Compared to the prior, the posterior predictive interval from both UKI and GEM-UKI matches the measurements and covers the prediction based on the true parameters $\mathcal{G}(\btheta_\mathrm{sol})$. This example shows that it is possible to solve the flux estimation problem with low prediction bias and high confidence from a real flight pattern given zero model mismatch, despite assuming higher than true observation error. The example also shows that the GEM-UKI predictions are more confident than the UKI predictions. The bias of the vertical eddy diffusivity is not surprising as there is a nonlinear dependency on $n$ and little information about the parameters $\{b, n\}$ in the concentration signal which is the only modality containing information about these parameters. 

\begin{table}[H]
\caption{Methane emissions and flux estimates for the lake an the pingo inferred from measurements taken during each flight. The uncertainties of these estimates are given by $\tilde{\boldsymbol{\theta}}_{q_{0.5}} (+ |\tilde{\boldsymbol{\theta}}_{q_{0.75}} - \tilde{\boldsymbol{\theta}}_{q_{0.5}}|, - |\tilde{\boldsymbol{\theta}}_{q_{0.5}} - \tilde{\boldsymbol{\theta}}_{q_{0.25}}|)$ as the approximate posterior of the constrained parameters is not symmetric. The last column distinguishes between flights where measurement were taken up- or downwind with respect the lake (L) and pingo (P). The true source rate for the lake $R_L^\mathrm{true} = 774.0 \, [\mathrm{g} \, \mathrm{h}^{-1}]$ and the pingo $R_P^\mathrm{true} = 612.0 \, [\mathrm{g} \, \mathrm{h}^{-1}]$, and the true lake and pingo flux $F_L^\mathrm{true} = 25.7 \, [\mathrm{g} \, \mathrm{h}^{-1}]$ and $F_P^\mathrm{true} 25.7 \, [\mathrm{g} \, \mathrm{h}^{-1}]$.}
\label{tab:final_methane emissions_synth}
\begin{tabular}{cccccc}
\toprule
 & $F_{L} \, [\mathrm{g}\, \mathrm{m}^{-2} \, \mathrm{h}^{-1}]$ & $R_L \,[\mathrm{g} \, \mathrm{h}^{-1}]$ & $F_{P} \, [\mathrm{g}\, \mathrm{m}^{-2} \, \mathrm{h}^{-1}]$ & $R_P \,[\mathrm{g} \, \mathrm{h}^{-1}]$ & L/P up-/downwind \\
Flight &  &  &  &  &  \\
\midrule
1 & $39.8 \, (21.8,69.6)$ & $948.1 \, (518.4,1656.5)$ & $52.4 \, (29.1,85.1)$ & $1577.1 \, (874.8,2561.6)$ & down/down \\
2 & $53.7 \, (31.7,81.0)$ & $1277.1 \, (755.0,1928.5)$ & $51.8 \, (30.6,81.1)$ & $1558.6 \, (921.9,2439.7)$ & up/up \\
3 & $45.9 \, (25.9,76.4)$ & $1092.7 \, (617.3,1818.6)$ & $50.9 \, (29.6,81.0)$ & $1531.2 \, (892.4,2437.5)$ & down/down \\
4 & $45.2 \, (25.7,68.9)$ & $1074.7 \, (610.8,1640.8)$ & $52.5 \, (30.0,84.1)$ & $1579.4 \, (903.2,2532.8)$ & down/up \\
5 & $35.0 \, (20.1,62.1)$ & $833.9 \, (478.7,1478.7)$ & $52.1 \, (30.5,85.6)$ & $1567.7 \, (917.0,2577.5)$ & down/up \\
6 & $50.8 \, (32.1,81.6)$ & $1209.3 \, (763.1,1941.9)$ & $52.6 \, (32.3,81.2)$ & $1583.5 \, (972.7,2443.7)$ & up/down \\
7 & $29.7 \, (27.2,32.4)$ & $707.9 \, (647.2,771.9)$ & $34.2 \, (28.6,40.8)$ & $1028.8 \, (860.2,1229.0)$ & down/down \\
8 & $35.5 \, (20.5,59.8)$ & $845.7 \, (487.9,1423.1)$ & $52.8 \, (30.1,83.9)$ & $1589.3 \, (905.6,2524.5)$ & down/down \\
9 & $49.9 \, (29.2,82.1)$ & $1187.6 \, (695.0,1955.1)$ & $45.5 \, (26.3,77.4)$ & $1370.3 \, (790.7,2328.9)$ & down/down \\
10 & $34.9 \, (18.6,61.8)$ & $829.7 \, (441.8,1470.0)$ & $50.3 \, (25.9,82.2)$ & $1513.7 \, (779.7,2473.1)$ & down/up \\
11 & $46.4 \, (24.2,83.6)$ & $1104.8 \, (575.5,1988.8)$ & $50.9 \, (26.5,87.4)$ & $1531.1 \, (797.3,2631.7)$ & down/up \\
12 & $27.8 \, (25.9,29.9)$ & $660.9 \, (616.3,711.6)$ & $54.9 \, (32.5,84.1)$ & $1651.1 \, (977.4,2531.3)$ & down/up \\
13 & $24.3 \, (23.5,25.2)$ & $579.5 \, (559.8,600.0)$ & $50.9 \, (30.5,84.4)$ & $1533.2 \, (918.4,2541.9)$ & down/up \\
\bottomrule
\end{tabular}
\end{table}

In Table \ref{tab:final_methane emissions_synth} we show the estimated lake and pingo fluxes and source rates. The true synthetic fluxes and source rates correspond directly to the point-source rates that were used to generate the synthetic measurements. We also indicate whether the measurement were taken up- or downwind with respect to the lake and pingo as we expect not to get any updates on sources downwind of the measurements. The uncertainty of the estimates is given by the quantile interval $(q_{0.25}, q_{0.75})$. Most of the flights are characterised by highly uncertain source rate estimates but a certain flights provide a basis for well-calibrated methane flux estimates with quantified uncertainties, i.e.\ flight 7, 12 and 13 for the lake and flight 7 for the pingo.

\begin{table}[H]
\caption{The negative type-II MAP objective $\ell(q, \boldsymbol{\psi})$ for sampling distribution $q$ and hyperparameters $\bpsi$, and the skill score of the mean continuous ranked probability score (CRPSS) for the rolling average of all flights comparing prior, UKI- and GEM-UKI posterior scores for each modality separately and all modalities combined (Tot.). The window size was set to 10.}
\label{tab:crpss_typeiimap_synth}
\begin{tabular}{cccccccccccc}
\toprule
 & \multicolumn{3}{c}{Neg. type-II MAP objective} & \multicolumn{8}{c}{CRPSS} \\
 & Prior & UKI & GEM-UKI & \multicolumn{4}{c}{UKI} & \multicolumn{4}{c}{GEM-UKI} \\
 & $\ell(p_0, \boldsymbol{\psi}_0)$ & $\ell(q_1, \boldsymbol{\psi}_0)$ & $\ell(q_{N_\mathrm{EM}}, \boldsymbol{\psi}_{N_\mathrm{EM}})$ & $\phi_{0}$ & $U_{0}$ & $c_{0}$ & $\mathrm{Tot.}_{0}$ & $\phi_{N_\mathrm{EM}}$ & $U_{N_\mathrm{EM}}$ & $c_{N_\mathrm{EM}}$ & $\mathrm{Tot.}_{N_\mathrm{EM}}$ \\
F\# &  &  &  &  &  &  &  &  &  &  &  \\
\midrule
1 & $1.4 \times 10^{5}$ & $1.2 \times 10^{3}$ & $5.4 \times 10^{2}$ & 0.43 & 0.88 & 0.90 & 0.74 & 0.49 & 0.88 & 0.92 & 0.76 \\
2 & $1.3 \times 10^{5}$ & $1.2 \times 10^{3}$ & $8.3 \times 10^{2}$ & 0.41 & 0.90 & 0.90 & 0.74 & 0.47 & 0.90 & 0.92 & 0.76 \\
3 & $2.1 \times 10^{5}$ & $9.7 \times 10^{2}$ & $5.3 \times 10^{2}$ & 0.41 & 0.91 & 0.90 & 0.74 & 0.46 & 0.91 & 0.92 & 0.77 \\
4 & $8.5 \times 10^{4}$ & $8.5 \times 10^{2}$ & $3.8 \times 10^{2}$ & 0.37 & 0.81 & 0.90 & 0.69 & 0.43 & 0.82 & 0.92 & 0.72 \\
5 & $3.8 \times 10^{5}$ & $7.7 \times 10^{2}$ & $3.4 \times 10^{2}$ & 0.39 & 0.92 & 0.90 & 0.74 & 0.45 & 0.92 & 0.92 & 0.76 \\
6 & $8.2 \times 10^{4}$ & $9.0 \times 10^{2}$ & $4.8 \times 10^{2}$ & 0.73 & 0.80 & 0.91 & 0.81 & 0.76 & 0.81 & 0.93 & 0.83 \\
7 & $9.5 \times 10^{4}$ & $8.2 \times 10^{2}$ & $1.9 \times 10^{2}$ & 0.83 & 0.76 & 0.92 & 0.83 & 0.84 & 0.76 & 0.94 & 0.85 \\
8 & $1.0 \times 10^{5}$ & $1.1 \times 10^{3}$ & $4.6 \times 10^{2}$ & 0.74 & 0.84 & 0.90 & 0.83 & 0.77 & 0.84 & 0.92 & 0.84 \\
9 & $2.5 \times 10^{5}$ & $1.3 \times 10^{3}$ & $7.1 \times 10^{2}$ & 0.75 & 0.91 & 0.91 & 0.85 & 0.78 & 0.91 & 0.92 & 0.87 \\
10 & $8.7 \times 10^{4}$ & $1.1 \times 10^{3}$ & $6.0 \times 10^{2}$ & 0.54 & 0.83 & 0.91 & 0.76 & 0.58 & 0.84 & 0.92 & 0.78 \\
11 & $1.4 \times 10^{5}$ & $8.8 \times 10^{2}$ & $2.7 \times 10^{2}$ & 0.48 & 0.88 & 0.91 & 0.76 & 0.54 & 0.88 & 0.93 & 0.78 \\
12 & $8.4 \times 10^{4}$ & $7.5 \times 10^{2}$ & $3.2 \times 10^{2}$ & 0.54 & 0.82 & 0.90 & 0.75 & 0.58 & 0.82 & 0.92 & 0.77 \\
13 & $1.0 \times 10^{5}$ & $8.9 \times 10^{2}$ & $3.7 \times 10^{2}$ & 0.51 & 0.79 & 0.90 & 0.74 & 0.56 & 0.80 & 0.92 & 0.76 \\
\bottomrule
\end{tabular}
\end{table}

In Table \ref{tab:crpss_typeiimap_synth} we evaluate the approximated posteriors from all flights with the CRPSS, i.e. the skill score \citep{Murphy1988} from of the continuous ranked probability score \citep[CRPS;][]{Gneiting01032007}, for each modality individually, the mean CRPSS over all modalities, and the type-II MAP estimate for the prior, UKI posterior and GEM-UKI posterior. The CRPS was evaluated using the rolling average of the measurements such that the effective sampling rate was reduced from $1 \, \mathrm{Hz}$ to $0.1 \, \mathrm{Hz}$ to improve the agreement in the time scale between the time-averaged model assumptions and the measurements for evaluation of our estimates. Both UKI and GEM-UKI have high CRPSSs. GEM-UKI show consistently higher scores across all flights compared to the UKI estimates in terms of type-II MAP objective and total CRPSS. The CRPSS for individual modalities only have a few exceptions where the UKI and GEM-UKI scores are equal, otherwise all GEM-UKI scores are higher than UKI. 

\subsection{Inversion of real measurements}\label{subsec:results_real}

\vspace{-0.5cm}
\begin{figure}[H]
\centering
\setlength{\tabcolsep}{0.01\textwidth}
\renewcommand{\arraystretch}{0.001}
\begin{table}[H]
\centering
\begin{tabular}{cc}
\rotatebox[origin=c]{90}{UKI} & \includegraphics[width=0.9\textwidth, valign=c, trim={0 1.7cm 0 0}, clip]{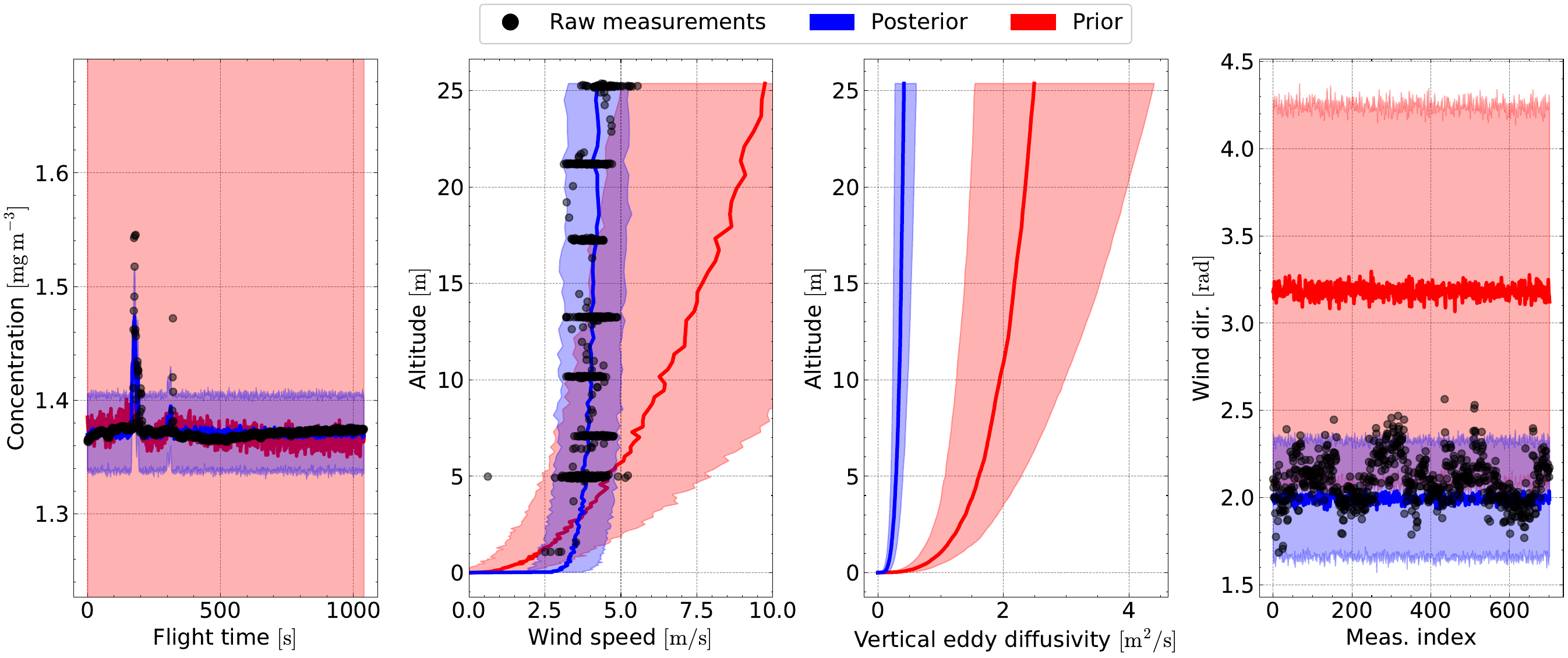} \\
\rotatebox[origin=c]{90}{GEM-UKI} & \includegraphics[width=0.9\textwidth, valign=c, trim={0 0 0 1.5cm}, clip]{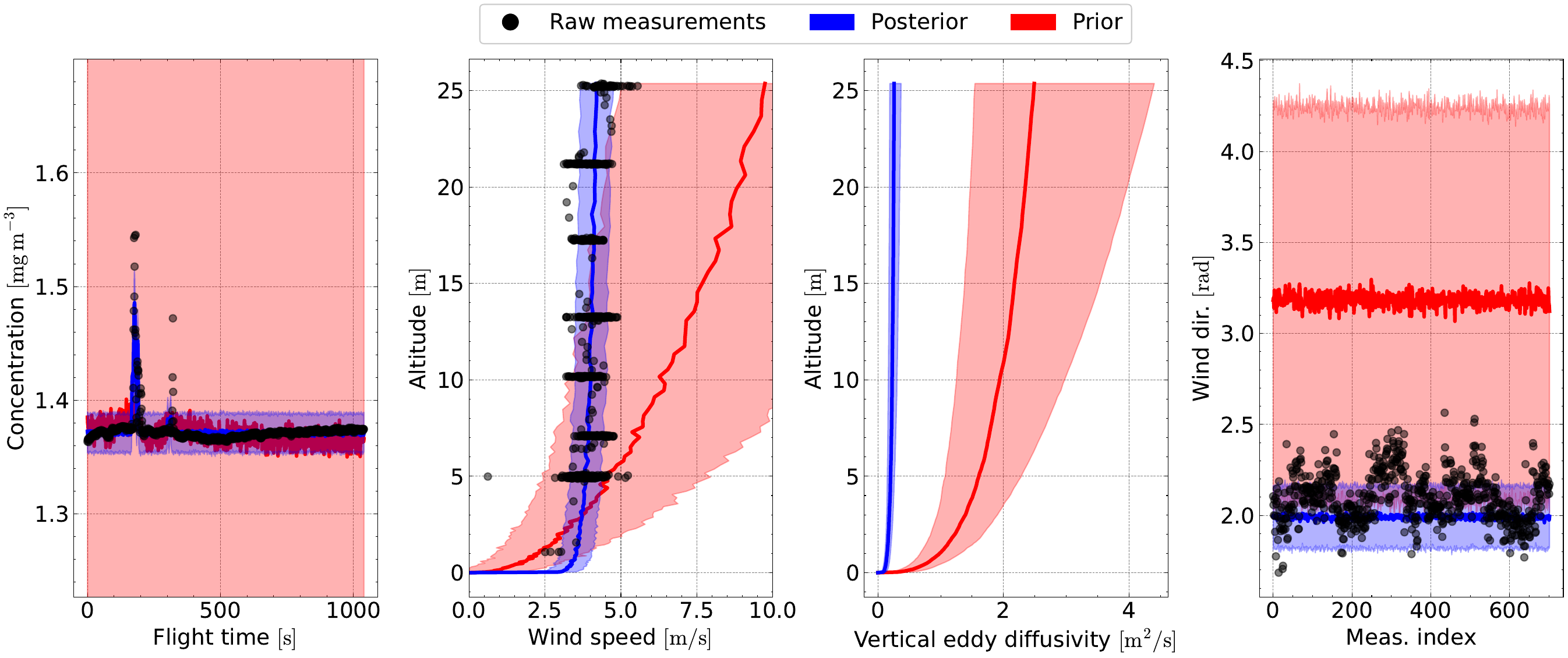}
\end{tabular}
\end{table}
\vspace{-0.5cm}
\caption{The figure shows a comparison of prior, UKI posterior (first row), and GEM-UKI posterior (second row) predictions of measurements from flight 12. The filled region is the $[q_{0.25},q_{0.75}]$ quantile intervals estimated with $10^3$ samples for prior (red) and posterior (blue). Raw measurements are given by the dots (black).}
\label{fig:results_predictions_real}
\end{figure}

The predictions of the concentration, wind speed, and wind direction from the posterior inferred from the real measurements are shown in Figure \ref{fig:results_predictions_real}. The difference of fit compared to the synthetic case is expected as the forward model and observation error model are only approximate representations of reality. The peaks in the concentration signal that represents the atmospheric signature from ebullition is present in the predicted methane concentration at approximately the same time as the real measurements which means that ebullition is captured in the inferred source rate. The predictions from the posterior show strong improvement compared to the prior as the peak locations and scale resembles the raw measurements, and the background concentration is appropriately scaled. The reduction in uncertainty of both the UKI and GEM-UKI predictions exceeds the scale of the plot, which is at least $\approx 0.15 \mathrm{mg}\,\mathrm{m}^{-3}$. Additionally, the GEM-UKI quantile interval is almost halved compared to the UKI interval. Both the UKI and GEM-UKI concentration predictions does not cover the raw measurements with the highest methane densities which imply that the estimated source rates are conservative as long as the effective diffusion is not exaggerated.

\begin{table}[H]
\caption{Methane emissions and flux estimates for the lake an the pingo inferred from measurements taken during each flight. The uncertainties of these estimates are given by $\tilde{\boldsymbol{\theta}}_{q_{0.5}} (+ |\tilde{\boldsymbol{\theta}}_{q_{0.75}} - \tilde{\boldsymbol{\theta}}_{q_{0.5}}|, - |\tilde{\boldsymbol{\theta}}_{q_{0.5}} - \tilde{\boldsymbol{\theta}}_{q_{0.25}}|)$ as the approximate posterior of the constrained parameters is not symmetric. The last column distinguishes between flights where measurement were taken up- or downwind with respect the lake (L) and pingo (P).}
\label{tab:final_methane emissions_real}
\begin{tabular}{cccccc}
\toprule
 & $F_{L} \, [\mathrm{g}\, \mathrm{m}^{-2} \, \mathrm{h}^{-1}]$ & $R_L \,[\mathrm{g} \, \mathrm{h}^{-1}]$ & $F_{P} \, [\mathrm{g}\, \mathrm{m}^{-2} \, \mathrm{h}^{-1}]$ & $R_P \,[\mathrm{g} \, \mathrm{h}^{-1}]$ & L/P up-/downwind \\
Flight &  &  &  &  &  \\
\midrule
1 & $13.6 \, (6.7,25.6)$ & $323.3 \, (160.6,608.9)$ & $24.3 \, (12.4,45.4)$ & $732.0 \, (373.7,1365.5)$ & down/down \\
2 & $24.9 \, (9.9,53.1)$ & $592.9 \, (236.6,1264.3)$ & $26.9 \, (11.1,61.1)$ & $809.2 \, (334.0,1838.4)$ & up/up \\
3 & $22.9 \, (13.2,40.3)$ & $544.2 \, (315.1,959.7)$ & $26.7 \, (14.5,45.6)$ & $803.4 \, (435.5,1371.4)$ & down/down \\
4 & $25.1 \, (12.3,44.9)$ & $597.3 \, (291.8,1068.2)$ & $25.7 \, (12.2,51.7)$ & $772.7 \, (366.7,1555.0)$ & down/up \\
5 & $4.2 \, (2.3,7.8)$ & $100.3 \, (55.3,186.3)$ & $26.8 \, (12.1,52.5)$ & $807.3 \, (364.9,1581.1)$ & down/up \\
6 & $25.5 \, (11.6,55.7)$ & $606.5 \, (276.3,1326.7)$ & $24.6 \, (10.9,57.0)$ & $740.4 \, (326.9,1715.3)$ & up/down \\
7 & $35.4 \, (17.0,68.7)$ & $841.8 \, (404.3,1634.4)$ & $1.5 \, (1.1,2.0)$ & $44.7 \, (34.3,59.3)$ & down/down \\
8 & $20.1 \, (16.9,23.9)$ & $479.3 \, (402.7,568.5)$ & $26.4 \, (20.3,33.9)$ & $795.6 \, (610.0,1020.4)$ & down/down \\
9 & $24.5 \, (13.6,43.6)$ & $583.3 \, (324.6,1036.5)$ & $22.7 \, (11.6,42.4)$ & $684.6 \, (348.0,1276.0)$ & down/down \\
10 & $17.5 \, (9.7,35.0)$ & $417.6 \, (231.0,833.5)$ & $27.3 \, (13.9,52.0)$ & $822.7 \, (418.9,1564.2)$ & down/up \\
11 & $19.0 \, (10.0,35.1)$ & $452.4 \, (237.0,834.8)$ & $26.3 \, (13.8,47.3)$ & $791.7 \, (415.1,1424.2)$ & down/up \\
12 & $15.6 \, (8.7,28.0)$ & $372.0 \, (206.1,667.1)$ & $25.0 \, (11.5,50.0)$ & $751.8 \, (346.5,1505.9)$ & down/up \\
13 & $0.3 \, (0.2,0.5)$ & $8.0 \, (5.2,12.2)$ & $25.3 \, (11.1,54.3)$ & $762.7 \, (335.1,1633.1)$ & down/up \\
\bottomrule
\end{tabular}
\end{table}

The estimated source rates and flux estimates from the lake and the pingo inferred from the real measurements are given in Table\ \ref{tab:final_methane emissions_real} in the same format as the synthetic cases. The column describing whether measurements were taken up- or downwind of the lake and pingo is identical to Table~\ref{tab:final_methane emissions_synth} because the median wind directions were used to generate the synthetic measurements. As indicated by the synthetic cases, most of the flights are characterised by highly uncertain source rate estimates in the real cases. However, in addition to the few flights that stuck out as more informative in the synthetic cases, i.e.\ flight 7, 12 and 13 for the lake and flight 7 for the pingo, flight 5, 10 and 8 for the lake and flight 8 for the pingo stick out as more informative than their synthetic versions. A noticeable difference between the synthetic and real cases is that the concentration measurements in the synthetic cases are significantly more noisy by design to test the effect of hyperparameter misspecification. 

\begin{table}[H]
\caption{The negative type-II MAP objective $\ell(q, \boldsymbol{\psi})$ for sampling distribution $q$ and hyperparameters $\bpsi$, and the skill score of the mean continuous ranked probability score (CRPSS) for the rolling average of all flights comparing prior, UKI- and EM-UKI posterior scores for each modality separately and for all modalities combined (Tot.). The window size was set to 10.}
\label{tab:crpss_typeiimap_real}
\begin{tabular}{cccccccccccc}
\toprule
 & \multicolumn{3}{c}{Neg. type-II MAP objective} & \multicolumn{8}{c}{CRPSS} \\
 & Prior & UKI & GEM-UKI & \multicolumn{4}{c}{UKI} & \multicolumn{4}{c}{GEM-UKI} \\
 & $\ell(p_0, \boldsymbol{\psi}_0)$ & $\ell(q_1, \boldsymbol{\psi}_0)$ & $\ell(q_{N_\mathrm{EM}}, \boldsymbol{\psi}_{N_\mathrm{EM}})$ & $\phi_{0}$ & $U_{0}$ & $c_{0}$ & $\mathrm{Tot.}_{0}$ & $\phi_{N_\mathrm{EM}}$ & $U_{N_\mathrm{EM}}$ & $c_{N_\mathrm{EM}}$ & $\mathrm{Tot.}_{N_\mathrm{EM}}$ \\
F\# &  &  &  &  &  &  &  &  &  &  &  \\
\midrule
1 & $1.3 \times 10^{5}$ & $-2.6 \times 10^{2}$ & $-7.9 \times 10^{2}$ & 0.71 & 0.86 & 0.91 & 0.82 & 0.75 & 0.87 & 0.93 & 0.85 \\
2 & $4.6 \times 10^{5}$ & $4.1 \times 10^{2}$ & $-6.4 \times 10^{2}$ & 0.72 & 0.92 & 0.91 & 0.85 & 0.81 & 0.93 & 0.94 & 0.89 \\
3 & $1.6 \times 10^{5}$ & $-1.3 \times 10^{2}$ & $-7.8 \times 10^{2}$ & 0.70 & 0.87 & 0.91 & 0.82 & 0.77 & 0.88 & 0.94 & 0.86 \\
4 & $6.9 \times 10^{4}$ & $-7.4 \times 10^{2}$ & $-1.7 \times 10^{3}$ & 0.66 & 0.66 & 0.91 & 0.74 & 0.76 & 0.70 & 0.94 & 0.80 \\
5 & $2.4 \times 10^{5}$ & $-7.7 \times 10^{2}$ & $-1.4 \times 10^{3}$ & 0.69 & 0.89 & 0.91 & 0.83 & 0.77 & 0.91 & 0.94 & 0.87 \\
6 & $8.0 \times 10^{4}$ & $-6.1 \times 10^{2}$ & $-1.1 \times 10^{3}$ & 0.88 & 0.62 & 0.91 & 0.80 & 0.90 & 0.63 & 0.94 & 0.82 \\
7 & $8.7 \times 10^{4}$ & $-3.7 \times 10^{1}$ & $-7.6 \times 10^{0}$ & 0.92 & 0.31 & 0.89 & 0.71 & 0.92 & 0.31 & 0.89 & 0.71 \\
8 & $9.7 \times 10^{4}$ & $-4.1 \times 10^{2}$ & $-6.8 \times 10^{2}$ & 0.88 & 0.64 & 0.90 & 0.81 & 0.89 & 0.64 & 0.91 & 0.81 \\
9 & $2.3 \times 10^{5}$ & $-3.5 \times 10^{2}$ & $-1.4 \times 10^{3}$ & 0.88 & 0.88 & 0.91 & 0.89 & 0.90 & 0.89 & 0.94 & 0.91 \\
10 & $7.6 \times 10^{4}$ & $-3.5 \times 10^{2}$ & $-1.5 \times 10^{3}$ & 0.75 & 0.80 & 0.90 & 0.82 & 0.81 & 0.84 & 0.94 & 0.86 \\
11 & $1.0 \times 10^{5}$ & $-7.8 \times 10^{2}$ & $-1.9 \times 10^{3}$ & 0.79 & 0.87 & 0.90 & 0.86 & 0.85 & 0.90 & 0.94 & 0.90 \\
12 & $7.7 \times 10^{4}$ & $-8.8 \times 10^{2}$ & $-2.3 \times 10^{3}$ & 0.77 & 0.82 & 0.91 & 0.83 & 0.84 & 0.88 & 0.95 & 0.89 \\
13 & $9.0 \times 10^{4}$ & $-1.0 \times 10^{3}$ & $-2.9 \times 10^{3}$ & 0.80 & 0.77 & 0.90 & 0.83 & 0.87 & 0.86 & 0.95 & 0.89 \\
\bottomrule
\end{tabular}
\end{table}

In Table \ref{tab:crpss_typeiimap_real}, we present the negative type-II MAP estimates for the prior, UKI posterior, and GEM-UKI posterior inferred from the real measurements. To fairly compare results, we computed the CRPSS in the real cases in the same manner as the synthetic cases. We also include the scores per modality to be able to evaluate how each modality contribute to the total score. The CRPSS for the real cases show high scores for the concentration measurements for both posterior estimates and GEM-UKI gives consistently better scores, up to $0.05$, than UKI. The overall total score is also higher for GEM-UKI, up to $0.06$, compared to the UKI estimates. GEM-UKI has consistently lower negative type-II MAP estimates, at most $1050$ lower, except for flight 7 where GEM-UKI is only $29.4$ higher. However, the relative improvement over the prior for flight 7 is approximately equal. 

\subsection{Transport-aware inference}

\begin{figure}[H]
\centering
\includegraphics[width=0.8\linewidth]{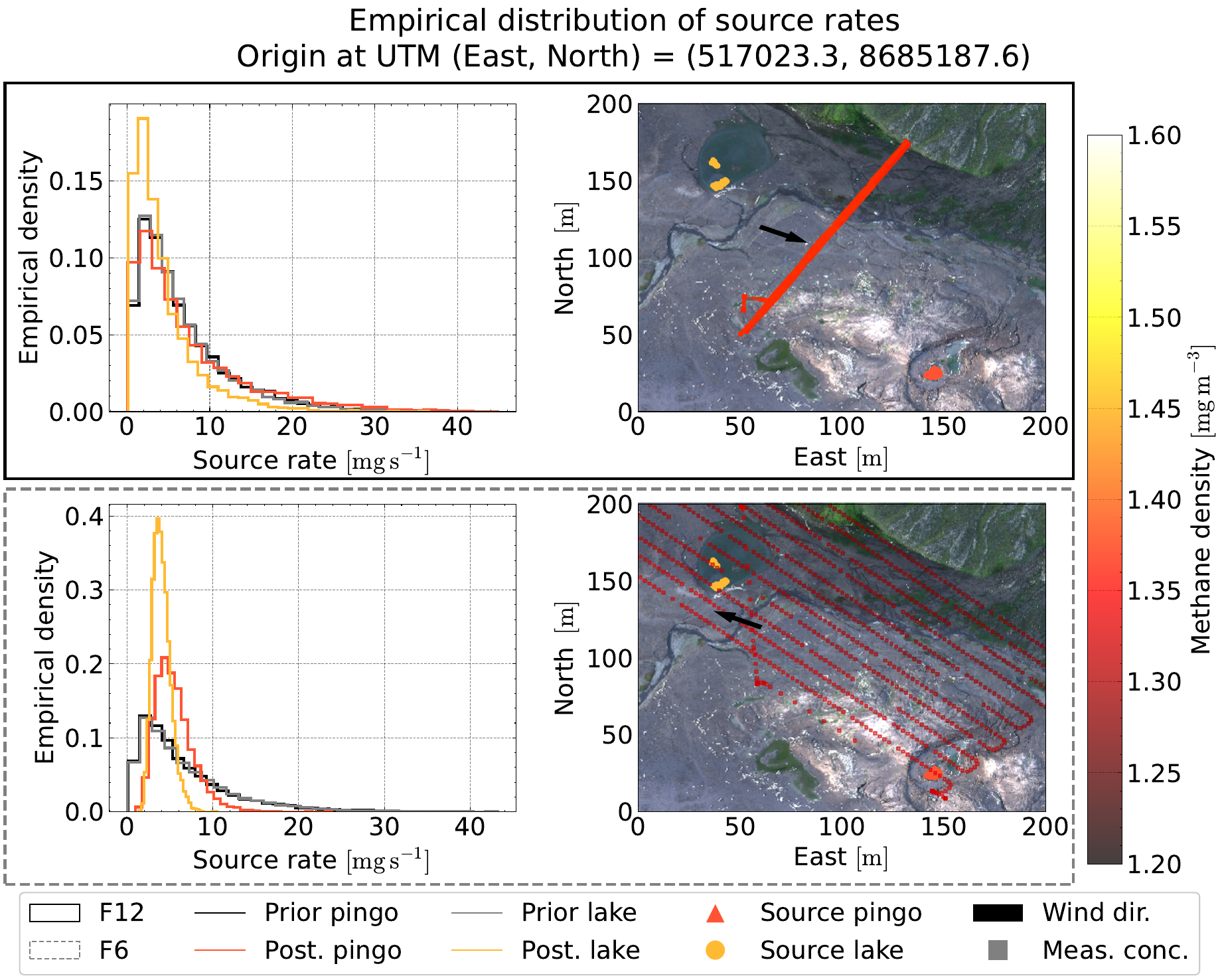}
\caption{The posterior distribution over the source rates inferred from measurements from flight 12 (black box) and 8 (grey dashed box) show that only sources upwind from the measurements are updated. The empirical distributions are shown in the left column, and the horizontal cross-section of the drone flights are shown in the right column where the wind direction is indicated by the black arrow, and the measured methane density by the coloured squares. The point sources associated with the pingo are indicated by the orange triangles, and the point sources associated with the lake are indicated by the yellow circles.}
\label{fig:posterior_prior_up_downwind_comparison}
\end{figure} 

In Figure\ \ref{fig:posterior_prior_up_downwind_comparison} we show that the inference algorithm is transport-aware as source rates for sources downwind of the measurements are not updated. As the mean wind speed is the dominant transport mechanism in our example flights, we expect that measurements upwind from a source do not contain any information from that source. The empirical prior and posterior densities over the source rates are shown in the left column, and maps of the sampling patterns are shown in the right column. The top row (black box) shows the results from flight 12 with NW winds and the bottom row (grey dashed box) show the results from flight 8 with SE winds. In flight 12 the measurements were taken downwind from the lake but upwind from the pingo. As expected, the empirical distributions reveal that only the lake source rate was updated, and the pingo source rate distribution remained the same as the marginal of the prior. As the measurements from flight 8 cover downwind regions of both point source clusters, both the pingo and the lake source rates were updated.

\subsection{GEM convergence and improvement of the type-II MAP objective}

\begin{figure}[H]
\centering
\begin{tabular}{cc}
(a)  
& 
\includegraphics[width=0.9\linewidth, valign=c]{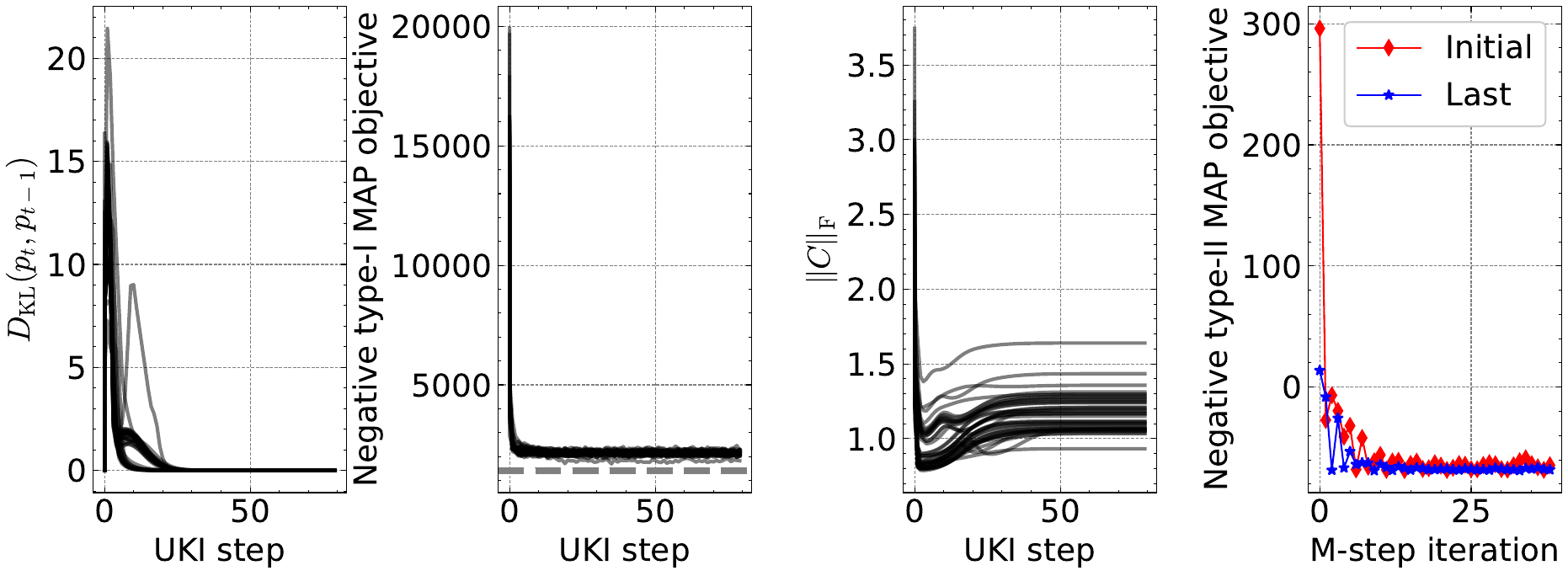} \\
(b)
&
\includegraphics[width=0.9\linewidth, valign=c]{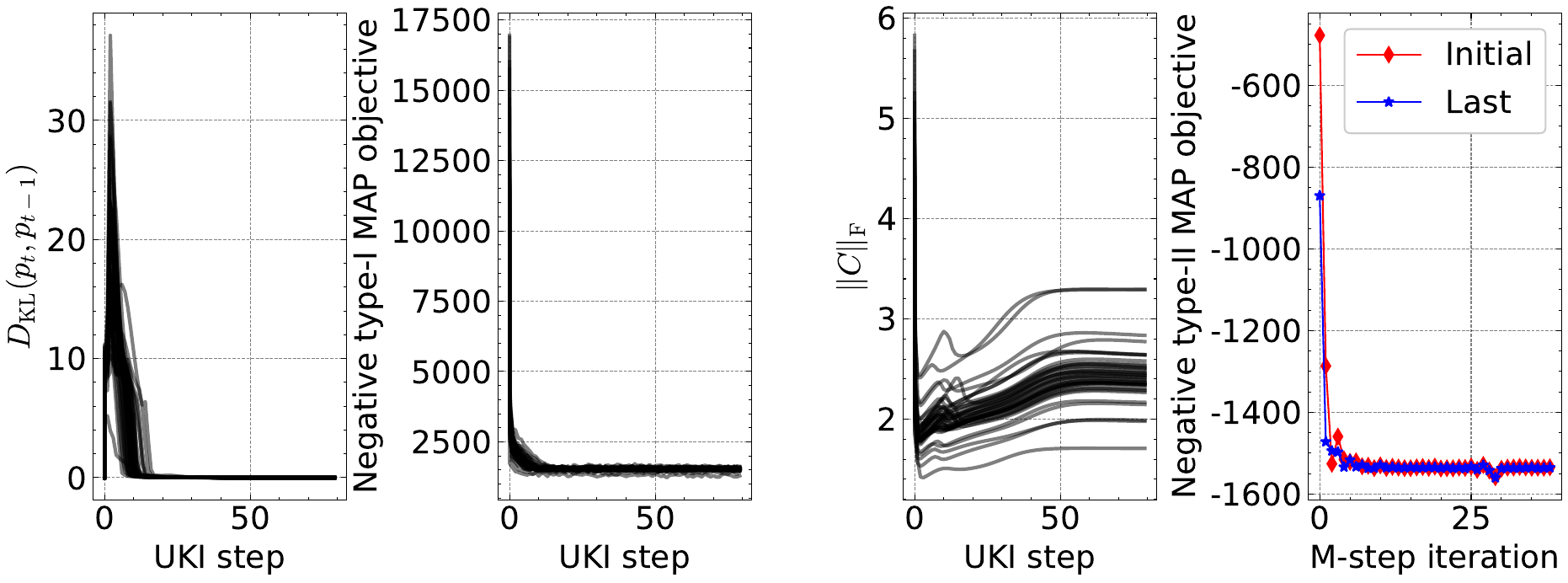}
\end{tabular}
\caption{From the left the panel columns show the KL-divergence between subsequent UKI posterior updates, the negative type-I MAP objective and the Frobenius norm of the UKI posterior updates for each EM-iteration plotted as separate curves. The last panel column show the negative type-II MAP objective at initialisation (red curve) and the last iteration (blue curve) of the M-step for inference on (a) synthetic and (b) real measurements from flight 12.}
\label{fig:optimerr_real_synth}
\end{figure} 

We show convergence metrics for GEM-UKI for inference on measurments from flight 12 for the synthetic case in Figure \ref{fig:optimerr_real_synth} (a) and real case in Figure \ref{fig:optimerr_real_synth} (b). From the left in Figure \ref{fig:optimerr_real_synth} we show the KL-divergence between the subsequent UKI posterior updates to indicate the convergence of the approximate posterior as the true posterior is invariant to the artificial dynamics on the parameters used in UKI. According to this metric the estimated approximate posterior seem to converge after at least 25 UKI steps. In the second panel from the left we plot the type-I MAP estimate that another metric for convergence of the approximate posterior. Convergence is reached with almost half the number of steps compared to using KL-divergence as a convergence metric. In the third panel from teh left the Frobenius norm of the estimated parameter covariance matrix is a third and most conservative convergence metric. The plot indicates that the convergence is reached after at least 50 UKI steps. The right panel shows the type-II MAP estimates which indicate that overall convergence of the GEM-UKI algorithm is reached after at least 20 iterations for (a) the synthetic case and at least 10 iterations for (b) the real case. 

\begin{figure}[H]
\centering
\begin{tabular}{cc}
(a)  
& 
\includegraphics[width=0.9\linewidth, valign=c]{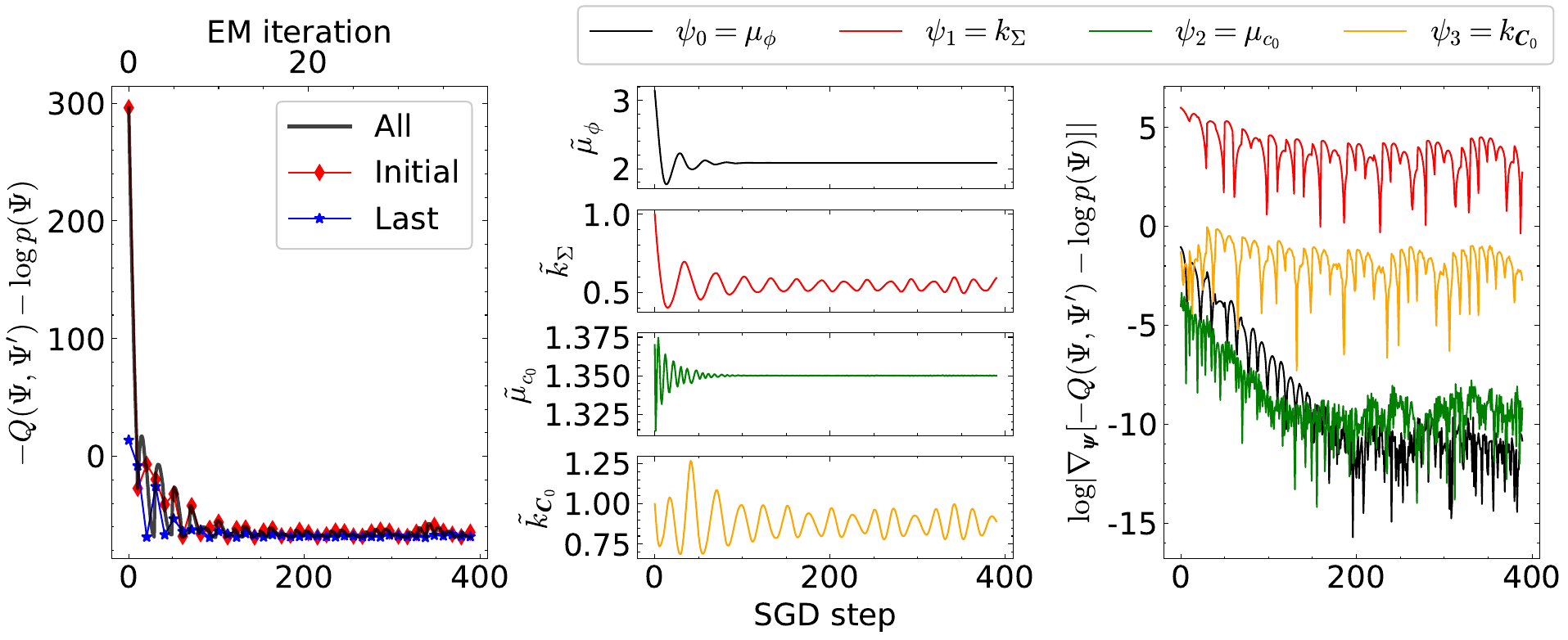} \\
(b)
&
\includegraphics[width=0.9\linewidth, valign=c]{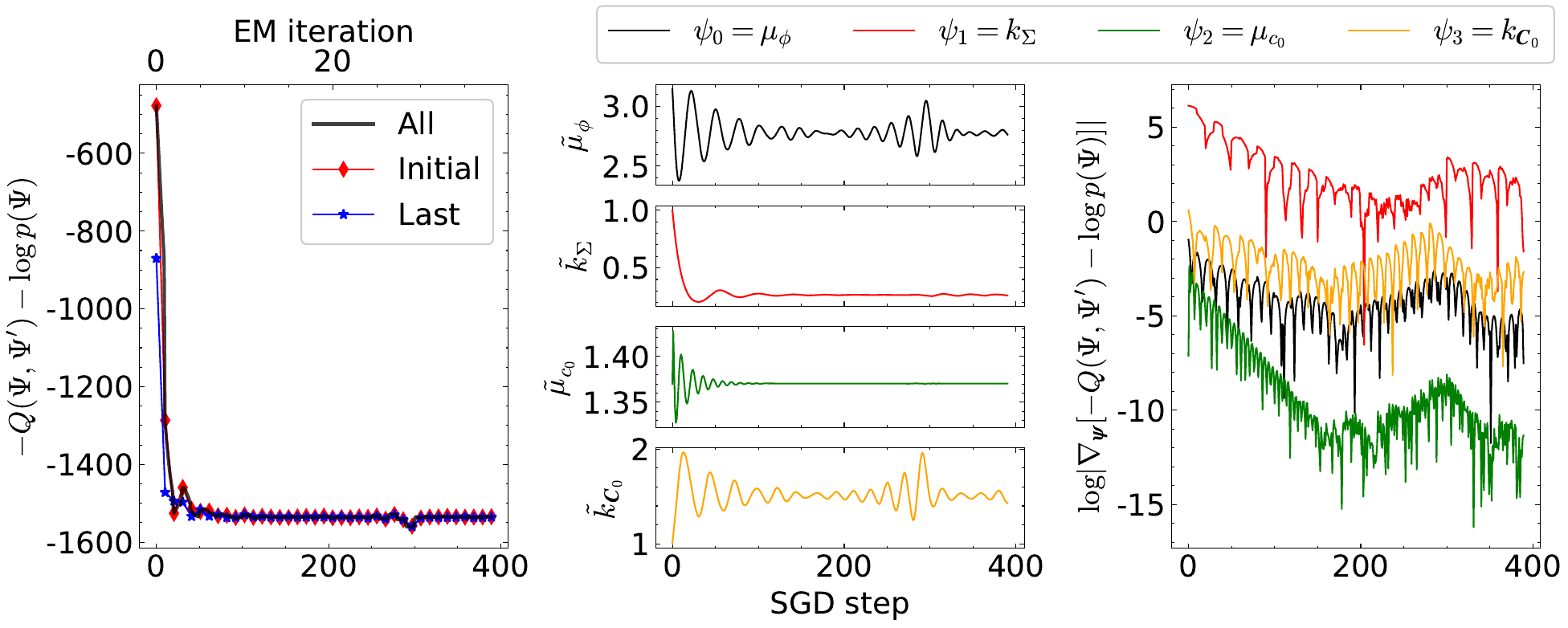}
\end{tabular}
\caption{The left panel column show the negative type-II MAP objective at initialisation, all iterations and the last iterations of the M-step. The mid panel column show the hyperparameter evolutions. The right column show the $\log$ of the absolute value of the hyperparameter gradients. All curves are plotted against SGD steps, and the number of EM-iterations are indicated in the upper horizontal axis on the left panel. The results are inferred from (a) synthetic and (b) real measurements from flight 12.}
\label{fig:mstep_convergence}
\end{figure}

In Figure \ref{fig:mstep_convergence} we show the convergence of GEM-UKI revealing the dynamics in the M-step for the synthetic cases in panel (a) and real cases in panel (b). In the left panel column shows the type-II MAP estimate as a convergence metric for the GEM-UKI algorithm but now showing all the SGD steps not just the initial and last step. In the middle panel column we show the dynamics of the hyperparameters where the median wind direction and background concentration converge to an approximate constant value in the synthetic case after 100 SGD steps, and the constrained observation error scale and median background concentration converge after 150 steps. In the synthetic case the observation error scale and prior covariance scale exhibit low amplitude oscillations at approximately $\pm 10 \%$, and the median wind direction and prior covariance scale slightly relatively larger amplitude oscillations at approximately $\pm 30\%$. The hyperparameter gradients in the right panel column reveal that the gradients for the oscillating hyperparameters does not converge. 


\subsection{In-situ dissolved methane concentration and flux estimates}
The measurements given in Table \ref{tab:Geerts_measurements} show that the dissolved methane concentrations from lake are three orders of magnitude higher than the pingo. However, the pingo has at most an order of magnitude higher methane flux compared to the lake considering the estimates from Table \ref{tab:flux_chamber_transect}. The source rates $R_\mathrm{CH_4}$ given in both Table \ref{tab:Geerts_measurements} and Table \ref{tab:flux_chamber_transect} were computed by multiplying the estimated flux with the basal area of the flux chamber, as the flux is considered to be constant within the enclosed surface. The known limitations of the flux chamber technique and the overall low fluxes observed in our field campaign indicate that ebullition is not represented in these measurements. Meanwhile, all the bubble trap measurements show methane concentrations $c_\mathrm{CH4} \gtrsim 80 \%$. 

\begin{table}[H]
\centering
\caption{The dissolved methane with concentration $\delta_\mathrm{CH_4}$ was acquired using the headspace method. The fluxes $F_\mathrm{CH_4}$ and corresponding source rates $R_\mathrm{CH_4}$ were estimated from floating flux chamber measurements (I). Ebullition samples with concentration $c_\mathrm{CH_4}$ was acquired using a bubble trap (II). The water and gas samples were analysed using gas chromatography. The reported methane percentage from the ebullition measurements at EB1 was a mean of three measurements of $\{82.55, 83.29, 82.31\} \, \%$ and at EB2 a mean three measurements of $\{86.32, 86.07, 85.17\} \, \%$.} \label{tab:Geerts_measurements}%
\begin{tabular}{lrrrrrc}
\toprule
\textbf{ID} & $\delta_\mathrm{CH_4} [\mathrm{ppm}]$ & $c_\mathrm{CH_4} [\%]$ & $F_\mathrm{CH_4}[\mathrm{mg}\,\mathrm{m}^{-2}\,\mathrm{h}^{-1}]$ & $R_\mathrm{CH_4}[\mathrm{g}\, \mathrm{h}^{-1}]$ & \textbf{M} \\
\midrule
L1  & $0.39$    &        & $22.74$ & $1.14 \times 10^{-3}$  & I\\
L2  & $\{14.31, 0.66, 0.63\}$    &        & $21.98$ & $1.10 \times 10^{-3}$ & I\\
P1  & $1688.65$ &        & $34.75$ & $1.74 \times 10^{-3}$ & I\\
P2  & $7369.58$ &        & $53.17$ & $2.66 \times 10^{-3}$ & I\\
P3  & $\{5524.72, 4097.30\}$ &        & $25.95$ & $1.30 \times 10^{-3}$ & I\\
EB1 & -         &$82.72$ &    -    & & II
\\
EB2 & -         &$85.85$ &    -    & & II\\
\bottomrule
\end{tabular}
\end{table}

\begin{table}[H]
\centering
\caption{Fluxes $F_\mathrm{CH_4}$ and corresponding source rates $R_\mathrm{CH_4}$ from the lake were estimated from floating flux chamber measurements along a transect. The transect was carried out across the lake through a methane hotspot (HS) along the line between UTM $(517076.93 \, \mathrm{E}, 8685335.22 \, \mathrm{N})$ to UTM $(517054.38 \, \mathrm{E}, 8685337.61 \, \mathrm{N})$. The distance along the transect from the water edge at UTM $\mathrm{T}=(517071.93, 8685335.81)$ is given by $d_\mathrm{T}$. A map over the transect measurement locations is shown in Fig.\ \ref{fig:in_situ_measurement_maps} (b). All UTM locations were in zone $33\mathrm{X}$.} \label{tab:flux_chamber_transect}
\begin{tabular}[c]{lrrrr}
\toprule
\textbf{ID} & $d_\mathrm{T}\,$ $[\mathrm{m}]$ & $\mathrm{HH}:\mathrm{MM}$ & $F_\mathrm{CH_4}[\mathrm{mg}\,\mathrm{m}^{-2}\,\mathrm{h}^{-1}]$ & $R_\mathrm{CH_4}[\mathrm{g}\, \mathrm{h}^{-1}]$\\
\midrule
LT1     & $2$   & $14:51$ & $7.42$  & $ 0.37 \times 10^{-3}$\tabularnewline 
LT2     & $4.3$ & $15:04$ & $12.78$ & $ 0.64 \times 10^{-3}$\tabularnewline 
LT3     & $7$   & $15:15$ & $6.03$  & $ 0.30 \times 10^{-3}$\tabularnewline 
LT4     & $8.9$ & $15:34$ & $4.59$  & $ 0.23 \times 10^{-3}$\tabularnewline 
HS      & $4.1$ & $16:22$ & $27.52$ & $ 1.38 \times 10^{-3}$\tabularnewline 
\bottomrule
\end{tabular}
\end{table}

Diffusive fluxes given in Table \ref{tab:flux_chamber_transect} estimated from the flux chamber transect measurements shown in Figure \ref{fig:in_situ_measurement_maps} (b) show that the diffusive surface flux is horizontally heterogeneous. The surface flux also features a hotspot (HS) marked with a red cross in Figure \ref{fig:in_situ_measurement_maps} which is close to the in-flow from the ground-water spring and the observed ebullition hotspot.
\section{Discussion}\label{sec:discussion}
\subsection{Convergence of GEM-UKI}
The general trend seen in Figure \ref{fig:optimerr_real_synth} is that the objective of the associated regularised nonlinear least-squares problem given in \eqref{eq:nonlinear_least_squares_problem}, decreases with respect to GEM iterations and that UKI converges for each E-step. However, using GEM to compute the MAP estimate of the hyperparameters $\bpsi$ does not guarantee that the negative type-II MAP monotonically decreases as the integral $Q_n(\bpsi)$ is approximated with MC integration using samples from an approximate posterior. The GEM algorithm is guaranteed to converge to a stationary point, but the stationary point is not guaranteed to be the global optimum \citep{wu1983convergenceEMalg}. Thus, we lack a proper stopping criterion for GEM. Therefore, we solve the M-step using SGD with a pre-determined termination time long enough to observe convergence for all flights. In practice, this means that we used a fixed number of epochs and gradient steps, and select the final approximate posterior after completion of all the EM-iterations. 

Despite convergence with respect to the type-II MAP estimate, we still observe oscillations in the median wind direction $\Tilde{\bmu}_{\phi}$ and the prior covariance factor $\tilde{k}_{\boldC_0}$ in Figure \ref{fig:mstep_convergence}. As the gradients of these hyperparameters with respect to the type-II MAP estimate are still quite large, it is not surprising that the hyperparameters change between EM-iterations. The oscillation around a fixed hyperparameter value can be explained by the insensitivity of UKI -- different priors lead to similar posteriors used to estimate similar $Q$-functions. Additionally, we use a fixed SGD step size -- a learning schedule where the learning rate decays for each EM-iteration will most likely kill these oscillations, but also introduce a new hyperparameter which needs to be explored.

\subsection{Efficiency of GEM-UKI}
The GEM-UKI algorithm presented in this work allows for efficient and robust estimation of the surface flux for clusters of point sources and related transport parameters. The example runs shown in Figure \ref{fig:mstep_convergence} and Figure \ref{fig:optimerr_real_synth} show that both the E-step and M-step already converges at almost a third of the number of UKI iterations and the number of SGD steps (within M-step iterations). In our experiments, we compared GEM-UKI with EM-UKI (not shown). The main difference was that the maximisation of the type-II MAP objective in each M-step of the EM-UKI approach lead to oscillations in the type-II MAP objective analogous to the behavioural difference between steepest- and gradient descent \citep{ECE586_MDPs_RL:lecturenotes2019, adaml_lecturenotes_MHJ2026}. Due to this behaviour, the convergence rate of EM-UKI was slow, and for some flights the oscillations inhibited convergence and lead to a poorer estimate than the initial UKI estimate. The incremental updates of the hyperparameters in GEM-UKI had a noticeable effect by dampening oscillations both in the hyperparameters and the respective gradients. In effect, after judiciously tuning down the UKI stopping time and number of EM-iterations to increase efficiency, a type-II MAP estimate can be computed in under a minute with skill scores on par with the ones reported in this work. We note this possibility for further tuning in passing as a possible extension that is beyond the scope of this work.

\subsection{Background concentration and flux estimates} 
Accurately estimating the background concentration is essential for estimating the source rates because it determines the source signal, as we assume that the atmospheric concentration field is the sum of a source component $\sum_i c_i$ and a background component $c_0$. The background concentration can either be treated as dynamic or constant. In our work, we assume the background concentration is constant, but uncertain, as we do not know this background concentration and it is unclear at what time scales (if any) the assumption of a constant background concentration is representative at our site. From the example in Figure \ref{fig:results_predictions_real}, the background concentration seems to be close to constant for a typical flight time of $\sim 30 \,\mathrm{min}$. We observe high confidence in the inferred background concentration for all flights, indicating that this parameter is highly identifiable. This may be attributed to it being a linear component of the forward model, for which methods such as UKI are asymptotically exact when treated in isolation \citep{huang2022efficient}. At the same time, the confidence might be misleading as the inferred background concentration is conditional on the validity of our forward model \citep{MacKay2003,brynjarsdottir2014learning}, which does not explicitly resolve some of the physical processes related to the sources and atmospheric transport. 

\subsection{On the inverse crime in the synthetic experiments}
In our synthetic problem, we use the same forward model to produce the synthetic measurements, mimic overestimation of the measurement noise, and use the same prior for all flights despite varying wind directions. The high CRPSS values shown in Table \ref{tab:crpss_typeiimap_synth} show that the algorithm displays some level of robustness and indicates that our GEM-UKI workflow shows promise for real-time estimation. However, except for tuning hyperparameters we do not allow model discrepancy, i.e.\ the structural error in the forward model \citep{brynjarsdottir2014learning}, in our synthetic cases. Thus, the uncertainty in the prediction of the concentration measurements shown in Figure\ \ref{fig:results_predictions_synthetic} might be artificially low. Using (nearly) the same model to generate the observations and infer parameters in a synthetic experiment means we are close to committing the so-called inverse crime \citep{kaipio2007statistical}, and so these experiments mostly serve as a verification of the GEM-UKI algorithm and provide an upper bound on expected performance in real experiments. At the same time, there is a promising track record of performing such `identical twin' experiments in geophysical data assimilation and inverse modeling applications, both for testing algorithms \citep{huang2022efficient,keetz2025inferring} and for conducting observing system simulation experiments \citep{Masutani2010,pirk2022inferring,vanHove2026}. Moreover, identical twin experiments are an example of fake-data simulation, which is a key check in the modern Bayesian workflow \citep{Gelman2026}. Although important, a fuller treatment of model error remains an open and challenging problem \citep{brynjarsdottir2014learning,berliner2023}. 

\subsection{Efficient sampling for drone-based atmospheric measurements is non-trivial}
Drone-based sampling needs to be efficient because flight time is limited to $\sim 30 \, \mathrm{min}$. Under the validity of the stationarity assumption, sampling can be made more informative by exploiting features of the plume geometry. In Figure \ref{fig:centerline_relative_concentration} we plot the centerline relative concentration profiles $(c(\xi, \upsilon_s, \zeta) - c_0) / c(\xi_s, \upsilon_s, \zeta_s)$ with respect to the downwind distance at different heights and in Figure \ref{fig:plume_geometry_isosurfaces} we plot the concentration iso-surfaces from our forward model to indicate the plume geometry. As expected, the source signal is strongest for measurements downwind from the source and close to the surface. These plots reveal that there is a natural limit to the measurement distance from the source, as the maximum concentration is already three orders of magnitude weaker at $\xi - \xi_s \approx 50 \, \mathrm{m}$ regardless of height. Considering the additional misrepresentation of the concentration field, it is clear that deriving efficient flight patterns is non-trivial. 

Despite the inevitable shortcomings of our forward model, there are some general principles to constrain the design of efficient flight paths under the stationarity assumption. The most obvious is that flux estimation is impossible without atmospheric measurements downwind of the surface of interest as upwind measurements contain little to no information about the flux from this surface. In Table\ \ref{tab:final_methane emissions_real}, the last column indicates whether the measurements of each flight were taken up- or downwind with respect to the source location. The flights with low prediction error were those with measurements taken downwind from the source and at low height, such as flight 7 where we used a random flight pattern and flight 12 where we used vertical transects. The results shown in Figure \ref{fig:posterior_prior_up_downwind_comparison} demonstrate that our algorithm is transport-aware and only updates the source rates for downwind measurements. 

Despite lacking information about the source parameters, upwind measurements are not useless. They might be even more appropriate for estimating the background concentration than downwind measurements considering downwind measurements might include an additional source component. Upwind measurements should also improve the estimation of the transport parameters. Sampling trade-offs, such as determining downwind versus upwind time, which can originate both from the forward model and reality, make it difficult to determine how flight paths inform on different parameters. Some sampling strategies might reduce uncertainty in the source parameters and others in the transport parameters. For instance, we observe how vertical coverage has a positive effect on inferring the parameters of vertically dependent fields and how horizontal measurements might be less informative. In our predictions of the vertical profile of the horizontal wind speed and the vertical eddy diffusivity profile, we see that the uncertainty is higher for flights with less vertical variation, e.g.\ by comparing the predictions from flights with a horizontal transects pattern with vertical transects pattern. However, acquiring well-calibrated uncertainty is non-trivial as horizontal coverage will reveal variability in the vertical profiles as these fields are not horizontally homogeneous in reality. It is also unclear whether it is better to prioritise spatial or temporal coverage as the underlying turbulent fields of concentration and wind are truly non-stationary. Thus, designing pre-determined flight patterns for representative surface flux estimates is still a challenging open problem. Hedging by using a range of different flight patterns is one out of many possible strategies to deal with this challenge.

\subsection{Interpretation of the floating flux chamber measurements} 
The diffusive flux estimates from the floating chamber measurements show high spatial variability, thus demonstrating that chamber measurements are prone to spatial bias. The chamber transect measurements reported in Table \ref{tab:flux_chamber_transect}, whose locations are shown in Figure \ref{fig:in_situ_measurement_maps} (b), indicate that the flux gradient over the lake increases towards a hotspot from LT1 and decrease again from LT2 to LT4. The transect shows that the diffusive fluxes were horizontally heterogeneous which should be considered when interpreting the estimates given in Table\ \ref{tab:Geerts_measurements} and \ref{tab:flux_chamber_transect} which range from $4.59-27.52 \, \mathrm{mg}\,\mathrm{m}^{-2}\,\mathrm{h}^{-1}$ from the lake and $25.95-53.17 \, \mathrm{mg}\,\mathrm{m}^{-2}\,\mathrm{h}^{-1}$ from the pingo. The corresponding area-integrated source rates are $3-6$ orders of magnitude smaller than the drone-based estimates, suggesting the diffusive component contributes little to the total methane emission from the lake. 

\subsection{In-situ measurement bias from sampling and inhibition of air-water methane exchange}
The perched pool on the pingo is partially shielded from wind coming from the fjord, i.e.\ from W-NW, and the slope N-NE of the field-site, whereas the lake is completely exposed. As such, the lake may be prone to greater mechanical mixing than the pingo, potentially resulting in higher atmospheric gas transfer efficiency than the pingo. However, wind is inhibited in flux chamber measurements, thus the measurements are unable to capture how wind affects the air-water gas exchange. Both flux estimates and dissolved concentrations were highly variable, even within the same surface segment. While the dissolved methane concentrations from the pingo were roughly $10^2-10^3$ times higher than the lake, the flux estimated from the flux chamber measurements was at most $10$ times higher. When mechanical mixing is not accounted for we expect a higher flux from the pingo compared to the lake due to the much larger air-water concentration gradient. The flux estimates agree with these expectations. However, as the measured dissolved methane concentration from the pingo was $10^2-10^3$ higher than the lake we expect that the estimated flux from the pingo would be more than $10$ times higher. According to the boundary layer model, the flux is proportional to the difference between the dissolved methane concentration and the concentration in the air above the air-water interface \citep{wanninkhof2009advances}.

In our case, misrepresentation of the chamber flux and dissolved methane concentration can be explained by systematic measurement errors due to disturbances and sampling-related errors related to the scale difference between the lake and the pingo. As shown with the flux chamber transect measurements, the dissolved methane concentrations in the lake depends on the sampling locations. Since these measurements were taken at the lake border, further away from the diffusive hotspot, as shown in Figure \ref{fig:in_situ_measurement_maps} (a), the dissolved methane concentration might be underestimated. Thus, the measurements of the dissolved methane at L1 and L2 might not be representative of the concentration in the lake. The dissolved methane concentrations from the pingo could have been enhanced as shallower water increases the risk of sediment disturbance during gathering of water samples. A fair comparison of the diffusive fluxes requires scale-independent measurement and estimation methods which is difficult to do in practice.


\subsection{Ebullition and relevance of drone-based measurements}

The inferred methane emissions and atmospheric concentration measurements suggest that methane emissions are higher from the lake compared to the pingo. In contrast, both dissolved methane concentrations and chamber flux measurements given in Table\ \ref{tab:Geerts_measurements} and Table \ref{tab:flux_chamber_transect} show higher fluxes from the pingo. However, the evidence we have collected suggests that the in-situ measurements are only associated with the diffusive surface flux. Our drone-based atmospheric measurements show no sign of ebullition from the pingo, supporting our observations of constant vigorous ebullition from the lake and undetectable ebullition from the pingo pool. A possible explanation to the absence of ebullition from the pingo pool is that eroded sediment cover the vent, thus inhibiting emergence of bubbles to the water surface. Our ebullition samples show that the bubbles at the lake surface contains $\approx 85\%$ methane, so the drone-based measurements that show signs of ebullition are very likely to come from the lake. 

Previous work has estimated the ebullition rate at $\sim 1 \, \mathrm{l}\,\mathrm{min}^{-1}$ \citep{hodson2026}, which corresponds to a methane emission of $\approx  \, 40 \mathrm{g}\, \mathrm{h}^{-1}$ from the lake assuming the bubbles contain the same amount of methane. Ebullition point sources have been observed over many years \citep{hodson2019seasonal, hodson2026}, so it is a consistent methane source. These observations show that the lake ebullition flux is considerably higher than the diffusive flux at both the pingo and the lake. The transient spikes in our concentration measurements indicate that we are measuring ebullitive emissions considering the large contrast between the signal and the background concentration. Examples of flights with this signature can be seen in the concentration time-series of flights 7, 10, 12 and 13 in Figure\ \ref{fig:concentration_all_flights} where flights 10, 12 and 13 came from the lake considering the wind direction. The methane emission from the lake estimated from these flights ranges from $\sim 1-100 \, \mathrm{g}\, \mathrm{h}^{-1}$. Assuming ebullition dominated methane emissions during these flights and that the bubbles contained $\approx 85 \%$ methane these emission estimates corresponds to an ebullition rate at most $\sim 0.05 \, \mathrm{l}\, \mathrm{s}^{-1}$, which is equivalent to a $1 \, \mathrm{l}$ bubble every $20 \, \mathrm{s}$. This rate is on a scale that agrees with the observed ebullition, e.g.\ the imaged bubble shown in the lower right panel of Figure\ \ref{fig:lagoonPingoMap}. The ebullition levels reported in \cite{hodson2026} at the centre of the vent of the lake, which can be considered as the ebullition hotspot local to the lake, agrees with our estimates as they are on the same scale or larger.

Our results strongly suggests that ebullition was the dominant contributor to the methane surface flux during our measurement period, and that drone-based atmospheric measurements are suited for capturing ebullitive emissions. However, our estimated emissions do not clarify whether ebullitive emissions are larger than diffusive emissions in the long term, e.g.\ in seasonal and yearly budgets. Ebullition measurements reported in late summer over the period 2021-2023 in \cite{hodson2026} show consistent ebullition emissions. During winter ebullition is inhibited as much as diffusive emissions by the ice that covers the pingo. Therefore, there is strong reason to believe that ebullition is the dominant component of the long-term emissions.

\subsection{Outlook}\label{sec:outlook}

Based on lessons learned over the course of this study, we suggest that further work on drone-based surface flux estimation could be structured into three pathways
\begin{enumerate}
\item Improving physical process representation. We see a major potential to obtain more accurate and less uncertain posteriors through improving the representation of the source, the atmospheric transport, and the measurements. To achieve this, we suggest replacing simple forward models with flexible physical representations that work across multiple scales, such as neural operators \citep{kovachki2023neural, bach2024machine, li2024scaleconsistent}.
\item Extending inference on partial observations. The inference algorithm can benefit from an extension to a full hierarchical Bayesian model to improve posterior estimates by combining inference from multiple mobile sensors considering each as an agent. Alternatively, a cheaper and more flexible approach is to combine posterior estimates through Bayesian meta-analysis \citep{blomstedt2026metaanalysis}. Uncertainty quantification can also be improved by allowing multimodality in the posterior as explored in \cite{huang2022efficient} with the extension in \cite{chen2024efficient} as the Gaussian approximation of the posterior is not unique and might admit multiple modes, e.g.\ when source locations are included as uncertain parameters. 
\item From pre-planned flights to adaptive sampling. Replacing manual sampling and pre-planned flights with autonomous adaptive sampling has high potential in terms of improving the efficiency of drone-based data acquisition and representation of the flux estimates. A promising approach is through maximisation of expected information gain following modern deep-learning-based approaches to the sequential Bayesian adaptive design framework. Particularly interesting is the deep adaptive design (DAD) framework \citep{foster2021deep, rainforth2024modern, ivanova2024step, hedman2025step} where a policy is learned up front and is deployed online to determine future measurement locations based on current parameter beliefs. The original DAD framework is based on gradient descent, but lately RL-based DAD has been introduced which leverages mature reinforcement learning algorithms designed for learning complicated policies \citep{blau2022optimizing, lim2022policy}. However, learned policies suffer from the gap between simulation and reality as the policy has to be learned in simulated experiments. The simulated experiments in this work and many others are limited by the inverse crime \citep{kaipio2007statistical}. Generating synthetic measurements from a more realistic forward model would allow us to quantify representation error and better understand how model discrepancy affects the learned policy in the real-time setting, where we are constrained by fast forward models with limited expressivity.
\end{enumerate}

In combination, the three pathways presented here form an adaptive experimental design loop that shows promise for estimating greenhouse gas emissions in natural environments where data is acquired with mobile sensors, such as drone-based atmospheric measurements.

\conclusions \label{sec:conclusions} 



In this work, we formulated the surface flux estimation problem as a Bayesian inverse problem and inferred methane emissions from Lagoon Pingo, a high-Arctic methane hotspot, using drone-based atmospheric measurements. We used generalised expectation-maximisation (GEM) to compute optimal estimates of hyperparameters related to the prior mean, prior covariance, and observation error covariance by minimising the type-II MAP objective. The E-step was computed with the unscented Kalman inversion (UKI) scheme and the M-step was computed with stochastic gradient descent. To motivate our computational method for inference on real measurements and test its robustness, we solved synthetic problems using the real measurement locations to generate the synthetic measurements, simulate a mismatch between the true noise level and the assumed noise level, and used the same prior for all flights. Our results demonstrate that highly localised ebullitive sources of methane can be inferred from drone-based measurements, although these estimates strongly depend on the flight pattern in terms of bias and uncertainty. The methane emissions inferred from real measurements were $\sim 10^{1}-10^{3} \, \mathrm{g} \, \mathrm{h}^{-1}$ for the lake and $\sim 10^{2}-10^{3} \, \mathrm{g} \, \mathrm{h}^{-1}$ for the pingo. The orders of magnitude difference compared to previously published estimates $\sim 10^{-2} \, \mathrm{g} \, \mathrm{h}^{-1}$ is due to 1) all evidence points to ebullition as the dominant source component and 2) our drone measurements, and thus our estimates, capture ebullitive emissions. Our results demonstrate that improved representation of methane surface flux estimates, which effectively could enhance long-term methane budgets, can be achieved by using drone-based atmospheric measurements in combination with established techniques. In this regard, it is essential to combine measurement techniques applicable for different processes, such as diffusion and ebullition, especially when it is unclear how these components contribute to the total emissions.




\codedataavailability{Code used to produce surface flux estimates and plots is available here: \url{https://doi.org/10.5281/zenodo.24979938}. The data processing repository and the processed data are available here: \url{https://doi.org/10.5281/zenodo.19597182}.} 

\appendix
\section{Solution to the stationary ground-level advection-diffusion equation for a point source}
\label{sec:sol_ade}

We apply the atmospheric gas dispersion model introduced for an elevated source by \cite{yeh1975three} and extended to a ground-level source by \cite{park2008analytical}. The model applies a wind-aligned coordinate system where $\xi \in \R_{\geq 0}$ is the downwind distance from the source, $\upsilon \in \R$ is the cross-wind distance from the $\xi$-axis and $\zeta \in \R_{\geq 0}$ is the height above ground-level ($\zeta=0$). The model assumes a stationary concentration field, i.e.\ $\partial_t c(\xi,\upsilon,\zeta) = 0$ where $c\,[\mathrm{mg}\, \mathrm{m}^{-3}]$ is the atmospheric concentration originating from a point source with constant source strength $R\,[\mathrm{mg}\,\mathrm{s}^{-1}] \in R$. Atmospheric dispersion is assumed to be determined by the mean wind speed and turbulent diffusion described by height-dependent eddy diffusivity coefficients. We assume no vertical mean wind speed and a homogeneous horizontal wind speed
\begin{equation}
\label{eq:wind_speed}
U(\zeta,a,p)=a\zeta^p \, ,
\end{equation}
where $a,p\in \R_{> 0}$ are the wind profile parameters. The vertical diffusion is described by a vertical eddy diffusivity
\begin{equation}
\label{eq:Kzeta}
K_\zeta(\zeta, b, n) = b\zeta^n,
\end{equation}
where $b, n \in \R_{>0}$ are the vertical eddy diffusivity parameters and the cross-wind eddy diffusivity 
\begin{equation}
\label{eq:Kupsilon}
K_\upsilon(\xi, \zeta, \sigma_\upsilon(\xi) ) = \frac{1}{2}U(\zeta)\frac{d}{d\xi}\sigma_\upsilon^2(\xi).
\end{equation}
In the cross-wind eddy diffusivity, $\sigma_\upsilon(\xi) \, [\mathrm{m}]$ is the mean squared cross-wind particle displacement as a function of the down-wind distance $\xi$ \citep{batchelor1949,huang1979theory}. The wind profile parameter $a \, [\mathrm{m}^{1-p}\,\mathrm{s}^{-1}]$ is related to the horizontal wind speed at $\zeta=1 \, \mathrm{m}$ and the vertical eddy diffusivity parameter $b \, [\mathrm{m}^{2-n}\mathrm{s}^{-1}]$ is related to the vertical eddy diffusivity at $\zeta=1 \, \mathrm{m}$. In this work we assume that the cross-wind eddy diffusivity variance $\sigma_\upsilon^2(\xi) = K\xi$ where $K\in\R_{>0}$ is a dimensionless constant. This gives a cross-wind eddy diffusivity $K_\nu(\xi) = U(z) K^2 \xi$, i.e.\ the cross-wind eddy diffusivity scales linearly with the down-wind distance. 

Employing the boundary conditions introduced in \cite{yeh1975three}[Eq.\ 5-8]
\begin{equation}
-K_\zeta \partial_\zeta c|_{\zeta=0} = 0 \quad \land \quad \underset{\xi,\zeta,\lvert\upsilon\rvert  \to \infty}{\lim} c = c_0 \, \quad \land \quad \underset{\xi \to 0}{\lim} c = c_0,
\end{equation}
where $c_0$ is the background concentration, then for the advection-diffusion equation
\begin{equation}
\label{eq:ade_paper}
U(\zeta)\partial_\xi c - \partial_\upsilon(K_\upsilon\partial_\upsilon c) + \partial_\zeta(K_\zeta \partial_\zeta c) = R\delta(\xi)\delta(\upsilon-\upsilon_s)\delta(\zeta)
\end{equation}
for a point source at $(0, \upsilon_s, 0)$
\begin{equation}
\label{eq:ADEsol}
c(\xi,\upsilon,\zeta) = c_0 + \frac{R}{\sqrt{2\pi K\xi}}\frac{\alpha}{a\Gamma(1-\nu)}\left( \frac{a}{b\alpha^2 \xi}\right)^{1-\nu} \exp\left(-\frac{(\upsilon-\upsilon_s)^2}{2K\xi}\right) \exp\left(-\frac{a\zeta^\alpha}{b\alpha^2\xi}\right), 
\end{equation} 
where
\begin{equation*}
\alpha = 2 + p - n > 0 \quad \land \quad \nu = \frac{1 - n}{\alpha}.
\end{equation*}
In App.\ \ref{sec:derivation_ade} we show how \eqref{eq:ade_paper} was derived from a general ADE with fully turbulent fields. For a full derivation of \eqref{eq:ADEsol}, we refer to the work of \cite{yeh1975three} and \cite{park2008analytical}. The Gaussian plume model \citep{arya1999air}[Ch.\ 6], which is often used in gas dispersion studies, is a special case of the solution given in \eqref{eq:ADEsol} where wind speed and eddy diffusivities are assumed to be constant with height \citep{yeh1975three,lin1996analytical}.

We approximate the area sources associated with the lake and the pingo by modeling the measured concentration signal as the atmospheric concentration resulting from a superposition of point sources \citep[Eq.\ (1)]{lin1996analytical}. In our case we have restricted the point sources according to the two clusters shown in Fig.\ \ref{fig:maps_LagoonPingo}. Each cluster has point sources with a fixed source rate. The cluster on the pingo is assigned source rate $R_1$ and the cluster on the lake is assigned source rate $R_2$. To get the contribution from the $i$'th source located at $(\xi_s^{(i)}, \upsilon_s^{(i)}, \zeta_s^{(i)})$ to the concentration at $(\xi,\upsilon,\zeta)$ we replace the coordinates in \eqref{eq:ADEsol} with $(\xi_s^{(i)}, \upsilon_s^{(i)}, \zeta_s^{(i)}) - (\xi,\upsilon,\zeta)$. The orthometric height of the source $\zeta_s$ is considered as ground-level, i.e.\ for each source the coordinate system is translated such that the point source is in the origin. Thus, the concentration measured at $(\xi, \upsilon, \zeta)$
\begin{equation}
\label{eq:atmos_concentration_point-source-sum}
c(\xi,\upsilon,\zeta) = c_0 + \sum_i c_i(\xi,\upsilon,\zeta, \xi_s^{(i)}, \upsilon_s^{(i)}, \zeta_s^{(i)}).
\end{equation}

\subsection{Inversion of synthetic measurements}\label{subsec:app_results_synth}
The comparison between the prior, UKI- and GEM-UKI posterior predictions of the concentration signal, vertical profile of the horizontal wind and vertical eddy diffusivity are plotted against their solutions $c(\bxi,\bupsilon,\bzeta, f_\mathrm{constr}(\btheta_\mathrm{sol}))$, $U(\bzeta, f_\mathrm{constr}(\btheta_\mathrm{sol}))$ and $ K_{\bzeta}(\bzeta, f_\mathrm{constr}(\btheta_\mathrm{sol}))$ indicated by the green dot-dashed line in Fig.\ \ref{fig:results_predictions_synthetic}. Inspired by the real measurements the solution of the synthetic problem
\begin{equation*}
\btheta_\mathrm{sol} = \left[
5.0, \, 5.0, \, 1.35, \, 1.8, \, 1.2, \, 0.2, \, 0.1, \, \mathrm{med}(\boldy_\phi), \, 0.1
\right],
\end{equation*}
where $\mathrm{med}(\boldy_\phi)$ is the median of the real wind direction measurements such that the synthetic measurements would be comparable to the real measurements.

To acquire the posterior approximation in this synthetic problem the EM-algorithm was run with $N_\mathrm{EM} = 40$ where the M-step was run with $N_M = 2$ over $N_\mathrm{epoch} = 5$ using $N_S=2000$. The M-step updates were computed with an Adam optimiser with learning rate $\lambda_\mathrm{Adam} = 0.1$. The E-step was solved with UKI using $T = 80$ and step size $\Delta_t = 0.2$. In the constraint function the bounds on the parameters 
\begin{align*}
\btheta_\mathrm{min} &= \left[0, \, 0, \, 0.5, \, 10^{-8}, \, 10^{-8}, \, 10^{-8}, \, 10^{-8}, \, 0, \, 10^{-2} \right] \\
\btheta_\mathrm{max} &= \left[50, \, 50, \, 3, \, 10, \, 2, \, 1, \, 1, \, 2\pi, \, 2 
\right].
\end{align*}

\begin{table}[H]
\caption{True and assumed noise parameters for synthetic problem.}
\label{tab:synthetic_true_vs_assumed_noise}
\centering
\begin{tabular}{crr}
\toprule
Noise parameter & True                                 & Assumed  \\
\midrule
$\sigma_\phi$   & $0.5 \, \mathrm{rad}$                & $1.0 \, \mathrm{rad}$\\ 
$\sigma_U$      & $1.5 \, \mathrm{m} \mathrm{s}^{-1}$  & $2.0 \, \mathrm{m} \mathrm{s}^{-1}$\\ 
$\sigma_c$      & $0.01 \, \mathrm{mg}\mathrm{m}^{-3}$ & $0.05 \, \mathrm{mg}\mathrm{m}^{-3}$ \\
\bottomrule
\end{tabular}
\end{table}

To compensate for committing the inverse crime \citep{kaipio2007statistical} in the synthetic problems we set the assumed noise level higher than the true noise level both given in Table \ref{tab:synthetic_true_vs_assumed_noise}, and set the prior mean
\begin{equation*}
\bmu_0 = [10, \, 10, \, 1.37, \, 3, \, 0.5, \, 0.5, \, 0.5, \, \pi, \, 0.1 ]
\end{equation*}
for all flights.

\subsection{Inversion of real measurements}\label{subsec:results_real}
We use the same computational hyperparameters and constraints on the parameters as in the synthetic problem. However, the prior mean was set to
\begin{equation*}
\bmu_0 = \left[5.0, \, 5.0, \,  1.37, \,  2.0, \,  1.0, \,   0.5, \,  0.3, \,  \pi, \,  0.125 \right]^T,
\end{equation*}
and the prior covariance matrix $\boldC_0 = \sigma_{\boldC_0}^2I$ where $\sigma_{\boldC_0} = 1$. The standard deviations associated with the observation error covariance matrix
\begin{equation*}
\sigma_\phi = 0.5 \, \mathrm{rad}, \, \sigma_U = 1.5 \, \mathrm{m} \mathrm{s}^{-1}, \, \sigma_c = 0.05 \, \mathrm{mg}\mathrm{m}^{-3}.
\end{equation*}

\section{Derivation advection-diffusion equation}
\label{sec:derivation_ade}

Following the derivation from \cite{lim2023turbulent} starting from the general turbulent advection diffusion equation
\begin{equation}
\label{eq:generic_ade}
\partial_t c(\xi, \upsilon, \zeta) + \nabla \cdot  [\boldsymbol{u}(\xi, \upsilon, \zeta) c(\xi, \upsilon, \zeta)] = \nabla \cdot \left[\boldsymbol{D}(\xi, \upsilon, \zeta) \nabla c(\xi, \upsilon, \zeta) \right] + R(\xi, \upsilon, \zeta),
\end{equation}
where $c \in R$ is the atmospheric concentration, $\boldsymbol{u} \in \R^{3}$ is the wind vector field, $\boldsymbol{D} \in \R^{3\times 3}$ is the molecular diffusion tensor and $R \in \R$ is a generic source that depends on the coordinates $\xi, \upsilon, \zeta \in \R^d$. Assuming Reynolds decomposition is appropriate and molecular diffusion is homogeneous, i.e.\ $\boldsymbol{D} = D \boldsymbol{I}$, \eqref{eq:generic_ade} can be rewritten
\begin{equation}
\label{eq:rans_ade}
\partial_t \left[\overline{c} + c'\right] + \nabla \cdot \left\{ \left(\overline{\boldsymbol{u}} + \boldsymbol{u}'\right) \left[\overline{c} + c'\right] \right\} = D \nabla^2 \left[\overline{c} + c'\right] + R.
\end{equation}
Applying Reynolds averaging and assuming incompressibility \eqref{eq:rans_ade} simplifies to
\begin{equation}
\label{eq:rans_ade_clean}
\partial_t \overline{c} +  \overline{\boldsymbol{u}} \cdot \nabla \overline{c} + \nabla \cdot (\overline{\boldsymbol{u}' c'}) = D \nabla^2 \overline{c} + R,
\end{equation} 
where $\overline{\boldsymbol{u}} \cdot \nabla \overline{c}$ is the mean advection term, $\nabla \cdot (\overline{\boldsymbol{u}' c'})$ is the turbulent diffusion, i.e.\ the net transport due to gradients in the turbulent scalar flux. If we now assume that turbulent diffusion is much stronger than molecular diffusion, i.e.\ $|\nabla \cdot (\overline{\boldsymbol{u}' c'}) |\gg |D \nabla^2 \overline{c}|$, apply first order turbulent closure
\begin{equation}
\label{eq:first_order_turbulent_closure_diffusion_term}
\overline{\boldsymbol{u}' c'} \approx \boldsymbol{K} \nabla \overline{c}
\end{equation}
and assume that the eddy diffusivity tensor $\boldsymbol{K}$ is diagonal, i.e.\ symmetric, \eqref{eq:rans_ade_clean} simplify to
\begin{equation}
\label{eq:ade_generic_eddy_diffusivities}
\partial_t \overline{c} + \overline{\boldsymbol{u}} \cdot \nabla \overline{c} + \nabla \cdot ([K_\xi, \, K_\upsilon, \, K_\zeta] \cdot \nabla \overline{c}) = R.
\end{equation} 

We get \eqref{eq:ade_paper} if we
\begin{enumerate}[label=(\roman*)]
\item rotate the coordinate system such that $\hat{\xi}$ is aligned with the wind direction and $\hat{\upsilon}$ is the cross-wind direction such that the eddy diffusivity tensor can be written $[0, \, K_\upsilon, \, K_\zeta]$
\item assume vertically dependent horizontal wind speed $\boldsymbol{u} = U(\zeta)\hat{\xi}$
\item assume vertically dependent vertical eddy diffusivity $K_\zeta = K_\zeta(z)$
\item assume cross-wind eddy diffusivity $K_\upsilon = U(\zeta) (d/d\xi) \sigma_\upsilon(\xi)^2 / 2$
\item assume a point source at $(\xi_s, \upsilon_s, \zeta_s)$
\item use the same parametrizations for $U(\zeta), \, K_\zeta$ and $\sigma_\upsilon(\xi)$ as in Sec.\ \ref{sec:methods}
\end{enumerate}

\section{UKI update equations}
\label{sec:uki_eqs}

From \cite{huang2022efficient} the UKI update equations for the posterior mean
\begin{equation}
\label{eq:UKI_update_mean}
\boldsymbol{m}_{n+1} = \boldsymbol{m}_n +  \hat{\boldC}_{n+1}^{\btheta \boldsymbol{x}} (\hat{\boldC}_{n+1}^{\boldsymbol{x} \boldsymbol{x}})^{-1} (\boldsymbol{x} - \hat{\boldsymbol{x}}_{n+1})
\end{equation}
and covariance
\begin{equation}
\label{eq:UKI_update_covariance}
\boldC_{n+1} = \frac{1}{1 - \Delta_t}\boldC_n - \hat{\boldC}_{n+1}^{\btheta \boldsymbol{x}}(\hat{\boldC}_{n+1}^{\boldsymbol{x} \boldsymbol{x}})^{-1} {\hat{\boldC}_{n+1}^{\btheta \boldsymbol{x}}}^T,
\end{equation}
where
\begin{align*}
\hat{\boldsymbol{x}}_{n+1}^j &= \mathcal{F}(\hat{\btheta}_{n+1}^j), \quad 0 \leq j \leq J-1\\
\hat{\boldsymbol{x}}_{n+1} &= \hat{\boldsymbol{x}}^0_{n+1}\\
\hat{\boldC}_{n+1}^{\btheta \boldsymbol{x}} &= \sum_{j=1}^{J-1}a (\hat{\btheta}_{n+1}^j - \boldsymbol{m}_n)(\hat{\boldsymbol{x}}_{n+1}^j - \hat{\boldsymbol{x}}_{n+1})^T\\
\hat{\boldC}_{n+1}^{\boldsymbol{x} \boldsymbol{x}} &= \sum_{j=1}^{J-1}a (\hat{\boldsymbol{x}}_{n+1}^j - \hat{\boldsymbol{x}}_{n+1})(\hat{\boldsymbol{x}}_{n+1}^j - \hat{\boldsymbol{x}}_{n+1})^T + \boldSigma_{\nu,n+1}, \quad \boldSigma_{\nu,n+1} = \frac{1}{\Delta_t}\begin{pmatrix}
\boldSigma & 0 \\
0           & \boldC_0
\end{pmatrix}\\
\end{align*}
are approximations of the integrals given in \cite{huang2022efficient}[Eq.\ 21] using $J$ generated sigma points $\{\btheta^j\}_{j=0}^{J-1}$. The joint observation covariance matrix $\boldSigma$ is defined in \eqref{eq:meas_covar} and the augmented forward model $\mathcal{F}(\btheta) = [ \mathcal{G}(\btheta), \, \btheta ]^T$. The sigma points were generated by the modified unscented transform presented in \citep{huang2022iterated, huang2022efficient} which are given by
\begin{align*}
\hat{\btheta}_{n+1}^0 &= \boldsymbol{m}_n \\
\hat{\btheta}_{n+1}^j &= \boldsymbol{m}_n + \left[ \sqrt{\hat{\boldC}}_{n+1} \right] I_{N_\theta}[:,j], \quad 1 \leq j \leq J-1
\end{align*}
where $\left[ \sqrt{\hat{\boldC}}_{n+1} \right]$ is the Cholesky factor of $\boldC$ and $I_{N_\theta}[:,j]$ is the $j$th column of of the matrix $I_{N_\theta}$. Out of the two variants presented in \cite{huang2022efficient} using the sigma points to define a quadrature rule of approximating the mean and covariance of $\mathcal{F}_1(\btheta)$ and $\mathcal{F}_2(\btheta)$ we chose the second variant referred to as UKI2 with $J = 2N_\theta + 1$ sigma points and weight parameter $a = \max\{1/8, \, 1/2N_\theta \}$ where
\begin{equation*}
I_{N_\theta} = \begin{pmatrix}
\frac{1}{\sqrt{2a}} & & -\frac{1}{\sqrt{2a}} & & & \\
& \frac{1}{\sqrt{2a}} & & -\frac{1}{\sqrt{2a}} & & \\
& & \ddots & & & \ddots & \\
& & & \frac{1}{\sqrt{2a}} & & & -\frac{1}{\sqrt{2a}}\\
\end{pmatrix}.
\end{equation*}

The update rules describes how the inverse problem is solved by pairing the parameter-to-data map with a mean field dynamical system for the parameters. The update equations \eqref{eq:UKI_update_mean} and \eqref{eq:UKI_update_covariance} is a result of discretizing the continuos dynamical system described in \cite{huang2022efficient}[App.\ A] using time step $\Delta_t \in (0,1)$.

\section{GEMUKI algorithm}

\begin{algorithm}[H]
\caption{GEMUKI (Generalised expectation-maximisation-tuned UKI)}\label{alg:GEMUKI}
\begin{algorithmic}
\REQUIRE{\textbf{(GEM)} The number of EM iterations $N_{EM}$, the number of epochs $N_\mathrm{epoch}$, the number of gradient descent steps in the M-step $N_M$, the M-step learning rate $\gamma$, initial unconstrained hyperparameters $\bpsi' = \left[\mu_\phi^{(0)}, \mu_{c_0}^{(0)}, k_\boldC^{(0)}, k_\boldSigma^{(0)} \right]$ and the number of samples $S$ used when computing the expectation in the M-step. The bounds for the min-max constraint on the hyperparameters $\{\bpsi_\mathrm{min}, \bpsi_\mathrm{max}\}$ and the constraint function $f_c^{\bpsi}$.}
\REQUIRE \textbf{(UKI)} The wind direction data $\boldy_\phi \in \R^{M_\phi}$, wind speed data $\boldy_U \in \R^{M_U}$ and the concentration data $\boldy_c \in \R^{M_c}$. Concatenate measurements $\boldy = \left[ \boldy_\phi,\, \boldy_U,\, \boldy_c \right]$. Prior parameters $(\bmu_0, \boldC_0)$ defining the prior $\mathcal{N}(\bmu_0, \boldC_0)$ over the parameters $\btheta = \{R_1, R_2, a, b, \alpha, \nu, \phi, K\}$, the bounds for the min-max constraint on the parameters $\{\btheta_\mathrm{min}, \btheta_\mathrm{max}\}$ and the constraint function $f_c$. Initial observation error matrix $\boldSigma_0$ as given in Eq.\ \ref{eq:meas_covar}. The number of UKI iterations $T$ and step length $\Delta_{t}$. Source locations $\boldsymbol{r}_s \in \R^{N_s \times 3}$ where $N_s\in \N_{>0}$ is the number of sources. Measurement positions for the concentration data $\boldsymbol{r} \in \R^{M_c\times 3}$ and the measuring height for the wind data $\bzeta \in \R^{M_U}$\;
\STATE $\bpsi_0  \gets \bpsi'$
\STATE $\mathcal{G}(\btheta) \gets \left[ \phi(\btheta),\, U(\btheta, \bzeta),\,  c(\btheta, \boldsymbol{r}_s, \boldsymbol{r})\right]$
\FOR{$i_{EM} \in \{0, \dots, N_{EM}\}$}
    \STATE $\bmu_0 \gets \bmu_0^{i_{EM}}, \quad \boldC_0 \gets \boldC_0^{i_{EM}},  \quad \boldSigma \gets \boldSigma^{i_{EM}}$
    \STATE $\boldsymbol{m} \gets \bmu_0, \quad \boldC \gets \boldC_0$
    \FOR{$t \in \{0, \dots, T_\mathrm{UKI}\}$}
        \STATE $\boldsymbol{m}, \boldC \gets \mathrm{UKI}(\mathcal{G}, \boldy, \boldSigma, \mu_0, \boldC_0, \boldsymbol{m}, \boldC, \Delta_t)$
    \ENDFOR
    \STATE $\mathcal{E}(\btheta_i, \bpsi) = \frac{1}{2}\Vert y - \mathcal{G}(\btheta_i)\Vert_{\Tilde{k}_{\boldSigma}\boldSigma} + \frac{1}{2}\Vert \btheta_i - \bmu_0(\bpsi)\Vert_{k_{\boldC}^2\boldC_0}$
    \STATE $\ell(\bpsi, \btheta) \gets -Q(\bpsi, \btheta) - \log p(\bpsi) \approx \frac{1}{2}\log|\Tilde{k}_{\boldSigma} \boldSigma| + \frac{1}{S}\sum_{i=1}^{S}\mathcal{E}(\btheta_i, \bpsi) + \frac{1}{2}\Vert \bpsi - \bmu_{\bpsi} \Vert_{\boldC_{\bpsi}}^2$ \hspace{0.5cm}\COMMENT{Remove terms not dependent on hyperparameters}
    \STATE $\btheta = \{\btheta_{i}\}_{i=1}^{N_S} \in \R^{S \times d_{\btheta}}, \quad \btheta_{i} \sim \mathcal{N}(\boldsymbol{m} | \bpsi', \boldC | \bpsi')$
    \STATE $\hat{\boldsymbol{G}} = \mathcal{G}(\btheta)$
    \FOR{$i_\mathrm{epoch} \in \{0, \dots, N_\mathrm{epoch}-1\}$}
        \STATE $\btheta = \{\btheta^{(i)} | \btheta^{(i)} \in \R^{S\times d_{\btheta}}\}_{i=1}^{N_M}, \, \hat{\boldsymbol{G}} = \{\hat{\boldsymbol{G}}^{(i)} | \hat{\boldsymbol{G}}^{(i)} \in \R^{S\times M}\}_{i=1}^{N_M}$  \hspace{3.5cm}\COMMENT{Random permutation and split}
        \FOR{$i_M \in \{0, \dots, N_{M}-1\}$}
            \STATE $\bpsi_{i_M+1} = \bpsi_{i_M} - \gamma \nabla_{\bpsi} \ell(\bpsi, \btheta^{(i_M)}, \hat{\boldsymbol{G}}^{(i_M)}) \vert_{\bpsi = \bpsi_{i_M}}$
        \ENDFOR
    \ENDFOR
    \STATE $\bpsi' \gets \bpsi_{N_M}$
    \STATE $\bmu_0^{i_{EM}+1} \gets \bmu_0^{i_{EM}}(\bpsi')$ 
    \STATE $\boldC_0^{i_{EM}+1} \gets \Tilde{k}_{\boldC} \boldC_0^{i_{EM}}$ 
    \STATE $\boldSigma^{i_{EM}+1} \gets \Tilde{k}_{\boldSigma} \boldSigma_0$
\ENDFOR
\end{algorithmic}
\end{algorithm}

\section{Derivation of MAP EM objectives}
\label{sec:em_map_derivation}
In the classic EM algorithm the objective is the maximise the ELBO. The type-II MAP objective can be derived from the lower bound on the log-hyperposterior
\begin{align}
\log p(\bpsi | \boldy) &= \log \left[p(\boldy | \bpsi) p(\bpsi) \right] \nonumber \\
&= \log p(\boldy | \bpsi) + \log p(\bpsi) \nonumber \\
&\geq F(q(\btheta) | \bpsi) + \log p(\bpsi) \label{eq:map_em_lower_bound}\\
\end{align}
where we use the ELBO on the evidence term $\log p(\boldy | \bpsi)$. This mean that the E-step is the same as in the maximum likelihood case because
\begin{equation}
\label{eq:em_map_estep}
q_n = \underset{q}{\argmax} \left[F(q(\btheta), \bpsi) + \log p(\bpsi)\right] = \underset{q}{\argmax} F(q(\btheta), \bpsi)
\end{equation}
but the M-step depends on the log-hyperprior term in addition to the ELBO objective, therefore the type-II MAP estimate
\begin{equation}
\label{eq:em_map_mstep}
\bpsi_\mathrm{MAP} = \underset{\bpsi}{\argmax} F(q_n(\btheta, \bpsi_{n-1}), \bpsi) + \log p(\bpsi).
\end{equation}

\section{Q-function Monte Carlo sample variance with respect to number of samples}

\begin{figure}[H]
\centering
\begin{table}[H]
\centering
\begin{tabular}{lcc}
&
Synthetic case
&
Real case
\\
$i_\mathrm{EM} = 1$
&
\includegraphics[width=0.45\textwidth, valign=c]{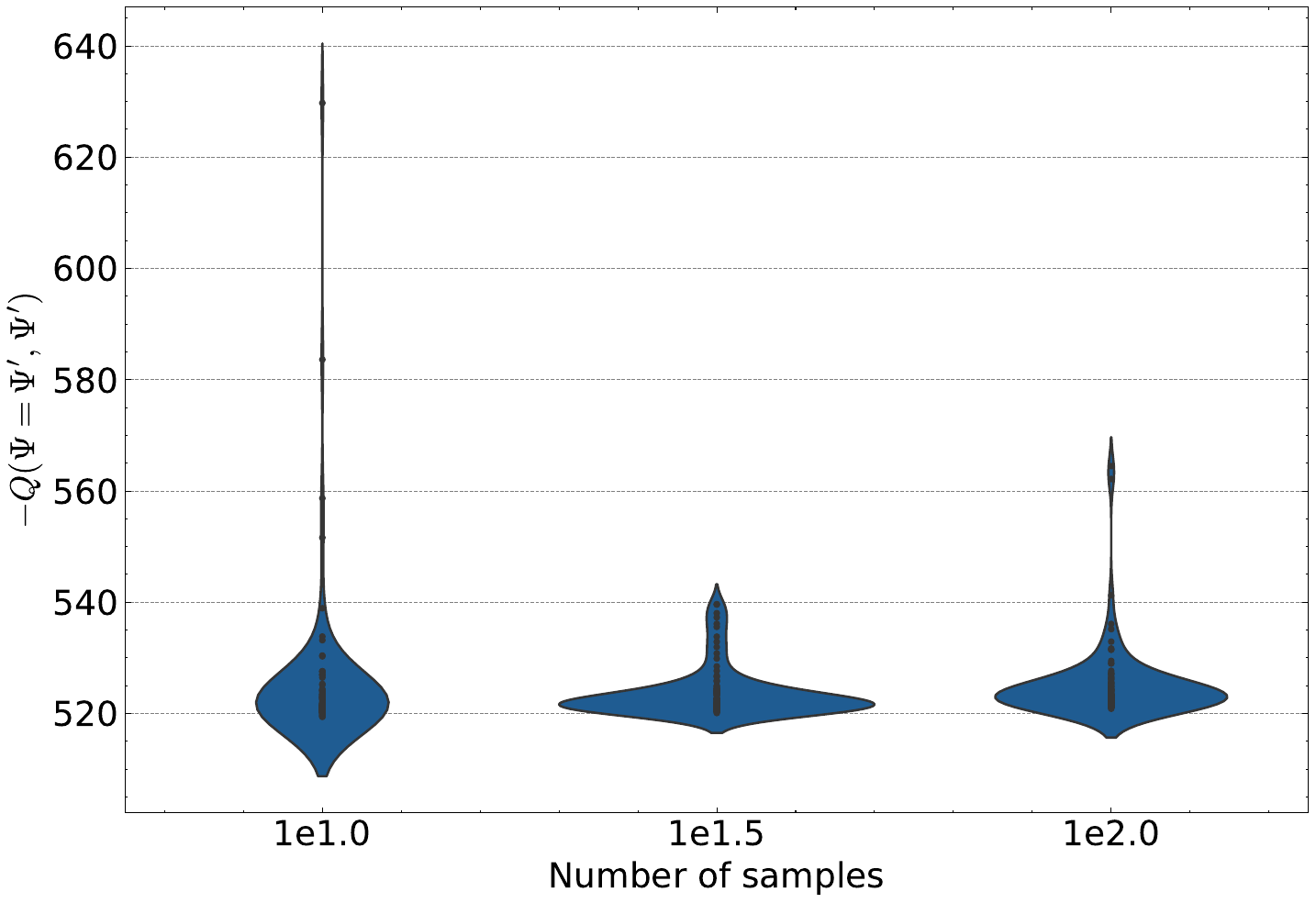}
& 
\includegraphics[width=0.45\textwidth, valign=c]{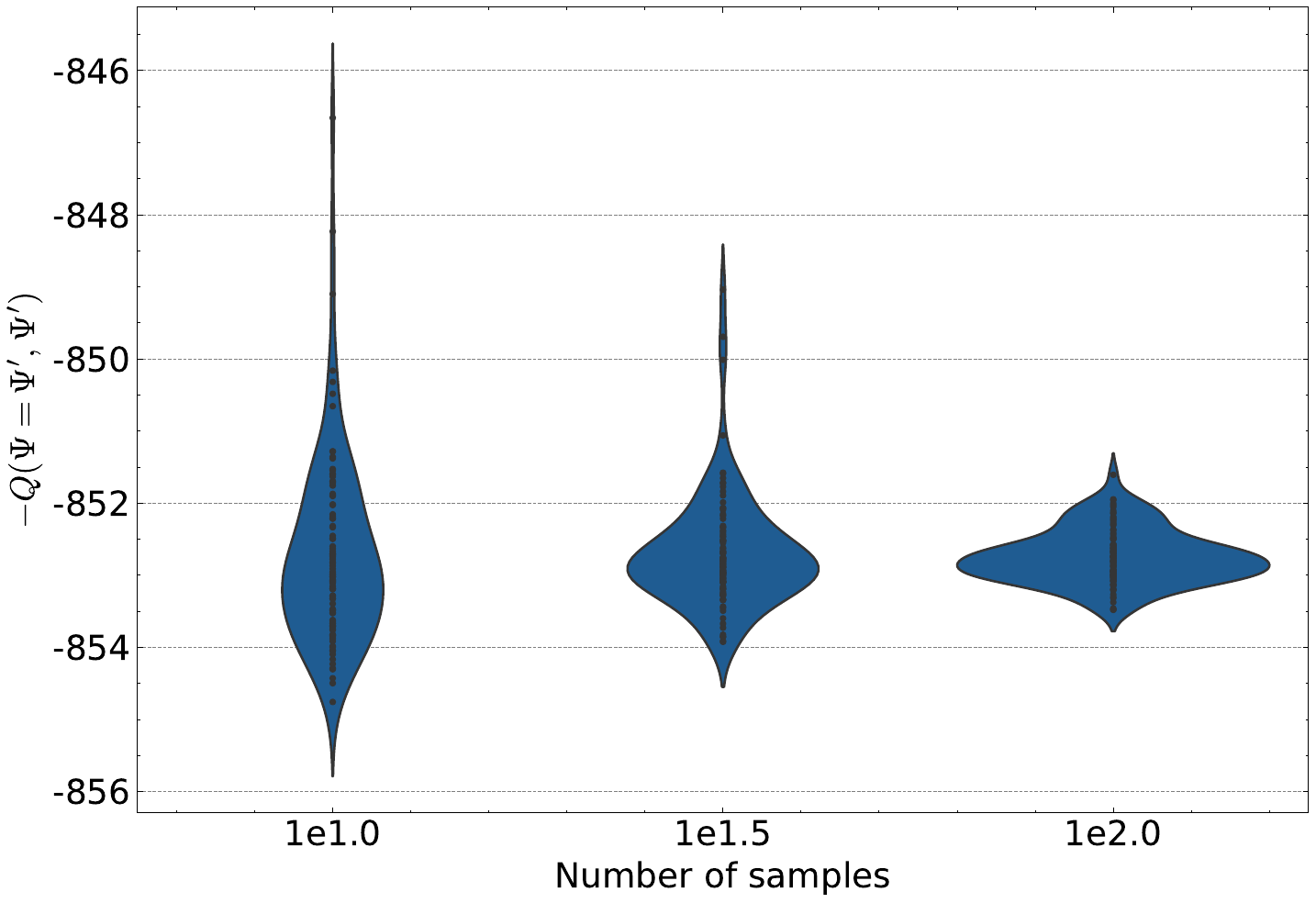}
\\
$i_\mathrm{EM} = 5$
&
\includegraphics[width=0.45\textwidth, valign=c]{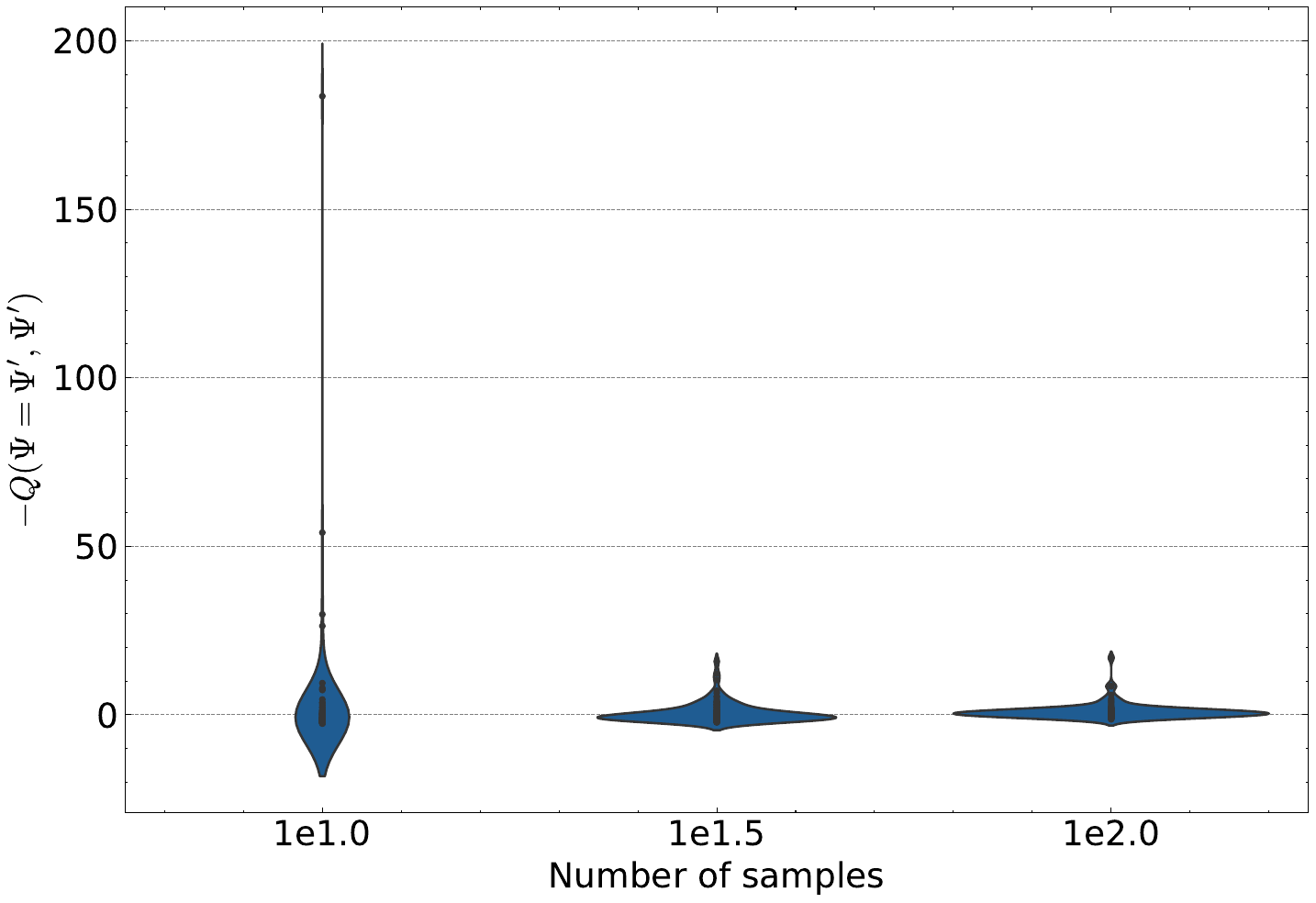}
& 
\includegraphics[width=0.45\textwidth, valign=c]{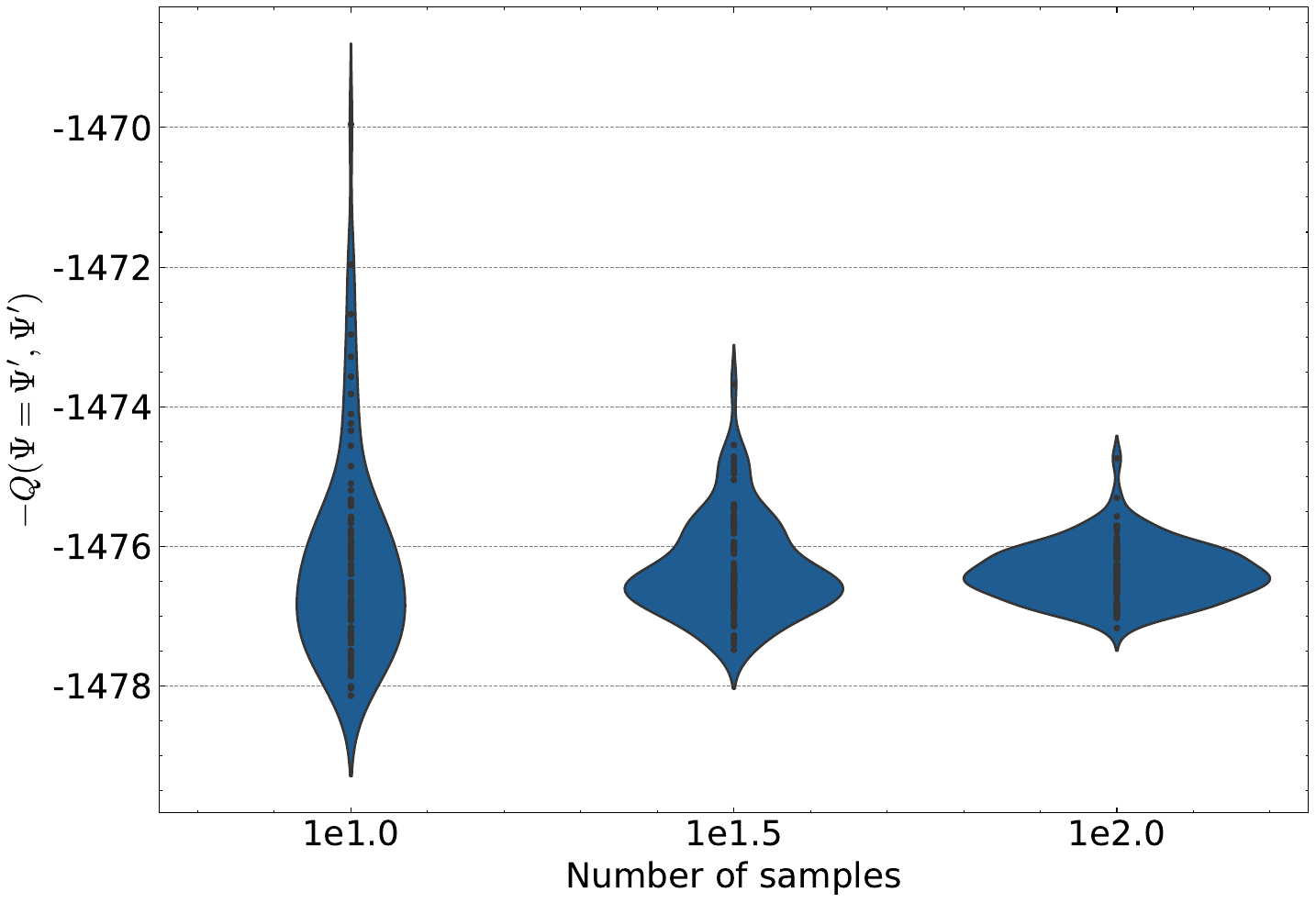}\\
\end{tabular}
\end{table}
\caption{Violin + sina plot of $-Q(\Psi', \Psi')$ used to determine the sufficient amount of samples in the MC estimate of $\mathbb{E}_{q^\star}[\log p(\theta, y | \Psi')]$ for the synthetic case (left) and the real case (right). The distributions of the $-Q$ estimates are based on $100$ estimates.}
\label{fig:Qscaling}
\end{figure}

\section{Plume geometry and concentration iso-surfaces}
\begin{figure}[H]
    \centering
    \includegraphics[width=0.5\linewidth]{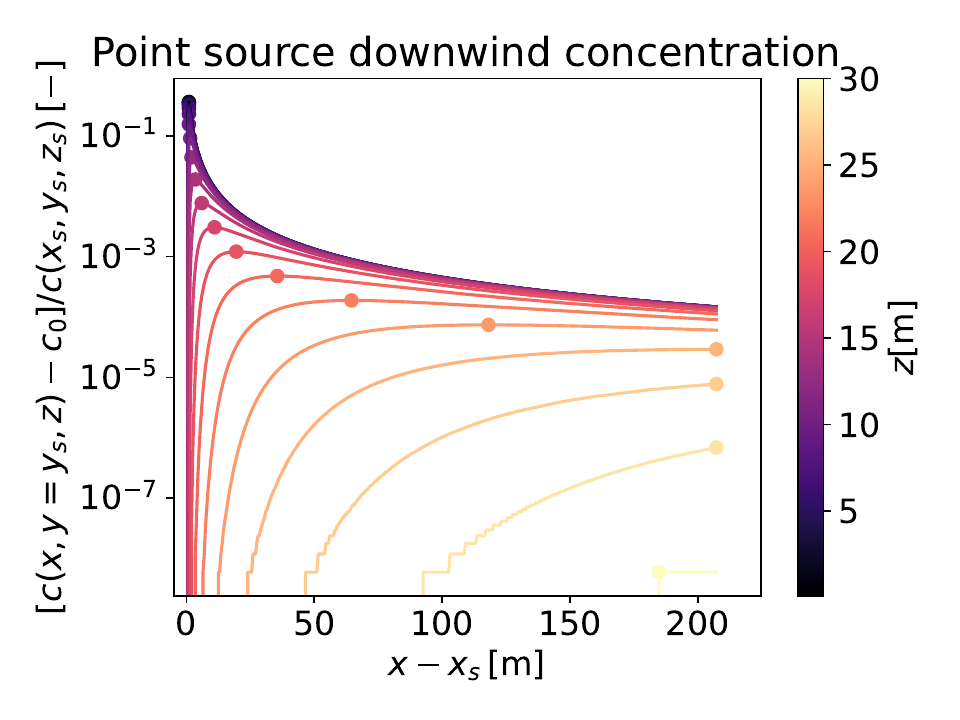}
    \caption{Approximately centerline, i.e.\ $y = \argmin y-y_s$, relative concentration concentration, i.e.\ atmospheric concentration resulting from the source divided by the source rate, for one of the point sources on the lake located at $(x,y) = (142.7600, 22.6765)$. The parameters $\btheta = \left[ 10.0000, \, 10.0000,  \, 4.5000,  \, 0.5000,  \, 0.1000,  \, 0.1000,  \, \pi/2,  \, 0.1500 \right]$. The lines represent the downwind concentration at different heights above the source and the maximum concentration per height is indicated by the dot.}
    \label{fig:centerline_relative_concentration}
\end{figure}

Here we try to show the plume geometry for the gas dispersion used in this work. In Fig.\ \ref{fig:centerline_relative_concentration} we plot the downwind relative concentration, i.e.\ atmospheric concentration resulting from the source divided by the source rate which in general is 
\begin{equation}
\frac{c(\bxi, \bupsilon, \bzeta) - c_0}{\sum_s c(\xi_s, \upsilon_s, \zeta_s)},
\end{equation}
but to simplify interpretation we do it for a single point source located at $(\xi_s, \upsilon_s, \zeta_s)$. 

\begin{figure}[H]
\centering
\begin{tabular}{ccc}
$xz$-plane & $xy$-plane & Oblique orientation\\
\includegraphics[width=0.3\linewidth]{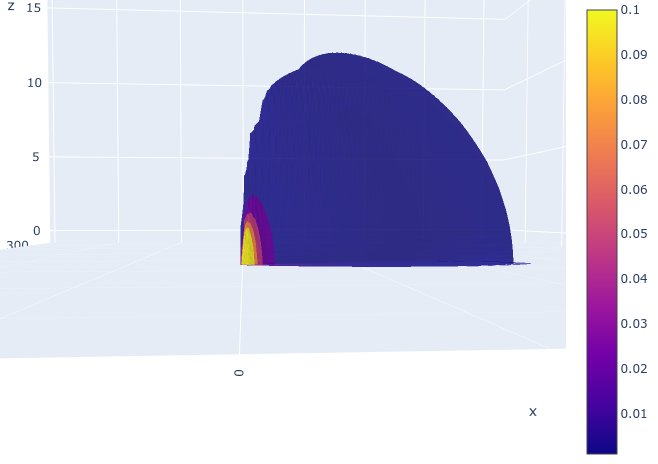}    
&  
\includegraphics[width=0.3\linewidth]{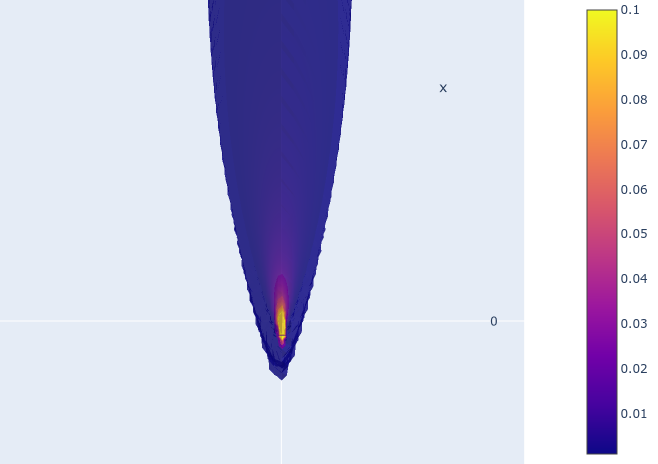}    
&
\includegraphics[width=0.3\linewidth]{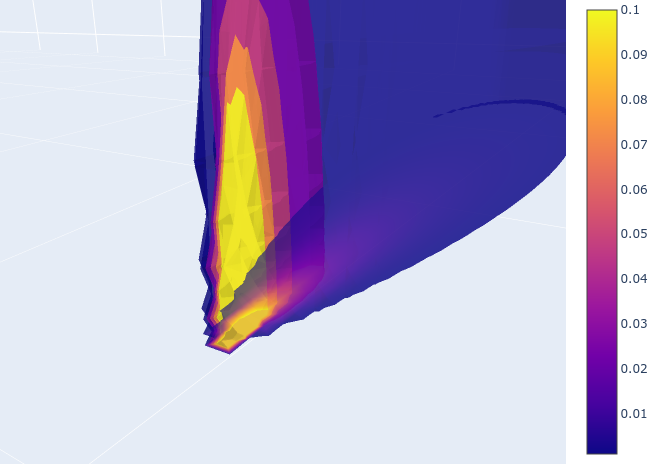}    
\end{tabular}

\caption{Plume geometry for a single point source indicated by the normalised concentration isosurfaces.}
\label{fig:plume_geometry_isosurfaces}
\end{figure}

The 3D plume geometry are indicated by the relative concentration isosurfaces in Fig.\ \ref{fig:plume_geometry_isosurfaces}.

\noappendix       

\appendixfigures  

\appendixtables   


\authorcontribution{Conceptualization: JFA and contributions from KA. Data curation: JFA and GH with contributions from AH. Formal analysis: JFA. Funding acquisition: NP and KA. Investigation: JFA with contributions from NP and AH. Methodology: JFA with contributions from KA. Resources: JFA, NP and AH. Software: JFA. Validation: JFA. Visualization: JFA. Writing (original draft preparation): JFA. Writing (review and editing): JFA, KA, GH, NP, AH, MDB} 

\competinginterests{There are no competing interest related to this work.} 
\begin{acknowledgements}
This study was primarily funded by the ERC-2023-StG project ACTIVATE under grant agreement 101116083. Kristoffer Aalstad acknowledges funding from the ERC-2022-AdG under grant agreement No 101096057 GLACMASS. This work is a contribution to the strategic research initiative LATICE (\#UiO/GEO103920) and the Center for Biogeochemistry in the Anthropocene at the University of Oslo. We want to thank Rune Midtgaard for letting us loan his rubber boat, and my colleague Alouette van Hove for helping with data collection during the field campaign.
\end{acknowledgements}

\bibliographystyle{copernicus}
\bibliography{references.bib}
\end{document}